\pdfoutput=1
\documentclass[twocolumn,fleqn]{article}

\usepackage{arxiv}

\usepackage{amsmath, amssymb}
\usepackage[utf8]{inputenc}
\usepackage[T1]{fontenc}
\usepackage[colorlinks=true, allcolors=blue]{hyperref}
\usepackage{url}
\usepackage{booktabs}
\usepackage{amsfonts}
\usepackage{nicefrac}
\usepackage{graphicx}
\usepackage{tikz}
\usepackage[sort&compress]{natbib}
\setcitestyle{comma,numbers,open={[},close={]}}
\usepackage{doi}
\usepackage[shortlabels]{enumitem}
\setlist[enumerate]{widest, leftmargin=*, labelindent=0pt, labelsep=0.4em}
\usepackage{caption}
\usepackage{mathtools}
\usepackage{tabularx}

\usepackage{upgreek}
\usepackage{bm}
\usepackage{siunitx}
\usepackage{microtype}
\usepackage{subcaption}
\DeclareSIUnit{\CPUh}{CPU\,h}
\renewcommand{\sectionautorefname}{Sec.}
\renewcommand{\subsectionautorefname}{Sec.}
\renewcommand{\subsubsectionautorefname}{Sec.}
\renewcommand{\paragraphautorefname}{Sec.}

\renewcommand{\figureautorefname}{Fig.}
\providecommand{\subfigureautorefname}{}
\renewcommand{\subfigureautorefname}{Fig.}
\renewcommand{\tableautorefname}{Tab.}

\newcommand{\ve}[1]{\textbf{#1}}
\newcommand{\vc}[1]{\mathrm{#1}}

\DeclareRobustCommand{\nobr}[1]{\ensuremath{\relpenalty=9999 \binoppenalty=9999 #1}}
\newcommand{\Macaulay}[1]{\ensuremath{\left\langle #1 \right\rangle}}
\newcommand{\amin}{\ensuremath{\text{argmin}}}
\newcommand{\amax}{\ensuremath{\text{argmax}}}
\newcommand{\FIP}{\ensuremath{\Upsilon}}
\newcommand{\FIPfield}{\ensuremath{\bm{\FIP}}}
\newcommand{\ensembleFIP}{\ensuremath{\mathcal{E}_{\FIP}}}
\newcommand{\nSVE}{\ensuremath{n_{\mathrm{SVE}}}}
\newcommand{\nVox}{\ensuremath{n_{\mathrm{vox}}}}
\newcommand{\Qp}[1]{\ensuremath{Q_{#1}}}
\newcommand{\ind}[1]{\ensuremath{{}^{#1}\!}}
\newcommand{\thet}{\ensuremath{\boldsymbol{\uptheta}}}
\newcommand{\T}{\ensuremath{\boldsymbol{\Uptheta}}}
\newcommand{\Ts}{\ensuremath{\boldsymbol{\Uptheta}^\star}}
\newcommand{\TsBO}{\ensuremath{\ind{\text{BO}}\Ts}}
\newcommand{\TsNN}{\ensuremath{\ind{\text{NN}}\Ts}}
\newcommand{\pisur}{\ensuremath{\Hat{\pi}}}
\newcommand{\TSpace}{\ensuremath{\mathcal{T}}}
\newcommand{\TSpaceA}{\ensuremath{\TSpace_\mathcal{A}}}

\newcommand{\N}{\ensuremath{\mathbb{N}}}
\newcommand{\R}{\ensuremath{\mathbb{R}}}
\newcommand{\C}{\ensuremath{\mathcal{C}}}
\newcommand{\Rf}{\ensuremath{\mathcal{R}^\text{FIP}}}
\newcommand{\psipl}{\ensuremath{\psi^\text{pl}}}
\newcommand{\kapeps}{\ensuremath{\kappa}}
\newcommand{\epsbar}{\ensuremath{\bar\varepsilon_{33}}}
\newcommand{\epshat}{\ensuremath{\hat\varepsilon_{33}}}
\newcommand{\p}{\ensuremath{\ve P}}
\newcommand{\pp}{\ensuremath{\ve{p}_{\ve P}}}
\newcommand{\pc}{\ensuremath{p_\C}}
\newcommand{\D}{\ensuremath{\mathcal D}}
\newcommand{\ut}{\ensuremath{\uptheta}}
\newcommand{\vf}{\ensuremath{v_\text{f}}}
\newcommand{\E}{\ensuremath{\bar E}}
\newcommand{\sy}{\ensuremath{\bar{\sigma}_\text{c}}}
\newcommand{\sigy}{\ensuremath{\bar{\sigma}_\text{y}}}

\newcommand{\nD}{\ensuremath{n_\D}}
\newcommand{\NNpar}{\ensuremath{\bm{\upgamma}}}
\newcommand{\lreg}{\ensuremath{\lambda^{\text{reg}}}}
\newcommand{\Ldata}{\ensuremath{\mathcal{L}^{\text{data}}}}
\newcommand{\Lreg}{\ensuremath{\mathcal{L}^{\text{reg}}}}
\newcommand{\nDNN}{\ensuremath{\ind{\text{NN}}n_\D}}
\newcommand{\ngoal}{\ensuremath{n_\text{goal}}}
\newcommand{\CNN}{\ensuremath{\ind{\text{NN}}\C^\star}}
\newcommand{\nmatch}{\ensuremath{n_{\otimes}}}
\newcommand{\nBE}{\ensuremath{\eta}}
\newcommand{\nBEseq}{\ensuremath{\eta^\text{seq}}}
\newcommand{\nmatchavg}{\ensuremath{n_{\otimes}^\text{seq}}}
\newcommand{\nBEsingle}{\ensuremath{\tilde{\eta}^\text{ind}}}
\newcommand{\nruns}{\ensuremath{n_\text{run}}}
\newcommand{\nseeds}{\ensuremath{n_\text{seed}}}
\newcommand{\nperm}{\ensuremath{n_\text{perm}}}
\newcommand{\lDom}{\ensuremath{\ell}}
\newcommand{\median}{\ensuremath{\operatorname*{median}}}
\newcommand{\Cmed}{\ensuremath{\Tilde{\C}^\star}}
\newcommand{\CNNmed}{\ensuremath{\ind{\text{NN}}\Tilde{\C}^\star}}

\usepackage{refcount}
\makeatletter
\def\equationautorefname#1#2\null{%
  Eq.#1(#2\null)%
}
\def\LTL@lastchar#1#2\@nil{%
  \ifx\relax#2\relax\expandafter\@firstoftwo\else\expandafter\@secondoftwo\fi
  {#1}{\LTL@lastchar#2\@nil}%
}
\newcommand{\autorefrange}[2]{%
  \begingroup
  \edef\LTL@last{\getrefnumber{#2}}%
  \hyperref[#1]{Eqs.~(\ref*{#1}--\expandafter\LTL@lastchar\LTL@last\@nil)}%
  \endgroup
}
\makeatother

\newcommand{\Autoref}[1]{%
  \begingroup
  \def\equationautorefname##1##2\null{Eq.##1(##2\null)}%
  \def\subfigureautorefname{Fig.}%
  \def\sectionautorefname{Sec.}%
  \def\subsectionautorefname{Sec.}%
  \def\subsubsectionautorefname{Sec.}%
  \def\appendixautorefname{Appendix}%
  \def\figureautorefname{Fig.}%
  \def\tableautorefname{Tab.}%
  \def\paragraphautorefname{Paragraph}%
  \autoref{#1}%
  \endgroup
}

\title{Data-Efficient Inverse Design of Fatigue-Resistant Spinodoid Metamaterials}
\author{
    Alexander Ra{\ss}loff\\
    Institute of Solid Mechanics\\
    TUD Dresden University of Technology\\
    01062 Dresden, Germany
    \And
    Max Rosenkranz\\
    Institute of Solid Mechanics and\\
    Institute of Artificial Intelligence\\
    TUD Dresden University of Technology\\
    01062 Dresden, Germany
    \And
    Tom Schneider\\
    Institute of Solid Mechanics\\
    TUD Dresden University of Technology\\
    01062 Dresden, Germany
    \And
    Alexandra Otto\\
    Institute of Solid Mechanics\\
    TUD Dresden University of Technology\\
    01062 Dresden, Germany
    \And
    Markus K\"astner\thanks{Corresponding author, email: \texttt{markus.kaestner@tu-dresden.de}.}\\
    Institute of Solid Mechanics\\
    TUD Dresden University of Technology\\
    01062 Dresden, Germany
}
\renewcommand{\shorttitle}{Data-Efficient Inverse Design of Fatigue-Resistant Spinodoid Metamaterials}

\hypersetup{
    pdftitle={Data-Efficient Inverse Design of Fatigue-Resistant Spinodoid Metamaterials},
    pdfsubject={Preprint of original research article},
    pdfauthor={Alexander Rassloff, Max Rosenkranz, Tom Schneider, Alexandra Otto, Markus Kaestner},
    pdfkeywords={Architected materials, Bayesian optimization, Gaussian process regression, Neural network surrogate, Small-data regime, Fatigue indicator parameter},
}

\begin{document}

\twocolumn[
  \begin{@twocolumnfalse}
  \maketitle
  \begin{abstract}
    We design spinodoid metamaterials inversely for fatigue resistance, using an improved Bayesian optimization (BO) framework for the small-data regime.
    Their smooth, bone-like morphologies vary widely within a design space that is only 4D, which makes them attractive for inverse design.
    Fatigue resistance is assessed by a ranking parameter based on fatigue indicator parameters, which is expensive to evaluate and thus calls for a data-efficient approach.
    To quantify the data efficiency of the BO, we compare it on 53 design goals with a global approach that trains a neural-network surrogate once and reuses it to solve any design goal.
    The BO designs spinodoids that are simultaneously fatigue-resistant, light, stiff, and strong.
    Solved independently, a design goal reaches the quality of the surrogate trained on 1000 data points within 31 data points in the median.
    Reusing data across design goals, the BO solves all 53 with fewer data points than the surrogate's training data set and stays the cheaper choice up to about 200 such design goals.
    Where data are this expensive, target-specific BO is thus the method of choice for inverse design.
  \end{abstract}
  \end{@twocolumnfalse}
]


\section{Introduction}\label{sec:Intro}

Tailoring materials to exhibit specific, application-driven properties is of longstanding scientific and industrial interest.
Metamaterials form a particularly attractive class in this regard: rather than through composition alone, their effective behavior is largely governed by their structure on a mesoscopic level, which can be tuned in a multitude of ways \citep{Zheng2023}.
Among them, spinodoid metamaterials stand out.
Motivated by spinodal decomposition, they constitute a special class of stochastic metamaterials without a repeating unit cell, with bone-like, smooth structures \citep{Vidyasagar2018,Soyarslan2018,Hsieh2019,Portela2020,Kumar2020}.
Exploiting the design freedom such materials offer, however, requires identifying a structure that exhibits a desired property, that is, inverting the causal structure--property chain.

This inversion, commonly referred to as \emph{inverse design}, is a promising and increasingly popular route in materials science and engineering \citep{GuoK2021,Lee2024,Liu2025,Ji2026}.
Adapting the classification of \citet{Zheng2023}, two main strategies can be distinguished: direct and indirect approaches.

\emph{Direct} approaches provide a mapping from property to structure.
A first line of work casts this as a \emph{supervised} learning problem.
Tandem neural networks have been used to target the stiffness of spinodoids \citep{Kumar2020,Deng2024}, truss lattices \citep{Bastek2022}, and growth-based cellular metamaterials \citep{VantSant2023}, as well as the surface curvature of porous topologies \citep{Guo2024} and the experimentally measured nonlinear response of lattices \citep{Ha2023}.
A second, increasingly popular line employs \emph{generative} models that learn to sample structures conditioned on the target property.
Generative adversarial networks have been applied to 2D architectures \citep{Mao2020}, spinodoids \citep{Liu2024}, and voxelized Voronoi lattices \citep{Zheng2023a}, variational autoencoders to metamaterial systems \citep{WangL2020}, truss lattices \citep{ZhengL2023}, random networks \citep{Pahlavani2024}, and curved cellular metamaterials \citep{AbuMualla2025}.
More recently, generative and diffusion-based models \citep{Vlassis2023} have addressed the nonlinear response of cellular \citep{Bastek2023}, shell-based \citep{Zheng2026}, and graph-based \citep{Maurizi2025} architectures, the permeability of porous metamaterials \citep{Nguyen2026}, and entire process--structure--property linkages of spinodal microstructures \citep{Generale2025}.

\emph{Indirect} approaches instead use a forward map from structure to property and subsequently employ an optimization step to find a structure yielding the desired property.
They differ mainly in this optimization step.
\emph{Gradient-based} optimization of differentiable, often global surrogates has been used for the elastic response of spinodoids \citep{Zheng2021,Senhora2022,Deng2026,Rosenkranz2025,Otto2025} and two-phase composites \citep{ChenGu2020,Keshav2026a}, as well as for the stress--strain response of metamaterials \citep{Li2023} and spinodoids in an experimental context \citep{Thakolkaran2025}.
\emph{Gradient-free, evolutionary} schemes, such as genetic algorithms, have instead been employed for spinodoid bone scaffolds \citep{Wang2025}, the anisotropy of spinodal metamaterials \citep{Mandolesi2026}, the nonlinear response of planar metamaterials \citep{DengB2022}, the thermomechanical properties of dual-phase spinodoids \citep{Yildiz2026}, acoustic impedance matching \citep{KarimiMahabadi2026}, and the elasto-plastic response of bio-inspired staggered composites \citep{Wu2026}.
\emph{Bayesian} optimization (BO), finally, has proven effective for metamaterial and lattice design in simulations \citep{Vangelatos2021,Sheikh2022,Kuszczak2023,Gongora2024,Serles2025} and autonomous experiments \citep{Gongora2020,Snapp2024,PerroniScharf2025}, including the elastic design of spinodoids \citep{Rassloff2025} and expensive nonlinear objectives such as the crush energy absorption of spinodoids \citep{Kansara2025,Guo2026} and interface design in bio-inspired composites \citep{Zhang2025}.
It connects to broader Bayesian perspectives on inverse problems in mechanics \citep{Bessa2019,Danesh2026,Ranftl2026}.
Beyond structure--property design, indirect schemes extend naturally to related process--structure--property design tasks, as demonstrated by \citet{Morand2024} for crystallographic textures and by \citet{Al-Falahat2026} for heat-treatment design targeting fatigue strength in steels.

Data availability is a central bottleneck.
Approaches that rely on a \emph{global} model -- covering the entire design space -- offer near-instantaneous inference once the model is established, but are data-hungry in training: this holds for the direct approaches above, which typically require thousands to millions of structure--property pairs \citep{Kumar2020,Bastek2022,VantSant2023,Liu2024}, and equally for indirect schemes that first train a global forward surrogate and subsequently optimize over it.
In contrast, \emph{local}, target-specific schemes explore the design space iteratively around the individual design goal and can therefore operate on far fewer data points.
Prominent examples are evolutionary algorithms and BO.
This distinction becomes decisive beyond linear elasticity, where each evaluation (numerical simulation or physical experiment) demands considerable effort, so that the affordable number of structure--property pairs limits what can be designed.
Among these local strategies, BO is particularly well suited to this small-data regime \citep{Shahriari2016,Frazier2018}.
Benchmarks in materials science have quantified the acceleration of BO and related sequential-learning schemes over random sampling \citep{Rohr2020,Liang2021}, but not relative to a global surrogate-based approach.

Spinodoids are a natural fit for this setting, as their design freedom rests on a compact parametrization: following \citet{Kumar2020}, who introduced the anisotropic spinodoid class, three cone angles governing the morphological anisotropy and a volume fraction suffice to span a rich design space with seamlessly tunable properties.
Combining this low-dimensional 4D design space with large morphological variability, spinodoids have been inversely designed predominantly for elastic properties \citep{Kumar2020,Zheng2021,Liu2024,Deng2024,Golnary2024,Park2026,Rassloff2025,Rosenkranz2025,Otto2025} and, more recently, for elasto-plastic stress--strain responses \citep{Thakolkaran2025,Kansara2026}.
Their nonlinear behavior, including yield, energy absorption, and failure, has been characterized experimentally and numerically \citep{Hsieh2019,GuellIzard2019,Viet2023,Dhulipala2025,Stampa2025,Abubaker2026,Viet2026}, and data-efficient, uncertainty-aware surrogates have been proposed \citep{Jin2025,Park2026,You2026}.

Properties that address fatigue resistance have received considerably less attention, both for architected materials in general \citep{Benedetti2021,Znidaric2025,Xin2025}, although smooth, sheet-based geometries have shown high fatigue resistance \citep{Bobbert2017}, and for spinodoids in particular, in part because their assessment is expensive \citep{Benedetti2021}.
Fatigue-oriented design has emerged only recently, e.g., via topology optimization under high-cycle fatigue constraints \citep{Ni2024,ZhangX2026,Gu2026,Chen2026}, surrogate-based optimization of lattice infills \citep{Trudel2021}, static peak-stress proxies \citep{Hsieh2021,Pahlavani2024}, and BO of auxetic metamaterials for low-cycle fatigue life \citep{Kang2025}.

In this work, we address this gap.
We inversely design spinodoid metamaterials with respect to their fatigue resistance, going beyond elastic and static properties.
As a representative expensive-to-evaluate target property, we employ the concept of fatigue indicator parameters (FIPs) based on accumulated plastic strain \citep{Manonukul2004,shenoy2007}.
Using extreme-value, ensemble-based statistics \citep{Refai2020,Paulson2018}, we derive a scalar fatigue ranking parameter.
By improving the efficiency of our previous BO framework \citep{Rassloff2025}, we render the inverse design of such expensive properties practically feasible.

To put the efficiency of this local, data-efficient scheme into perspective, we contrast it with a second indirect strategy that serves as a benchmark: a \emph{global scheme} that trains a neural-network surrogate once and then performs fast gradient-based optimization for any target.
Whereas the BO scheme builds a Gaussian-process surrogate on the fly around each individual design goal, the global scheme amortizes a large upfront training effort across all targets.
Across a set of \num{53} distinct design goals, we systematically compare both regarding accuracy and computational cost.
The contributions of this work are threefold:
\begin{enumerate}[\textit{(\roman*)}]
  \item Inverse design of spinodoids for fatigue resistance, assessed by a FIP-based ranking parameter from cyclic full-field simulations, with an efficient BO framework.
  \item A break-even analysis that compares the target-specific BO with a global surrogate-based approach at equal design quality, counted in data points, applied to \num{53} design goals.
  \item An analysis of how the fatigue resistance of spinodoids depends on their morphology and volume fraction, including the local mechanisms behind it.
\end{enumerate}

\Autoref{sec:Methods} introduces the BO and the surrogate-based approach as well as the use case of fatigue-resistant spinodoids.
\Autoref{sec:Result} presents the ensemble of design goals and the inverse-design studies, including a break-even analysis and an overall comparison of the two approaches.
Finally, \autoref{sec:Discussion} summarizes the findings and discusses directions for future research.

\paragraph{Notation} In the following, vectors and arrays are indicated by bold, upright letters ($\ve{x},\:\bm{\upxi}$), their indexed coordinates by non-bold, upright letters ($\text{x}_i,\:\upxi_i$), and other scalar quantities by italic letters ($n,\:\beta$).
In the present work, we consider only the morphology of spinodoid materials and hereafter refer to it as structure.

\section{Methods}\label{sec:Methods}
This section introduces the two inverse-design strategies, namely, the Bayesian optimization (BO) approach and the surrogate-based approach in \autoref{sub:Methods:BO} and \autoref{sub:Methods:NN}, respectively.
Both are applied to design fatigue-resistant spinodoid metamaterials as described in \autoref{sub:Methods:use_case}.
On this basis, \autoref{sub:Methods:comparison} establishes the common footing and quantities on which both approaches are compared.

Both strategies aim at the same goal: finding a structure that exhibits desired properties.
The structure is not described directly, but through $n_{\T}$ design parameters $\T \in \TSpace$ from a design space $\TSpace \subseteq \R^{n_{\T}}$.
Evaluating the structure, by simulation or experiment, yields an array of $n_{\p}$ properties $\p \in \mathcal{P}$ from a property space $\mathcal{P} \subseteq \R^{n_{\p}}$.
Both are thus linked by the \emph{forward map}, often called structure--property linkage,
\begin{equation}\label{eq:forward}
  \pi: \TSpace \rightarrow \mathcal{P}, \quad \T \mapsto \p = \pi(\T)\,,
\end{equation}
which is typically nonlinear and expensive to evaluate.
How well a design meets a given design goal is measured by a scalar \emph{cost function}
\begin{equation}\label{eq:cost}
  f_{\C}: \mathcal{P} \times \TSpace \rightarrow \R, \quad (\p,\, \T) \mapsto \C = f_{\C}\left(\p,\, \T\right)\,.
\end{equation}
While the cost function is typically defined in terms of the properties $\p$, it may also depend on the design parameters $\T$ to softly penalize, for instance, extreme or unfavorable designs.
Inverse design then amounts to finding optimal design parameters
\begin{equation}\label{eq:problem}
  \Ts \coloneqq \underset{\T \in \TSpace}{\amin} \, f_{\C}\!\left( \pi(\T), \T \right)\,,
\end{equation}
that minimize this cost based on a data set $\D \coloneqq \left\{ \left( \ind{i}\T,\, \ind{i}\p \right) \right\}_{i=1}^{n_{\D}}$ of $n_{\D}$ design parameters and corresponding properties $\ind{i}\p = \pi(\ind{i}\T)$.
We compare two strategies that differ in how these data are acquired and used to solve \autoref{eq:problem}.

\subsection{Bayesian optimization approach}\label{sub:Methods:BO}
  BO can be a data-efficient and target-specific approach to solve the inverse design problem given in \autoref{eq:problem}.
  We showed that it is well suited to design spinodoids with respect to their elastic properties \citep{Rassloff2025}.
  The basic idea of a BO inverse design loop is illustrated in \autoref{fig:BO_loop}:
  \begin{figure}
    \centering
    \includegraphics[width=\columnwidth]{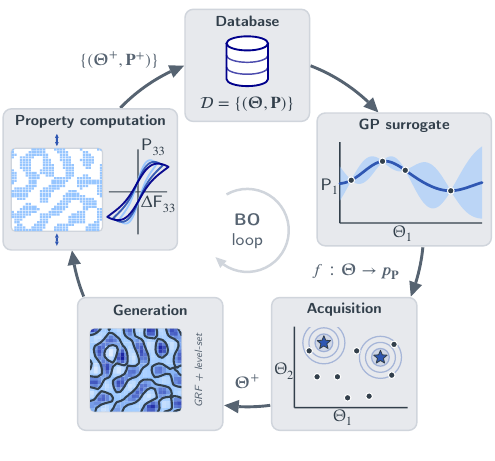}
    \caption{Schematic of the BO workflow for inverse design.
    From the current data $\D$ a probabilistic Gaussian process (GP) surrogate model $f$ is built.
    Then, an acquisition function is used to determine a set of promising design parameters $\{\T^+\}$ to evaluate next.
    Now, a structure is created from each of these parameters via a Gaussian random field (GRF)-based approach, and the corresponding properties $\p$ are computed.
    This process yields a set of new data points $\left\{ \left( \T^+,\, \p^+ \right) \right\}$ that are added to the existing data set.
    With this updated data set, the process is repeated and continues until a stopping criterion is met. }\label{fig:BO_loop}
  \end{figure}
  Based on a small initial data set $\D_0 \coloneqq \left\{ \left( \ind{i}\T,\, \ind{i}\p \right) \right\}_{i=1}^{n_0}$, a probabilistic surrogate model is set up by \emph{Gaussian process regression (GPR)}.
  This forward map and an \emph{acquisition criterion} are then used in the acquisition step, the actual BO, to select a batch of $q$ design parameters $\left\{ \ind{j} \T^+ \right\}_{j=1}^{q}$ to investigate next.
  In the following generation step, simulation domains are created from these design parameters.
  Finally, numerical simulations are performed on these domains to obtain the corresponding properties $\left\{ \ind{j} \p^+ \right\}_{j=1}^{q}$.
  The so acquired new set of design parameters and properties $\D_+ \coloneqq \left\{ \left( \ind{j} \T^+,\, \ind{j} \p^+ \right) \right\}_{j=1}^{q}$ is then added to the data set $\D_0$ to form an updated data set $\D_1 \coloneqq \D_0 \cup \D_+$.
  This loop is repeated until a stopping criterion is met, e.g., a sufficiently low cost function value or a maximum number of iterations.

  Two changes notably improved the efficiency of our BO approach compared to our previous work \citep{Rassloff2025}: \emph{(i)} instead of roughly approximating the covariance matrix of the cost function, we estimate its distribution by Monte Carlo (MC) sampling, and \emph{(ii)}, specific to the spinodoid use case, we use periodic volume elements.
  Refer to \autoref{app:efficiency} for details and an example.

  \paragraph{GP-based surrogate model}
  A BO needs a probabilistic model to predict not only the objective's scalar value $\C$ but also its distribution $\pc$.
  Typically, GPR is used.
  Gaussian processes (GPs) are nonparametric, probabilistic models fully defined by a mean function $\mu (\T)$ and a covariance or kernel function $k (\T, \T')$.
  They are commonly denoted as
  \begin{equation*}
    f \sim \mathcal{GP} \left( \mu \left( \T \right), k\left(\T, \T'\right) \right)\,.
  \end{equation*}
  Here, $f$ is the unknown function to be modeled, read as ``$f$ is distributed as a GP'': its values at any finite set of inputs are jointly Gaussian.
  Please refer to \citep{Quadrianto2010,RasmussenWilliams2006} for more details on GPR.

  There are two ways to set up a GP for the optimization's objective, i.e., the cost $\C$: \emph{(i)} modeling the cost directly, i.e., computing the cost for each data point and fitting a single GP to it,
  \begin{equation*}
    \pc \sim \mathcal{GP} \left( \mu \left( \T \right), k\left(\T, \T'\right) \right)\,,
  \end{equation*}
  or \emph{(ii)} modeling the properties, i.e., fitting one GP per property and computing the cost distribution from the predicted properties,
  \begin{equation}\label{eq:gpr-prop}
    \begin{aligned}
      p_{\text{P}_i} (\T) &\sim \mathcal{GP} \left( \mu_i \left( \T \right), k_i\left(\T, \T'\right) \right) , \quad i = 1, \ldots, n_{\p}\,, \\
      \pc (\T) &\coloneqq f_\C\!\left( \pp(\T), \T \right)\,,
    \end{aligned}
  \end{equation}
  where $\pp \coloneqq \left( p_{\text{P}_1},\, \ldots,\, p_{\text{P}_{n_{\p}}} \right)$ collects $n_{\p}$ independent GPs, one per property, each with its own mean function $\mu_i$ and kernel $k_i$.

  While \emph{(i)} is straightforward, it is less efficient: it discards the known analytic form of the cost function $f_\C$, cf.\ \autoref{eq:cost}, and instead requires the GP to implicitly learn the potentially nonlinear composite map $f_\C \circ \pi (\T)$ as a black box.
  Approach \emph{(ii)}, on the other hand, is usually more data-efficient \citep{Astudillo2019}, as it only has to approximate the actually unknown structure--property linkage $\pi$ and uses the known formulation of $f_\C$ directly.
  However, a pushforward of the Gaussian property distribution $\pp$ through the nonlinear $f_\C$ is generally not Gaussian anymore, and $\pc$ might not even have a closed form.
  We therefore use an MC sampling approach to estimate $\pc$ from $\pp$.

  For the present work, we use a constant mean function $\mu(\T) = \mu_0$ and a radial basis function (RBF) kernel
  \begin{equation*}
    k_{\text{RBF}}(\T, \T') \coloneqq a_\text{scale} \exp\!\left( -\frac{1}{2}
    (\T - \T')^\top \ve{l}^{-2} (\T - \T') \right)\,,
  \end{equation*}
  where $a_\text{scale}$ is a scaling parameter and $\ve {l}$ is a lengthscale array.
  The hyperparameters $\mu_0$, $a_\text{scale}$, $\ve l$, and a noise parameter are obtained as maximum a posteriori estimates, i.e., by maximizing the log-marginal likelihood of the GP together with priors on the hyperparameters.

  \paragraph{Bayesian optimization}
  For the actual optimization an acquisition function
  \begin{equation*}
    f_{\alpha}: \TSpace \to \R, \quad \T \mapsto \alpha = \alpha(\T)
  \end{equation*}
   is used to select the next points to evaluate.
   Its choice determines the exploration-exploitation trade-off of the optimization.
   In this work we use the expected improvement (EI) \emph{acquisition function}
  \begin{equation}\label{eq:EI}
    \alpha_{\text{EI}}(\T) \coloneqq \mathbb{E} \left[ \Macaulay{ \C^\star - \C } \mid \C \sim \pc \left( \T \right) \right]\,,
  \end{equation}
  where $\C^\star$ is the best cost value observed so far, and $\Macaulay{x} \coloneqq \max(x, 0)$ is the Macaulay bracket.
  The EI acquisition function favors points with a low predicted mean cost and/or a high predicted variance, thus balancing exploration and exploitation.

  The next point to evaluate
  \begin{equation*}
    \T^+ \coloneqq \underset{\T \in \TSpace}{\amax} \, \alpha(\T)
  \end{equation*}
   is then selected by maximizing the acquisition function.
   For a faster and parallel design process, we use a batched version of the EI acquisition function.
   First, an MC approach is used to approximate \autoref{eq:EI} by
  \begin{equation}\label{eq:acq_MC}
    \alpha_{\text{EI}}(\T) \approx \dfrac{1}{N} \sum_{i=1}^N \Macaulay{ \C^\star-\C_i }\,, \quad \C_i \sim \pc(\T)
  \end{equation}
  via sampling of $N$ cost values $\C_i$ from the predicted distribution at $\T$.
  To select a batch of $q$ candidate points $\{\T_1,\, \ldots,\, \T_q\}$, \autoref{eq:acq_MC} is extended to the batch (or ``q-EI'') acquisition function
  \begin{equation}\label{eq:qEI}
    \alpha_\text{EI}^\text{b}(\T_1, \ldots, \T_q) \approx \dfrac{1}{N} \sum_{i=1}^N \max_{j=1,\ldots,q} \Macaulay{ \C^\star - \C_{ij} }\,,
  \end{equation}
  where, for each of the $N$ MC draws $i$, the costs $\C_{i1}, \ldots, \C_{iq}$ are sampled jointly from the $q$-dimensional posterior at $\T_1, \ldots, \T_q$, so that correlations between the candidates are accounted for.

  In the end, the best structure
  \begin{equation}\label{eq:BO_best}
    \TsBO(n_\D) \coloneqq \ind{i^\star}\T, \quad i^\star(n_\D) \coloneqq \underset{i=1, \ldots, n_{\D}}{\amin} \, f_{\C}\!\left( \ind{i}\p, \ind{i}\T \right)
  \end{equation}
  is selected from all evaluated candidates, i.e., the one with the lowest cost value $\C$, where $i^\star$ is the index of the best structure among the first $n_{\D}$ data points, with $n_{\D} = |\D|$ for the final data set $\D$.

\subsection{Surrogate-based approach}\label{sub:Methods:NN}

Unlike BO or similar iterative schemes, which require a new simulation or experiment at every iteration, the surrogate-based approach does not rely on simulations or experiments to predict new effective properties at every step of the inverse design loop.
Instead, a pre-calibrated surrogate model $\pisur$, i.e., a mapping
\begin{equation*}
  \pisur: \TSpace \rightarrow \mathcal{P}, \quad \T \mapsto \p = \pisur(\T) \approx \pi(\T)
\end{equation*}
that approximates the exact but computationally expensive forward map $\pi$ with sufficient accuracy for the whole design space, can considerably simplify and accelerate inverse design.
The basic requirements for the usefulness of such a model are accuracy of the model as well as computationally inexpensive inference.
If the surrogate is additionally differentiable with respect to the design parameters, gradient-based optimization methods can be applied.

The approach is illustrated in \autoref{fig:NN}:
\begin{figure}
  \centering
  \includegraphics[width=\columnwidth]{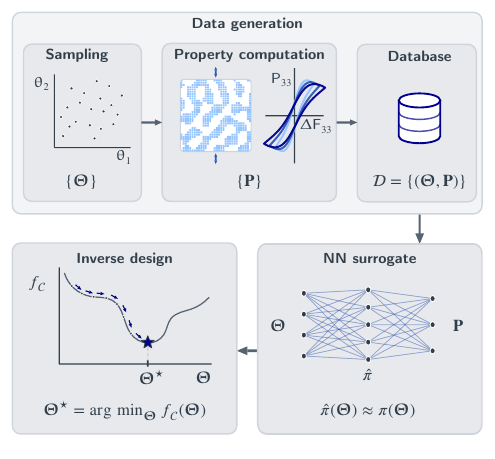}
  \caption{Schematic of the surrogate-based inverse design workflow: based on a pre-computed data set $\D$, the parameters of a neural network (NN) are calibrated to obtain a differentiable surrogate model for the forward map with short inference time.
  Using this surrogate, solving the optimization problem for a specific design goal does not require new expensive simulations or experiments, making it computationally inexpensive.}\label{fig:NN}
\end{figure}
based on a sufficiently large data set $\D$, the free parameters $\NNpar$ of the surrogate model are adjusted within an optimization problem such that the surrogate describes the data set as accurately as possible.
This is done before starting the actual inverse design loop.
This model $\pisur$ then replaces the exact forward map $\pi$ inside the cost function.
The inverse design problem can then be solved by minimizing the cost function $f_{\C}$ by not only using the function values $f_{\C}(\p, \T)$ but also the gradients of the cost function $\nabla_{\T}f_{\C}(\p, \T)$ with respect to the design parameters $\T$.
Evaluating the cost function and computing the gradients requires negligible computational effort compared to evaluating the exact structure--property mapping $\pi$.
However, high computational cost arises from generating a sufficiently large data set for calibrating the surrogate model beforehand.

This approach is particularly attractive when the design space to be covered is low-dimensional and thus the required data set size is manageable.
Neural networks (NN) are a common choice for the architecture of the surrogate model owing to their approximation capabilities.

\paragraph{NN-based surrogate model}\label{par:Methods:NN:Surrogate}
In principle, any parametrized differentiable function with sufficient flexibility to approximate the forward map $\pi$ of \autoref{eq:forward} to the desired accuracy may be employed as a surrogate model.
Feedforward NNs are a natural choice for an ansatz function for this purpose due to their expressive power.
In its most simple form, the parameters $\NNpar \coloneqq \{\ve{w}_l,\, \ve{b}_l\}_{l=1}^{n_\text{layer}}$ comprise weight matrices $\ve{w}_l$ and bias vectors $\ve{b}_l$ for each layer $l=1,\ldots,n_\text{layer}$ of the NN.
Independent of the specific ansatz function, the calibration of the surrogate model is formulated as the minimization of a suitable loss function $\mathcal{L}$ with respect to the model parameters,
\begin{gather}
  \hat{\NNpar} \coloneqq \underset{\NNpar}{\operatorname{arg\,min}}\;\mathcal{L}(\NNpar;\D)\quad, \quad\text{where} \notag \\
  \label{eq:loss_general}
  \mathcal{L}(\NNpar; \D) \coloneqq \frac{1}{|\D|}\sum_{(\T,\,\p)\in\D}\left\| \pisur(\T) - \p \right\|^2
\end{gather}
with some suitable norm $\|\circ\|$, yielding a calibrated model $\pisur$ with parameters $\hat{\NNpar}$ that can be evaluated at low computational cost and for which gradients can be obtained efficiently through automatic differentiation, as provided by modern machine-learning frameworks.
Since the calibrated parameters $\hat{\NNpar}$, and thus the accuracy of the surrogate, are determined by the data set the model was calibrated on, the surrogate is written as $\pisur(\T; \nD)$ in the following, where the semicolon separates the design parameters as the argument of the mapping from the size $\nD = |\D|$ of the underlying data set as its parameter.

In its basic form, the NN is essentially a flexible function approximator without any explicit knowledge of the underlying physics.
Since the mapping between design parameters and physical properties may be subject to physical or structure-related geometrical constraints, more sophisticated model architectures can be advantageous.
In the present work, however, we leave the model unconstrained, consistent with the surrogate model that is generated in the Bayesian optimization procedure.

\paragraph{Gradient-based inverse design}
The inverse design problem is formulated as a minimization task of the form
\begin{equation}
  \label{eq:optptob_nn}
  \ind{\text{NN}} \Ts\!\left( \nD \right) \coloneqq \underset{\T \in \TSpace}{\amin} \, \, f_{\C}\!\left( \pisur(\T; \nD), \T \right)\,,
\end{equation}
where in comparison to \autoref{eq:problem}, the forward map $\pi$ is replaced with the surrogate $\pisur$.
As the surrogate is fully differentiable, gradient-based optimizers can be employed to solve \autoref{eq:optptob_nn} efficiently.
However, as the forward prediction relies on the surrogate, the quality of this surrogate strongly influences the found solution.
The design $\TsNN$ therefore inherits the dependence on the size $\nD$ of the training data set, which is why it is carried along explicitly.
Creating a sufficiently accurate model and validating the found solution $\TsNN(\nD)$ using the actual forward map $\pi$ is therefore essential.

\subsection{Inverse design of fatigue-resistant spinodoids}\label{sub:Methods:use_case}
  We apply both inverse design approaches from \autoref{sub:Methods:BO} and \autoref{sub:Methods:NN} to the inverse design of fatigue-resistant spinodoid metamaterials.
  Spinodoids are a special class of stochastic metamaterials without a repeating unit cell, with bone-like, smooth surfaces.
  Please refer to \autoref{app:Spino} for more details on spinodoids and their generation.
  Spinodoids are parametrized by three cone half-angles $\ut_1, \ut_2, \ut_3 \in \TSpace^{(\ut)}$, which govern the morphological anisotropy, and the volume fraction \nobr{\vf \in \TSpace^{(\vf)}} of solid material, with
  \begin{subequations}\label{eq:DesignSpaceSets}
    \begin{align}
      \TSpace^{(\ut)} &\coloneqq \left\{ 0 \right\} \cup \left\{ x \in \R \mid \qty{15}{\degree} \leq x \leq \qty{90}{\degree} \right\}\,, \label{eq:DesignSpaceSets:ut}\\
      \TSpace^{(\vf)} &\coloneqq \left\{ x \in \R \mid 0.3 \leq x \leq 1 \right\}\,. \label{eq:DesignSpaceSets:vf}
    \end{align}
  \end{subequations}
  They are collected in the design vector
  \begin{equation}\label{eq:DesignVector}
    \T \coloneqq \left( \thet,\, \vf \right) , \qquad \thet \coloneqq \left( \ut_1,\, \ut_2,\, \ut_3 \right)\,,
  \end{equation}
  whose admissible values form the design space
  \begin{equation}\label{eq:DesignSpaceFull}
    \TSpace \coloneqq \left[ \left( \TSpace^{(\ut)} \right)^3 \setminus \left\{ \ve{0} \right\} \right] \times \TSpace^{(\vf)} \subset \R^4\,.
  \end{equation}
  A vanishing angle reduces the corresponding cone of wave directions to a narrow residual band, cf.\ \autoref{app:Spino}, and at least one cone is required to generate a structure, so the all-zero case is excluded.
  Together with the gap in $\TSpace^{(\ut)}$, this renders $\TSpace$ disconnected, cf.\ \autoref{app:Spino}.

  We employ the concept of fatigue indicator parameters (FIPs) based on the accumulated plastic strain to assess the susceptibility of a structure to fatigue.
  The FIP is computed voxel-wise for each spinodoid structure and then aggregated over an ensemble of structures to derive a scalar fatigue ranking parameter $\Rf$ as detailed in \autoref{app:Simu:Rank}.
  Additionally, we compute the effective Young's modulus $\E$ and the cyclic stress $\sy$ in the $z$-direction ($z \equiv \mathrm{x}_3$), which here serves as a well-defined proxy for the yield strength, cf.\ \autoref{app:Simu:DAMASK}.

  The design goal is defined through a cost function as defined in \autoref{eq:cost}.
  A modular, composite formulation allows combining multiple objectives, e.g., to minimize the fatigue ranking parameter $\Rf$ while maximizing the effective Young's modulus $\E$.
  This enables a large set of distinct design goals -- a prerequisite for a fair comparison between the BO and the surrogate-based approach.
  Concretely, we formulate the cost function as a weighted sum of base objectives $f_i$, each mapping a single component $\vc{Y}_i$ of the property--design-parameter vector
  \begin{equation}\label{eq:Y}
    \ve{Y} \coloneqq \left( \p,\, \T \right) \in \mathcal{P} \times \TSpace \subseteq \R^{n_{\ve{Y}}}\,, \quad n_{\ve{Y}} \coloneqq n_{\p} + n_{\T}\,,
  \end{equation}
  onto a scalar cost,
  \begin{equation}\label{eq:composite}
    f_\C(\ve{Y}) \coloneqq \sum_{i=1}^{n_{\ve{Y}}} w_i \, f_i(\mathrm{Y}_i; \vc Y_i^\text{ref})\,,
  \end{equation}
  with a weight $w_i \in \R$ and a reference value $\vc{Y}_i^{\mathrm{ref}}$ per base objective.

  Every base objective measures a quantity $Y$ against its reference value $Y^{\mathrm{ref}}$, the one-sided objectives through the \emph{relative residual}
  \begin{equation*}
    r(Y;\,Y^{\mathrm{ref}}) \coloneqq \frac{Y}{Y^{\mathrm{ref}}} - 1\,,
  \end{equation*}
  which is negative below and positive above the reference value.
  We use the following four base objective types,
  \begin{subequations}\label{eq:Cost}
    \begin{align}
      f^{\mathrm{Id}}(Y;\,Y^{\mathrm{ref}}) &\coloneqq \frac{Y}{Y^{\mathrm{ref}}}\,, \label{eq:CostId}\\
      f^{\mathrm{Sq}}(Y;\,Y^{\mathrm{ref}}) &\coloneqq \left( Y - Y^{\mathrm{ref}} \right)^2 \left[Y\right]^{-2}\,, \label{eq:CostSq}\\
      f^{\mathrm{M}\pm}(Y;\,Y^{\mathrm{ref}}) &\coloneqq \Macaulay{ \pm\,r }\,, \label{eq:CostMK}\\
      f^{\mathrm{ME}\pm}(Y;\,Y^{\mathrm{ref}}) &\coloneqq \exp\!\left( \Macaulay{ \pm \,r } \right) - 1\,. \label{eq:CostExpMK}
    \end{align}
  \end{subequations}
  The \emph{identity objective} of \autoref{eq:CostId} serves the simple minimization or maximization of a parameter, where the reference value renders the objective dimensionless and thereby makes the weights $w_i$ comparable across quantities of different magnitude and unit.
  The \emph{squared objective}\footnote{In contrast to the other objective types, the squared objective acts on the absolute deviation, made dimensionless by the unit $[Y]$ of the quantity, as an admissible deviation from a target value is commonly stated in the unit of the quantity itself.} of \autoref{eq:CostSq} penalizes deviations from $Y^{\mathrm{ref}}$ on both sides, whereas the \emph{Macaulay objective} of \autoref{eq:CostMK} penalizes a deviation one-sidedly, above ($+$) or below ($-$) the reference.
  The \emph{exponential Macaulay objective} of \autoref{eq:CostExpMK} acts one-sidedly as well, but penalizes such a deviation harder.

\subsection{Comparing both approaches}\label{sub:Methods:comparison}

We compare both approaches on the resource that limits them for the use case at hand: the number of evaluations of the true forward map $\pi$, cf.\ \autoref{eq:forward}.
A single evaluation requires the full-field simulation of an ensemble of volume elements, cf.\ \autoref{app:Simu}, whereas every other contribution -- generating the structures, calibrating the surrogates, maximizing the acquisition function, and the gradient-based optimization itself -- is negligible in comparison, cf.\ \autoref{app:Cost} for details on the computational costs.
The size $n_\D$ of the data set an approach has to acquire is therefore the currency in which both are priced.
Where the two have to be distinguished, $n_\D$ denotes the budget of the BO and $\nDNN$ the training data set size of the surrogate-based approach.

\paragraph{Equal quality}
Comparing what two approaches cost is only meaningful at equal quality, which we therefore measure for both with the same cost function $f_\C$ and with the true forward map $\pi$ rather than with either surrogate.
The surrogate-based approach yields a single design $\TsNN(\nD)$ as the optimum, cf.\ \autoref{eq:optptob_nn}, of cost
\begin{equation}\label{eq:C_NN}
  \CNN\!\left( \nD \right) \coloneqq f_\C\!\left( \pi\!\left( \TsNN(\nD) \right), \TsNN(\nD) \right)\,,
\end{equation}
whereas one BO run yields a whole sequence of designs and is therefore characterized by its best design found so far, $\TsBO(n_\D)$, cf.\ \autoref{eq:BO_best}, and the corresponding cost
\begin{equation}\label{eq:C_best}
  \ind{\text{BO}}\C^\star(n_\D) \coloneqq f_\C\!\left( \ind{i^\star}\p, \ind{i^\star}\T \right) = \min_{i=1,\ldots,n_\D} \, f_\C\!\left( \ind{i}\p, \ind{i}\T \right)\,,
\end{equation}
a monotonically decreasing function of the budget $n_\D$ already spent.

Both are single realizations of a stochastic process, as a BO run depends on its initial data set and a surrogate on the initialization of its calibration.
For this reason, we solve every design goal in $\nruns$ independent BO runs and with $\nseeds$ independently calibrated surrogates per training data set size.
The two approaches enter the comparison then through their medians
\begin{equation*}
  \begin{aligned}
    \ind{\text{BO}}\Cmed(n_\D) &\coloneqq \median_{j=1,\ldots,\nruns} \, \ind{\text{BO}}\C_j^\star(n_\D) \\[2pt]
    \CNNmed\!\left( \nD \right) &\coloneqq \median_{k=1,\ldots,\nseeds} \, \CNN_k\!\left( \nD \right)
  \end{aligned}
\end{equation*}
over these realizations.
The \emph{matching budget}
\begin{equation}\label{eq:nmatch}
  \begin{split}
    \nmatch\!\left( \nDNN \right) \coloneqq \min \Big\{ n_\D \; \Big| \; \ind{\text{BO}}\Cmed(n_\D) \leq{} & \CNNmed\!\left( \nDNN \right) \\
    & + \epsilon \left| \CNNmed\!\left( \nDNN \right) \right| \Big\}
  \end{split}
\end{equation}
is then the smallest budget at which the median BO trajectory reaches the median cost of the surrogate-based designs, up to a small relative tolerance $\epsilon = 10^{-4}$ that accounts for numerical round-off. In other words, it is the budget at which both approaches are compared on equal quality.\footnote{This criterion is strict and thus conservative toward the BO, as the fatigue ranking parameter is subject to a sampling uncertainty, cf.\ \autoref{fig:BO_bootstrapping}. The selection of the best BO design among such noisy evaluations acts in the opposite direction, cf.\ \hyperref[item:selection_bias]{item~\emph{(vi)}} of the scope of the comparison below.}

\paragraph{Break-even number}
The two approaches spend their budget in fundamentally different ways.
The BO approach of \autoref{sub:Methods:BO} is \emph{target-specific}: its data set is acquired around one design goal, wherefore every additional design goal costs a further BO run.
The surrogate-based approach of \autoref{sub:Methods:NN} is \emph{global}: it pays once for a training data set of $\nDNN$ data points and reuses the calibrated surrogate for every design goal.
Solving $\ngoal$ design goals therefore costs
\begin{subequations}\label{eq:cost_model}
  \begin{align}
    \ind{\text{BO}}n_\D^\text{tot}\!\left( \ngoal; \nDNN \right) &\coloneqq \ngoal \, \nmatch\!\left( \nDNN \right)\,, \label{eq:cost_model:BO}\\
    \ind{\text{NN}}n_\D^\text{tot}\!\left( \ngoal; \nDNN \right) &\coloneqq \nDNN + \ngoal\,, \label{eq:cost_model:NN}
  \end{align}
\end{subequations}
that is, a budget that grows by $\nmatch$ per design goal against one that grows only by the verification of each surrogate design with the true forward map $\pi$.
Equating both yields the \emph{break-even number} \nBE
\begin{equation}\label{eq:nBE}
  \begin{aligned}
    \ind{\text{BO}}n_\D^\text{tot}\!\left( \nBE; \nDNN \right) &\overset{!}{=} \ind{\text{NN}}n_\D^\text{tot}\!\left( \nBE; \nDNN \right) \\[2pt]
    \Rightarrow \quad \nBE\!\left( \nDNN \right) &\coloneqq \frac{\nDNN}{\nmatch\!\left( \nDNN \right) - 1}\,,
  \end{aligned}
\end{equation}
i.e., the number of design goals at which both approaches consume the same budget.

As a ratio of two budgets, $\nBE$ might be read as an efficiency, i.e., the BO being $\nBE$ times more data-efficient than the surrogate-based approach.
This holds for a single design goal only, however, and $\nBE$ is better considered as the number of design goals beyond which the surrogate's training budget pays off.
For fewer than $\nBE$ design goals, the target-specific BO approach is the cheaper choice.

\paragraph{Reusing data across design goals}
\Autoref{eq:cost_model} treats the design goals as independent: every BO run starts from its own initial data set $\D_0$ and its data are discarded once the design goal is met.
For the BO this is a conservative reading, as the acquired data are ordinary structure--property pairs that stay valid for any other design goal.\footnote{As the GPs model the properties rather than the cost, cf.\ \autoref{eq:gpr-prop}, these data enter a later run directly, without modeling correlations between tasks as in multi-task BO \citep{Swersky2013}.}
Solving $\ngoal$ design goals \emph{in sequence}, each run starting from the data set its predecessors have accumulated rather than from a fresh initial data set, requires a total of $n_\D^\text{seq}(\ngoal)$ data points, or
\begin{equation}\label{eq:nmatch_seq}
  \nmatchavg\!\left( \ngoal \right) \coloneqq \frac{n_\D^\text{seq}\!\left( \ngoal \right)}{\ngoal}
\end{equation}
on average per design goal, which takes the place of the matching budget $\nmatch$ of the independent studies.
Typically $\nmatchavg < \nmatch$, and the more so the longer the sequence: the accumulated data set covers a growing part of the design space, so later design goals are met with few or no additional evaluations of $\pi$.
This is the typical behavior of a stochastic process, however, not a bound.\footnote{As the order of the design goals, the first initial data set and the acquisition are random, and early data need not be informative for later design goals, a short sequence can even exceed the $\ngoal \, \nmatch$ of the independent studies.
We therefore evaluate $\nperm$ permutations of the ensemble in \autoref{sub:Result:Seq}.} Substituting $\nmatchavg$ for $\nmatch$ in \autoref{eq:nBE} yields the sequential break-even number
\begin{equation}\label{eq:nBEseq}
  \nBEseq\!\left( \ngoal \right) \coloneqq \frac{\nDNN}{\nmatchavg\!\left( \ngoal \right) - 1}\,,
\end{equation}
the number of design goals that are solved for the price of the surrogate's training data set when data are reused, with $\nBEseq > \nBE$ wherever reuse pays off.

Unlike $\nBEseq$, the break-even number of the independent studies does not depend on the number of design goals, as each of them is solved at its own matching budget.
To nevertheless obtain a counterpart as a function of $\ngoal$, we evaluate the independent studies on random sets $\mathcal{G}$ of $\ngoal$ design goals drawn from the ensemble without repetition, by the median
\begin{equation}\label{eq:nBEsingle}
  \nBEsingle\!\left( \ngoal \right) \coloneqq \median_{c \in \mathcal{G}} \, \nBE^{(c)} , \qquad \left| \mathcal{G} \right| = \ngoal\,,
\end{equation}
of the break-even numbers $\nBE^{(c)}$ of the individual design goals $c \in \mathcal{G}$, cf.\ \autoref{eq:nBE}.
Its distribution over the random sets is then compared to that of $\nBEseq$ over the permutations.

\paragraph{Scope of the comparison}
Six properties of this comparison determine how $\nmatch$ and $\nBE$ are to be read.
\begin{enumerate}[\textit{(\roman*)}]
  \item It compares cost at equal quality, not quality at equal cost.
  It does so at the quality level the surrogate-based approach reaches.
  This level is neither necessarily the optimum of the design goal nor necessarily monotone in $\nDNN$, as a larger training data set need not yield a better design.
  Neither $\nmatch$ nor $\nBE$ thus has to be monotone in $\nDNN$ for every design goal.
  \item The matching budget cannot fall below the size $n_0$ of the initial data set.
  This caps the break-even number at $\nBE \leq \nDNN / (n_0 - 1)$.
  This is conservative toward the BO approach, as fewer data points might suffice for some design goals.
  \item We terminate the BO runs once they reach a prescribed reference cost, cf.\ \autoref{eq:BOstop}.
  This termination serves the comparison only, as the reference cost is unknown without the surrogate.
  Where a surrogate attains a design below this reference, the BO is terminated before matching it.
  The matching budget $\nmatch$ is then known only as a lower bound, and the break-even number $\nBE$ is evaluated at it as an upper bound.
  \item It credits the surrogate with being reusable for any design goal within the design space, which presumes it to be accurate throughout.
  We verify each design obtained from the surrogate once with the true forward map, which the ``$-1$'' in \autoref{eq:nBE} accounts for.
  The accuracy of the surrogate itself is not part of this budget.
  \item The independent studies of \autoref{eq:cost_model} discard the data of every BO run once its design goal is met, which is conservative toward the BO approach.
  The sequential break-even number of \autoref{eq:nBEseq} lifts this restriction.
  \item\label{item:selection_bias} The best-so-far cost of a BO run, cf.\ \autoref{eq:C_best}, is the minimum over evaluations that are subject to the sampling uncertainty of $\Rf$, whereas each design of the surrogate-based approach is evaluated only once.
  As the minimum favors evaluations that happen to come out low, the cost of the selected design likely lies below its mean over repeated evaluations.
  This bias favors the BO approach and grows with the number of evaluated designs of similar cost.
\end{enumerate}

\section{Results}\label{sec:Result}
Both inverse design approaches introduced in \autoref{sub:Methods:BO} and \autoref{sub:Methods:NN} are now applied to the inverse design of fatigue-resistant spinodoid metamaterials as described in \autoref{sub:Methods:use_case}.
\Autoref{sub:Result:Setup} sets up the study.
\Autoref{sub:Result:Impl} summarizes the implementation details of both approaches, that is, the software and hardware employed as well as the parameters used for the structure generation, the numerical simulations, and the two optimizations.
\Autoref{sub:Result:CostFns} constructs an ensemble of $n_{\C}=53$ distinct cost functions, so that both approaches are compared on a broad and diverse set of design goals rather than on a single, possibly favorable one.
\Autoref{sub:Result:Demo} designs fatigue-resistant spinodoids with the Bayesian optimization (BO) approach on a representative design goal and examines how their fatigue resistance depends on morphology and volume fraction.
\Autoref{sub:Result:Comp} then compares both approaches as introduced in \autoref{sub:Methods:comparison}, first on this design goal and then over the whole ensemble, resolved by design-goal category, and finally quantifies what is gained when the design goals are not solved independently but in sequence, each run reusing the data of its predecessors.

\subsection{Numerical setup}\label{sub:Result:Setup}

\subsubsection{Implementation}\label{sub:Result:Impl}

\paragraph{General}
We generate the spinodoid structures with an in-house Python framework, following the procedure summarized in \autoref{app:Spino}.
Throughout this work, the underlying Gaussian random field is computed in Fourier space, so that the volume elements are periodic by construction.
We use a central wavenumber \nobr{\nu = 7.5}, a radial bandwidth \nobr{\lambda_r = 0.5}, and an angular sharpness \nobr{\lambda_\varphi = \qty{10}{\per\radian}} on a domain $\Upomega$ of edge length $\lDom = 2$ discretized by $128^3$ voxels.
Generating a single structure takes a negligible amount of time compared to the subsequent evaluation of its properties $\p$.

To obtain these properties, we run numerical simulations with the fast Fourier transform (FFT)-based solver of DAMASK \citep{Roters2019}, employing linear elasticity together with an isotropic, $J_2$ plasticity model.
Its parameters describe a generic metallic material and are loosely motivated by AlSi10Mg.
Details on the simulation setup are given in \autoref{app:Simu:DAMASK}.

From the simulations, the effective Young's modulus $\E$, the cyclic stress $\sy$, and the fatigue ranking parameter $\Rf$ are extracted to form the property vector $\p = (\Rf,\, \E,\, \sy)$.
Originating from extreme-value statistics, $\Rf$ additionally requires an averaging over an ensemble of statistical volume elements (SVEs).
From a study on the required ensemble size, cf.\ \autoref{fig:BO_bootstrapping}, we derive a minimum of $\nSVE=16$ and typically use $\nSVE=19$ SVEs per data point.\footnote{For robustness against failed simulations, we start up to \num{20} SVEs per data point and accept it once at least \num{16} of them are completed.
Of all data points of the BO runs, \qty{79}{\percent} are evaluated on \num{19} SVEs, \qty{11}{\percent} on \num{20}, and the remaining \qty{10}{\percent} on \numrange{16}{18}.}
Computing a single data point $\left( \T,\, \p \right)$ thus typically requires \num{19} simulations, one per SVE.
These property evaluations dominate the computational cost of the entire study, wherefore the affordable number of data points is the limiting resource for both approaches.
Detailed notes on the computational cost are given in \autoref{app:Cost}.

\paragraph{BO approach}
We implement the BO framework as a modular Python package designed for autonomous use on high-performance computing (HPC) systems, with the generation and simulation jobs of every iteration submitted and monitored through SLURM.
The optimization itself builds on BoTorch~v0.16.1 \citep{Balandat2020}, which provides GPU acceleration through PyTorch~v2.1.2 \citep{Paszke2019}.

The Gaussian processes (GPs) model the properties $\p$ and the volume fraction $\vf$.
They enter the cost functions through $\ve Y$, cf.\ \autoref{eq:Y}, as functions of the design parameters $\T$, one independent GP per quantity, cf.\ \autoref{eq:gpr-prop}, each with the constant mean function and the radial basis function (RBF) kernel introduced in \autoref{sub:Methods:BO}.
For $\Rf$, we use a quasi-heteroscedastic noise model, where the noise is not inferred but prescribed per data point as the sample variance of repeated evaluations of the same design, which occur mostly at the bounds of the design space.
This variance is bounded from below by $5 \cdot 10^{-7}$, which corresponds to a standard deviation of about \qty{1}{\percent} of typical values of $\Rf$ and also applies to designs evaluated only once.
A homoscedastic noise is inferred for the remaining quantities.
Prior to hyperparameter optimization, the design parameters $\T$ are scaled affinely based on the bounds of the design space, cf.\ \autoref{eq:DesignSpaceFull}, and each modeled quantity is standardized to zero mean and unit variance.
For the maximum a posteriori estimates, we use the default priors of BoTorch, i.e., a dimension-scaled log-normal prior on the lengthscales \citep{Hvarfner2024} and a log-normal prior on the inferred noise.

In every iteration, the batched expected improvement (qEI) acquisition function from \autoref{eq:qEI} is evaluated from $N = \num{256}$ quasi-random Monte Carlo (MC) samples of the property posterior at the $q$ candidates, each mapped to a cost value by $f_\C$, using its smoothed logarithmic form \citep{Ament2023}, which approximates qEI but remains numerically well-behaved where the improvement is close to zero.
The $q = 3$ candidates are selected sequentially (greedy), each by maximizing the acquisition function jointly with the candidates selected before it over the seven active-angle subspaces $\TSpaceA$, cf.\ \autoref{eq:subspaces}, with \num{200} restarts of the multi-start optimization, whose starting points are selected from \num{5120} random raw samples.
This is accomplished through the \texttt{optimize\_acqf\_mixed} routine of BoTorch.

As the outcome of a BO run depends on its initial data set $\D_0$, we optimize every design goal in $\nruns=9$ independent runs that start from different initial data sets, to obtain at least a rough statistic on this dependency.
Each $\D_0$ consists of $n_0=16$ data points that are selected by Latin hypercube sampling within the seven subspaces and a subsequent matching to their closest neighbors in the training data set of the surrogate model, so no additional simulations are required.
Details are given in \autoref{app:Sampling:BOinit}.

A run is terminated as soon as its best cost found so far, $\C^\star$, cf.\ \autoref{eq:C_best}, reaches the reference $\C^{\text{ref}} \coloneqq \CNNmed(\nD=\num{1000})$ of the surrogate-based approach with the largest training data set considered, cf.\ \autoref{eq:C_NN},
\begin{equation}\label{eq:BOstop}
  \C^\star \leq \C^{\text{ref}} + \epsilon \left| \C^{\text{ref}} \right|\,,
\end{equation}
with the same tolerance $\epsilon = 10^{-4}$ as in \autoref{eq:nmatch}.

\paragraph{Surrogate-based approach}

The surrogate models serve as a baseline for a global approach and all have the same architecture, independent of the data set size.
The input layer with the four input variables $\T\in\TSpace \subset \R^4$ is followed by an affine scaling of each input variable to the range $[-1,\,1]$ based on the training data set.
We keep the network small to suit the small training data sets, while allowing sufficient flexibility for an accurate fit: it has two hidden layers with 10 neurons each, using $\tanh$ activations.
The output layer is linear and comprises three neurons, which are scaled to the final output values via another affine transformation based on the range of the training data set.
The transformed outputs are interpreted as $\Rf$, $\E$, and $\sy$.

Training is carried out using the loss function
\begin{equation*}
  \begin{split}
    \mathcal{L}(\NNpar; \D) &\coloneqq \frac{1}{|\D|}\sum_{(\T,\,\p)\in\D}\left\| \left(\pisur(\T) - \p \right) \oslash \p^{\text{max}} \right\|^2\,,\\
    \text{with} \quad \p^{\text{max}} &\coloneqq \left( {\Rf}^{\text{max}},\, {\bar E}^{\text{max}},\, \sy^{\text{max}} \right)\,,
  \end{split}
\end{equation*}
the symbol $\oslash$ denoting element-wise division and ${\Rf}^{\text{max}}$, ${\bar E}^{\text{max}}$, and $\sy^{\text{max}}$ being the largest value of each property across the whole data set.
We use no regularization, cf.\ \autoref{app:reg}, and repeat the calibration $\nseeds=10$ times per training data set size, starting from different initializations of the network parameters, so that the surrogate-based approach enters the comparison through the median $\CNNmed$ of \autoref{eq:C_NN}.
Both weights and biases are initialized from a Glorot uniform distribution.

Directly solving the optimization problem \autoref{eq:optptob_nn} is challenging because the design space is divided into seven disconnected subspaces $\TSpaceA$, cf.\ \autoref{eq:subspaces}.
Therefore, we solve the optimization problem independently within each sub-design space $\TSpaceA$.
In each, only the active cone angles of the respective subspace are varied, while the remaining ones are fixed to zero.

Each of the seven resulting subproblems is solved using \emph{basin-hopping}.
That is, an optimizer is run to obtain a candidate solution, which is subsequently perturbed by adding \nobr{\Delta_{\ut_i}\sim\mathcal{N}(\qty{0}{\degree},\,\qty{30}{\degree})} and \nobr{\Delta_{\vf}\sim\mathcal{N}(0,\,0.3)} to each $\ut_i$ and $\vf$, respectively, where $\mathcal{N}(\cdot,\cdot)$ is the normal distribution given by mean and standard deviation.
The $\Delta_{\ut_i}$ and $\Delta_{\vf}$ are sampled using rejection sampling to ensure that the boundaries of the design space are respected.
The obtained new point is used as the starting point for a new optimization run.
This process is repeated 10 times, which is computationally feasible due to the low computational cost of evaluating the surrogate model and increases the chance of finding the actual global minimum.
Finally, the best solution among the seven found optima is returned as the solution of the inverse design problem.

Both the training of the surrogate and the inverse design rely on the sequential least squares programming (SLSQP) minimizer \citep{kraft1988software} as implemented in SciPy~v1.16.3~\citep{2020SciPy-NMeth}.
Training is terminated after \num{3000} SLSQP iterations or when the absolute change in the loss falls below $10^{-10}$.
In the inverse design, each local SLSQP minimization is terminated after 100 iterations or when the absolute change in the cost function falls below $10^{-12}$.

\subsubsection{Cost-function ensemble}\label{sub:Result:CostFns}
The two goals of this work impose different requirements on the cost functions.
Designing fatigue-resistant spinodoids requires cost functions that express fatigue resistance together with the competing structural requirements, whereas a thorough comparison of the two inverse design approaches requires a set of design goals that is broad and diverse rather than favorable to either approach.
To meet both requirements, we construct an ensemble of \nobr{n_{\C} = 53} cost functions $\ind{m}f_\C$ with \nobr{m = 1, \ldots, n_{\C}} from the composite formulation of \autoref{eq:composite}.
Of the seven components of the property--design-parameter vector $\ve Y$, cf.\ \autoref{eq:Y}, all three properties, i.e., the fatigue ranking parameter $\Rf$, the effective Young's modulus $\E$, and the cyclic stress $\sy$, are assigned a non-vanishing weight, but only one of the four design parameters, the volume fraction $\vf$.
The remaining three design parameters, the cone angles $\ut_1,\, \ut_2,\, \ut_3$, are morphological parameters without a direct design intent and therefore enter no cost function.

The design of the cost-function ensemble considers two use-case-specific constraints:
\emph{(i)} First, the volume fraction is bounded from above by $\vf = 1$, where the design space collapses toward a single fully dense realization.
We therefore confine reference values of $\vf$ to \nobr{\vf \leq 0.7}, which keeps the optimum away from this degenerate regime.
\emph{(ii)} Second, as the load cycles prescribe a fixed elongation, cf.\ \autoref{fig:DAMASK_LC}, a structure with a low Young's modulus $\E$ barely plastifies and thus attains a low $\Rf$, so that minimizing $\Rf$ alone would favor such structures.
Cost functions that drive $\Rf$ toward its minimum therefore bound $\E$ or $\sy$ from below, either through a floor or through a prescribed target value\footnote{One reduced formulation deliberately omits this bound, so that such structures stay admissible for one member of the ensemble.}.

Within these constraints, we organize the ensemble into four design-goal categories.
\begin{enumerate}[\textit{(\roman*)}]
  \item \emph{Baseline mixed drivers}, $\ind{1}f_\C$ to $\ind{15}f_\C$: These cost functions form the core of the fatigue-resistant design.
  They minimize $\Rf$ through an identity objective, push $\E$ and $\sy$ upward, and mostly limit $\vf$ from above.
  \item \emph{Sharp-feasibility barriers}, $\ind{16}f_\C$ to $\ind{29}f_\C$: Here, $\Rf$ is not a minimization driver but a hard threshold imposed through a Macaulay or an exponential Macaulay objective, so that the design goal becomes a stiff and strong spinodoid whose fatigue susceptibility stays below a prescribed limit.
  Further one-sided penalties on $\E$, $\sy$, or $\vf$ narrow the admissible region, so these cost functions are expected to reward exploration.
  \item \emph{Target-value matching}, $\ind{30}f_\C$ to $\ind{44}f_\C$: These cost functions seek the most fatigue-resistant spinodoid with prescribed effective properties: $\E$ or $\sy$ is fixed to a target value through a squared objective, and $\vf$ is either limited from above or prescribed as well, while $\Rf$ is minimized.
  Such goals arise whenever specific effective properties are dictated by the application, as, for instance, in biomimetic design.
  \item \emph{Reduced formulations}, $\ind{45}f_\C$ to $\ind{53}f_\C$: At least one of the four quantities is omitted, which reduces the dimension of the objective space.
  These cost functions serve as sanity cases and assess both approaches on problems with fewer coupled trade-offs.
\end{enumerate}

For the identity objectives, cf.\ \autoref{eq:CostId}, the reference value merely normalizes the respective quantity and is therefore fixed across the whole ensemble.
For the remaining three objective types, the reference value is the prescribed threshold or target itself and thus part of the design goal, cf.\ \autorefrange{eq:CostSq}{eq:CostExpMK}.
Within each category, the individual cost functions vary these reference values and the relative weights $w_i$ to sample distinct landscape characters and to exercise all four base objective types across the four quantities.
A detailed listing of the full ensemble is given in \autoref{tab:cost_catalogue} of \autoref{app:CostFnCat}.

The ensemble is not intended to enumerate all conceivable design goals for spinodoids, but to provide a sufficiently broad and diverse test set for the comparison of the two approaches.
Its size follows from considerations of the available simulation budget of this study, cf.\ \autoref{app:Cost}: at roughly \qty{0.14}{\mega\CPUh} per design goal for the BO runs, $n_{\C} = 53$ balances the breadth of design goals against the computational cost.

\subsection{Designing fatigue-resistant spinodoids}\label{sub:Result:Demo}

First, we solve a design goal aimed at fatigue resistance with the BO approach in \autoref{subsub:Result:Demo:BO}.
\Autoref{subsub:Result:Demo:Mech} then sheds light on this design: it examines across the design space how the fatigue resistance of spinodoids depends on their morphology and volume fraction, and why.

\subsubsection{Design by BO}\label{subsub:Result:Demo:BO}
Employing the BO approach, we design spinodoids inversely for fatigue resistance and showcase this on a representative design goal.
This design goal, $\ind{3}f_\C$, cf.\ \autoref{tab:cost_catalogue}, reads, written out,
\begin{equation*}
  \begin{aligned}
    \ind{3}f_\C(\ve{Y}) ={}& \frac{\Rf}{\num{0.06}} - \frac{\sy}{\qty{100}{\mega\pascal}} + 10\, \Macaulay{ \frac{\vf}{\num{0.5}} - 1 }\\
    &+ \left[ \exp\!\left( \Macaulay{ 1 - \frac{\E}{\qty{15}{\giga\pascal}} } \right) - 1 \right]\,.
  \end{aligned}
\end{equation*}
It minimizes the fatigue ranking parameter $\Rf$ and rewards a high cyclic stress $\sy$, while one-sided penalties set in once the effective Young's modulus $\E$ drops below $\qty{15}{\giga\pascal}$ or the volume fraction $\vf$ exceeds \num{0.5}.
The sought structure is to resist fatigue while remaining light, stiff, and strong.

\begin{figure*}[t]
  \centering
  \captionsetup[subfigure]{justification=centering}
  \begin{subfigure}[b]{0.56\textwidth}
    \centering
    \includegraphics[width=\linewidth]{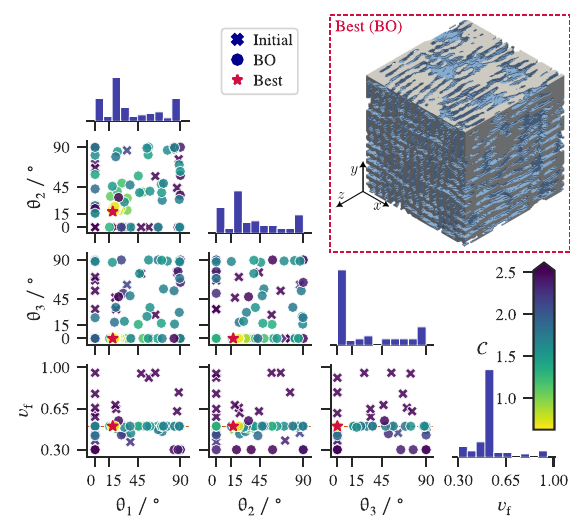}
    \caption{design space and designed structure\protect\\ $\Ts_7 = \left(\qty{18.6}{\degree},\, \qty{17.6}{\degree},\, \qty{0}{\degree},\, \num{0.50}\right)$, $\C^\star_7 = \num{0.629}$\protect\\ $\p = \left(\num{0.0897},\, \qty{27.4}{\giga\pascal},\, \qty{86.6}{\mega\pascal}\right)$}\label{fig:demo_A:space}
  \end{subfigure}
  \hfill
  \begin{subfigure}[b]{0.43\textwidth}
    \centering
    \includegraphics[width=\linewidth]{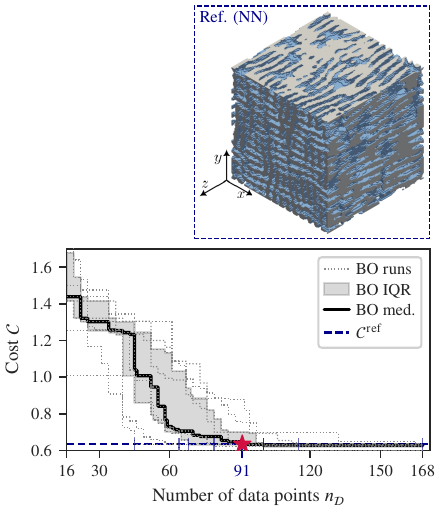}
    \caption{convergence and reference structure\protect\\ $\TsNN = \left(\qty{18.4}{\degree},\, \qty{18.8}{\degree},\, \qty{0}{\degree},\, \num{0.50}\right)$, $\C = \num{0.641}$\protect\\ $\p = \left(\num{0.0900},\, \qty{27.2}{\giga\pascal},\, \qty{85.9}{\mega\pascal}\right)$}\label{fig:demo_A:traj}
  \end{subfigure}
  \caption{Inverse design for goal $\ind{3}f_\C$ with the BO approach.
  (\subref{fig:demo_A:space}) Structures evaluated in run~7, the run that realizes the median $\Cmed$ when it reaches $\C^\text{ref}$ in (\subref{fig:demo_A:traj}), colored by their cost $\C$: initial data set $\D_0$ (crosses), BO candidates (circles), and the BO design $\Ts_7$ (star, rendered in the red frame).
  (\subref{fig:demo_A:traj}) Best cost found so far over the number of data points $n_\D$ for the $\nruns = 9$ runs (dotted), with their median $\Cmed$ and IQR.
  Reference cost $\C^\text{ref} = \num{0.635}$ (dashed line) of the surrogate-based approach with $\nDNN = \num{1000}$, cf.\ \autoref{eq:BOstop}, with one of the two closest designs rendered in the blue frame.
  Ticks mark where the individual runs reach $\C^\text{ref}$, the star where $\Cmed$ does ($n_\D = 91$).}
  \label{fig:demo_A}
\end{figure*}

\paragraph{Convergence}
In the median, the BO runs find a structure that attains the prescribed reference cost $\C^\text{ref}$ after $n_\D = \num{91}$ data points, as indicated by the star in \autoref{fig:demo_A:traj}.
The figure shows the best cost found so far $\C^\star_j(n_\D)$, cf.\ \autoref{eq:C_best}, of every run $j$ (gray dotted lines) over the number of data points $n_\D$, together with the pointwise empirical quantiles of the ensemble,
\begin{equation}\label{eq:C_quantile}
  \C^\star_p(n_\D) \coloneqq \Qp{p} \left\{ \C^\star_j(n_\D) \;\middle|\; j = 1, \ldots, \nruns \right\}\,,
\end{equation}
namely the median $\Cmed = \C^\star_{0.5}$ (bold black line) and the interquartile range (IQR) $[\C^\star_{0.25},\, \C^\star_{0.75}]$ (shaded area).
The individual runs scatter considerably: starting from initial costs with a median of \num{1.44}, they reach $\C^\text{ref}$ after \numrange{45}{168} data points, depending on their initial data set $\D_0$ and on the course of the acquisition.
Nevertheless, all of them end at a similar design, with $\ut_1, \ut_2 \in [\qty{16.6}{\degree},\, \qty{19.2}{\degree}]$, $\ut_3 = 0$ and $\vf = \num{0.50}$.

\paragraph{The designed structure}
We take the inversely designed, optimal structure from run~7, the run that realizes the median $\Cmed$ at $n_\D = \num{91}$.
Its design vector reads $\nobr{\Ts_7 = \left( \qty{18.6}{\degree},\, \qty{17.6}{\degree},\, \qty{0}{\degree},\, \num{0.50} \right)}$. The structure is depicted in the upper right of \autoref{fig:demo_A:space}.
The spinodoid is columnar with columns along the loading direction $z$.
The solid of the columns is continuous along the load, so that the structure is stiff and strong in the loading direction and the stiffness penalty is inactive.
Its volume fraction lies exactly at the penalty threshold, up to which all three properties improve with $\vf$.
The reference design from the surrogate-based approach for $\nDNN = \num{1000}$ as depicted in \autoref{fig:demo_A:traj} is rather similar with cone angles within $\qty{1.2}{\degree}$ and a cost that is only \num{0.012} higher.
The structure of lowest cost among all structures evaluated in this study, found in run~6 with $\C = \num{0.597}$ at \nobr{\Ts_6 = \left(\qty{16.6}{\degree},\, \qty{17.3}{\degree},\, \qty{0}{\degree},\, \num{0.50}\right)}, lies in the same region of the design space.

\paragraph{The design space}
The pair grid of \autoref{fig:demo_A:space} shows where the low-cost structures lie: for run~7, they occupy a small region with $\ut_3 = 0$, small and similar $\ut_1$ and $\ut_2$, and $\vf = \num{0.5}$, in which the BO concentrates its candidates, whereas structures at the bound $\vf = \num{0.3}$ or at cone angles of $\qty{90}{\degree}$ are of high cost.
Over all runs, columns along the load are the stiffest and strongest structures at $\vf \approx \num{0.5}$ and have a lower $\Rf$ than the other morphologies.
Only lamellae normal to the load attain a lower $\Rf$, but at $\E \approx \qty{3.6}{\giga\pascal}$, far below the stiffness threshold of the design goal.
Which morphology attains the lowest $\Rf$ thus depends on the further requirements and, as shown next, on the volume fraction.

Several conclusions can be drawn from this example:
\begin{enumerate}[\textit{(\roman*)}]
  \item The BO approach is capable of designing spinodoids that are fatigue-resistant, light, stiff, and strong at the same time.
  \item The designed structure is robust with respect to the initial data set, whereas the required budget is not.
  \item Two fundamentally different approaches arrive at nearly the same design, in the region of the design space that also contains the structure of lowest cost found in this study.
\end{enumerate}
Why columns at this volume fraction are most fatigue-resistant, and which morphologies do so under other requirements, is examined across the design space in the next section, \autoref{subsub:Result:Demo:Mech}.

\subsubsection{Explaining the design: morphology and volume fraction}\label{subsub:Result:Demo:Mech}

\begin{figure*}
  \centering
  \begin{minipage}[t]{0.535\textwidth}
    \vspace{0pt}
    \includegraphics[width=\linewidth]{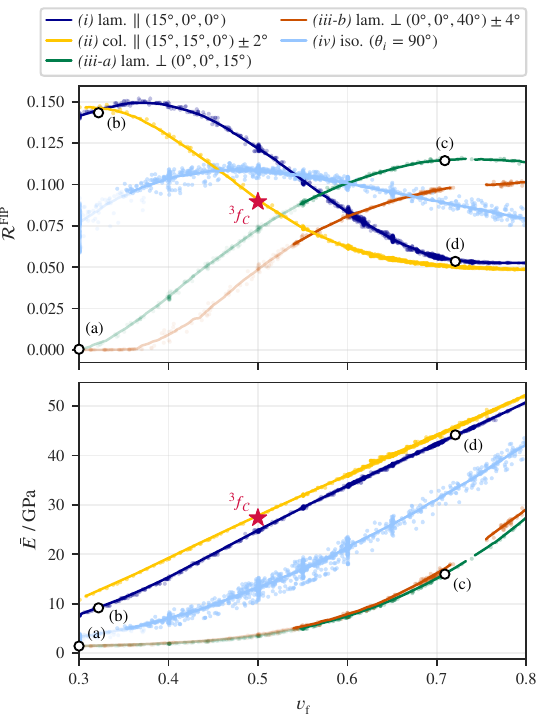}
  \end{minipage}\hfill
  \begin{minipage}[t]{0.455\textwidth}
    \vspace{0pt}
    \captionsetup[subfigure]{justification=centering}
    \includegraphics[width=\linewidth]{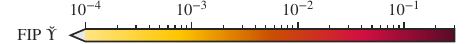}\par\nointerlineskip\vspace{3pt}
    \begin{subfigure}[t]{0.489\linewidth}%
      \vspace{0pt}\centering
      \includegraphics[width=\linewidth]{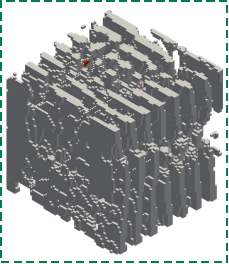}
      \caption{$\T = \left(\qty{0}{\degree},\, \qty{0}{\degree},\, \qty{15}{\degree},\, \num{0.30}\right)$\protect\\ $\Rf = \num{0.0005}$}\label{fig:fip_3d:a}
    \end{subfigure}\hfill
    \begin{subfigure}[t]{0.489\linewidth}%
      \vspace{0pt}\centering
      \includegraphics[width=\linewidth]{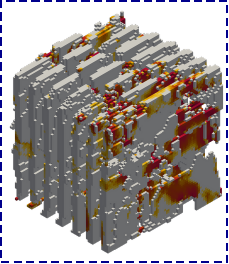}
      \caption{$\T = \left(\qty{15}{\degree},\, \qty{0}{\degree},\, \qty{0}{\degree},\, \num{0.32}\right)$\protect\\ $\Rf = \num{0.143}$}\label{fig:fip_3d:b}
    \end{subfigure}\\[4pt]
    \begin{subfigure}[t]{0.489\linewidth}%
      \vspace{0pt}\centering
      \includegraphics[width=\linewidth]{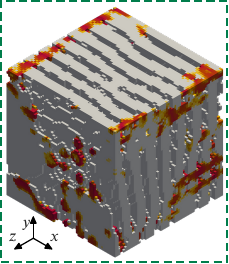}
      \caption{$\T = \left(\qty{0}{\degree},\, \qty{0}{\degree},\, \qty{15}{\degree},\, \num{0.71}\right)$\protect\\ $\Rf = \num{0.114}$}\label{fig:fip_3d:c}
    \end{subfigure}\hfill
    \begin{subfigure}[t]{0.489\linewidth}%
      \vspace{0pt}\centering
      \includegraphics[width=\linewidth]{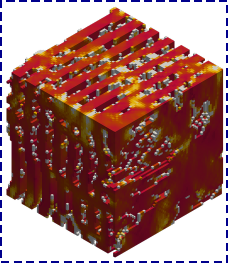}
      \caption{$\T = \left(\qty{15}{\degree},\, \qty{0}{\degree},\, \qty{0}{\degree},\, \num{0.72}\right)$\protect\\ $\Rf = \num{0.054}$}\label{fig:fip_3d:d}
    \end{subfigure}
  \end{minipage}
  \caption{\textit{Left:} $\Rf$ (top) and $\E$ (bottom) over $\vf$ for the cases \emph{(i)}--\emph{(iv)}, with lamellae normal to the load at $\ut_3 = \qty{15}{\degree}$ \emph{(iii-a)} and $\ut_3 = \qty{40}{\degree}$ \emph{(iii-b)}, with cone half-angles $\thet$ within \qty{0.5}{\degree} of the legend values or within the tolerance stated there.
  Points are simulated structures.
  Lines are local linear fits over $\pm\num{0.025}$ in $\vf$.
  Structures with $\E \leq \qty{5}{\giga\pascal}$ are transparent.
  Circles mark the structures (\subref{fig:fip_3d:a})--(\subref{fig:fip_3d:d}), the star the BO design $\Ts_7$ for $\ind{3}f_\C$, cf.\ \autoref{fig:demo_A:space}.
  \textit{Right:}
  Smoothed fatigue indicator parameter (FIP) $\Breve{\FIP}$ per voxel of lamellae \emph{(iii-a)} normal (\subref{fig:fip_3d:a}, \subref{fig:fip_3d:c}) and \emph{(i)} parallel (\subref{fig:fip_3d:b}, \subref{fig:fip_3d:d}) to the loading direction $z$, cf.\ \autoref{tab:fip_mech}, in a $64^3$-voxel sub-volume centered on the highest $\Breve{\FIP}$ of the SVE ensemble.}
  \label{fig:RFIP_vf}
\end{figure*}

To understand which spinodoids are fatigue-resistant and why, and thus where in the design space the BO finds its designs, we now relate $\Rf$ to the morphology and volume fraction of the structures.
\Autoref{fig:RFIP_vf} shows $\Rf$ and $\E$ over the solid volume fraction \vf{} for four distinct spinodoid morphologies, \emph{(i)} lamellae and \emph{(ii)} columns along the load, \emph{(iii-a)} lamellae normal to the load, and \emph{(iv)} isotropic structures, and additionally for \emph{(iii-b)} lamellae normal to the load with a larger cone half-angle $\ut_3$.
The points are collected from the pool of all structures simulated in this study, approximately \num{23000} in total.\footnote{This exceeds the total of \autoref{app:Cost}, as the pool also includes additional studies not evaluated here.}
Depending on the morphology, $\Rf$ decreases, increases, or peaks with increasing $\vf$, so that the order of the classes reverses near $\vf \approx \num{0.6}$.
Below, structures aligned with the load, \emph{(i)} and \emph{(ii)}, attain the highest $\Rf$ and lamellae normal to the load, \emph{(iii)}, the lowest.
Above, it is the other way around.
The isotropic structures, \emph{(iv)}, scatter more than the other classes, as their remaining cone angles vary and leave a weak anisotropy, cf.\ \autoref{app:Spino}.

\paragraph{Local fields}
To gain some insight into the mechanisms behind these trends, we evaluate the voxel-wise fields of \num{19} structures, the cases \emph{(i)}--\emph{(iv)} at four volume fractions each and three lamellae normal to the load at $\ut_3 = \qty{40}{\degree}$.
This is done at the peak of the last tensile half-cycle, i.e., at the maximum of the prescribed mean axial strain $\epsbar = \qty{1}{\percent}$, cf.\ \autoref{fig:DAMASK_LC}.
The results are summarized in \autoref{tab:fip_mech}.
\begin{table}[t]
  \caption{Local analysis of \num{19} structures at the prescribed strain $\epsbar = \qty{1}{\percent}$: fatigue ranking parameter $\Rf$, effective Young's modulus $\E$, plastic share $\psipl$, peak strain $\epshat$, cf.\ \autoref{eq:eps_peak}, strain share $\kapeps$, and localization $L$, cf.\ \autoref{eq:eps_peak_split}.
  The ranking parameter $\Rf$ and the plastic share $\psipl$ are evaluated over all SVEs of a structure, the strains in the SVE that contains the highest FIP.}
  \label{tab:fip_mech}
  \centering
  \footnotesize
  \setlength{\tabcolsep}{4pt}
  \begin{tabular}{S[table-format=1.2] S[table-format=1.4] S[table-format=2.1] S[table-format=2.2] S[table-format=1.2] S[table-format=1.2] S[table-format=2.1]}
    \toprule
    {$\vf$} & {$\Rf$} & {$\E$/\unit{\giga\pascal}} & {$\psipl$/\unit{\percent}} & {$\epshat$/\unit{\percent}} & {$\kapeps$} & {$L$} \\
    \midrule
    \multicolumn{7}{l}{\emph{(i)} lamellae along the load, $\thet = (\qty{15}{\degree},\, 0,\, 0)$} \\
    0.32 & 0.143 & 9.2 & 22.6 & 4.68 & 0.37 & 12.5 \\
    0.45 & 0.140 & 20.0 & 59.8 & 4.82 & 0.58 & 8.3 \\
    0.60 & 0.084 & 33.9 & 86.6 & 3.00 & 0.77 & 3.9 \\
    0.72 & 0.054 & 44.2 & 91.2 & 2.18 & 0.85 & 2.6 \\
    \multicolumn{7}{l}{\emph{(ii)} columns along the load, $\thet = (\qty{15}{\degree},\, \qty{15}{\degree},\, 0)$} \\
    0.39 & 0.131 & 18.6 & 61.8 & 4.11 & 0.63 & 6.5 \\
    0.52 & 0.083 & 29.6 & 86.2 & 3.04 & 0.77 & 4.0 \\
    0.60 & 0.062 & 36.1 & 90.5 & 2.45 & 0.83 & 3.0 \\
    0.72 & 0.050 & 45.7 & 93.7 & 2.09 & 0.88 & 2.4 \\
    \multicolumn{7}{l}{\emph{(iii-a)} lamellae normal to the load, $\thet = (0,\, 0,\, \qty{15}{\degree})$} \\
    0.30 & 0.0005 & 1.4 & 0.05 & 0.66 & 0.04 & 18.0 \\
    0.45 & 0.053 & 2.5 & 1.1 & 2.03 & 0.06 & 35.3 \\
    0.60 & 0.101 & 7.5 & 8.2 & 3.68 & 0.17 & 21.8 \\
    0.71 & 0.114 & 16.0 & 22.2 & 3.97 & 0.28 & 14.0 \\
    \multicolumn{7}{l}{\emph{(iii-b)} lamellae normal to the load, $\thet = (0,\, 0,\, \qty{40}{\degree})$} \\
    0.45 & 0.027 & 2.7 & 1.1 & 1.22 & 0.06 & 19.1 \\
    0.60 & 0.081 & 7.8 & 10.0 & 2.76 & 0.17 & 16.7 \\
    0.70 & 0.096 & 15.9 & 23.3 & 3.25 & 0.30 & 10.9 \\
    \multicolumn{7}{l}{\emph{(iv)} isotropic, at least one $\ut_i = \qty{90}{\degree}$} \\
    0.32 & 0.077 & 3.4 & 4.8 & 2.72 & 0.12 & 21.9 \\
    0.48 & 0.110 & 12.2 & 28.1 & 3.59 & 0.33 & 10.9 \\
    0.63 & 0.099 & 22.7 & 48.9 & 3.33 & 0.48 & 6.9 \\
    0.68 & 0.093 & 28.6 & 59.3 & 3.20 & 0.55 & 5.8 \\
    \bottomrule
  \end{tabular}
\end{table}

The local axial strain is measured by the axial component of the deformation gradient, $\varepsilon_{33}(\ve{x}) \coloneqq \vc{F}_{33}(\ve{x}) - 1$.
It has the mean value $\bar\varepsilon^\text{solid}_{33}$ over the solid, and the peak strain in the solid,
\begin{equation}\label{eq:eps_peak}
  \epshat \coloneqq \Qp{p}\!\left( \left\{ \left| \varepsilon_{33}(\ve{x}) \right| \;\middle|\; \ve{x} \text{ in the solid} \right\} \right) , \qquad p = \num{0.9996}\,,
\end{equation}
is taken at the same quantile level as $\Rf$, cf.\ \autoref{eq:rankingparameter}.
It splits exactly into
\begin{equation}\label{eq:eps_peak_split}
  \epshat = \epsbar \cdot \kapeps \cdot L , \qquad \kapeps \coloneqq \frac{\bar\varepsilon^\text{solid}_{33}}{\epsbar} , \qquad L \coloneqq \frac{\epshat}{\bar\varepsilon^\text{solid}_{33}}\,,
\end{equation}
i.e., into the prescribed strain $\epsbar$, the strain share $\kapeps$ of it that the solid carries on average, and the localization $L$ of the strain within the solid.
The extent of plasticity is measured by the plastic share $\psipl$, i.e., the volume fraction of the solid with an unsmoothed fatigue indicator parameter (FIP) above $10^{-4}$, evaluated over all SVEs of a structure.

Over all \num{19} structures, $\Rf$ follows $\epshat$ closely.
The classes thus differ in how they combine strain share $\kapeps$ and localization $L$, as discussed below.

\paragraph{Structures aligned with the load, (i) and (ii)}
At low volume fractions, the solid of lamellae and columns along the load carries a large, though not the full, share of the prescribed strain.
Their walls are wavy and perforated, so that the soft phase, cf.\ \autoref{app:Simu:DAMASK}, interrupts the solid along the load.
The strain localizes in thin ligaments where a lamella is perforated or breaks up into columns, cf.\ \autoref{fig:fip_3d:b}.
The resulting peak strains above \qty{4}{\percent} give the highest $\Rf$ of all classes.
With increasing volume fraction, the ligaments thicken and plasticity spreads over almost the entire solid, $\psipl > \qty{90}{\percent}$, cf.\ \autoref{fig:fip_3d:d}.
The strain share rises to $\kapeps \approx \num{0.9}$, the localization drops to $L \approx \num{2.5}$, and $\Rf$ decreases.
Above $\vf \approx \num{0.35}$, columns localize the strain less than lamellae at equal volume fraction and thus attain a lower $\Rf$ at a higher stiffness, which is why both approaches arrive at columns for design goal $\ind{3}f_\C$.

\paragraph{Lamellae normal to the load, (iii)}
Solid lamellae and soft phase are loaded in series, so that the soft phase takes up most of the prescribed strain.
At $\vf = \num{0.30}$, the solid carries on average only a share $\kapeps = \num{0.04}$ of the prescribed strain, remains elastic except for $\psipl = \qty{0.05}{\percent}$ of its volume, and attains $\Rf \approx 0$, cf.\ \autoref{fig:fip_3d:a}.
By the definition of $\Rf$, such a structure is fatigue-resistant, albeit at a low stiffness.
With increasing volume fraction, the solid carries a growing share of the strain, which remains strongly localized, $L = \numrange{14}{35}$, in the bridges between neighboring lamellae and at the rims of the gaps, cf.\ \autoref{fig:fip_3d:c}, so that $\Rf$ rises to \num{0.114} at $\vf = \num{0.71}$.

At the larger cone half-angle $\thet = (0,\, 0,\, \qty{40}{\degree})$, the lamellae are more wavy.
These structures have approximately the same stiffness, but their $\Rf$ stays about \qtyrange{15}{50}{\percent} below that at \qty{15}{\degree}, cf.\ \autoref{fig:RFIP_vf}.
The solid carries the same share of the strain and deforms plastically to the same extent, whereas the localization $L$ is \qtyrange{20}{45}{\percent} lower, cf.\ \autoref{tab:fip_mech}.
Between the lamellae, the solid at \qty{40}{\degree} forms fewer but considerably thicker bridges, which occupy a larger share of the cross-section normal to the load, so that the strain concentrates less in these planes.

\paragraph{Isotropic structures, (iv)}
Isotropic structures lie in between: the strain share $\kapeps$ rises and the localization $L$ falls with increasing volume fraction, so that their product, the peak strain, and with it $\Rf$ are largest at $\vf \approx \num{0.48}$.

From these observations, the following conclusions can be drawn:
\begin{enumerate}[\textit{(\roman*)}]
  \item At higher volume fractions, solid that is continuous along the load attains a low fatigue ranking parameter at high stiffness, as it spreads the plastic strain evenly.
  Placing the soft phase in series with the solid, so that it takes up the strain, also lowers it, albeit at a low stiffness.
  \item Which morphology is the most fatigue-resistant is decided by the further requirements of the design goal, wherefore requirements such as stiffness have to enter the cost function.
  \item Morphology and volume fraction have to be designed jointly, as the most fatigue-resistant morphology changes with the volume fraction.
  \item For lamellae normal to the load, the shape of the bridges between the lamellae is a design lever for fatigue resistance at constant stiffness.
  \item Analyzing the strain share and the localization of the strain helps to understand the mechanisms behind the fatigue resistance and, through them, the designs found by the inverse design.
\end{enumerate}

\subsection{BO versus surrogate-based approach}\label{sub:Result:Comp}
We now compare both approaches, first on the running example $\ind{3}f_\C$ in \autoref{sub:Result:BE}, which also shows how a single study is read, and then over the whole ensemble of $n_\C = \num{53}$ design goals.
These are first solved independently, each BO run starting from its own initial data set, in \autoref{sub:Result:Agg}, and then in sequence, each BO run reusing the data of its predecessors, in \autoref{sub:Result:Seq}.

\subsubsection{Break-even analysis}\label{sub:Result:BE}
Following \autoref{sub:Methods:comparison}, both approaches are measured by the data they need for equal quality, here for the running example $\ind{3}f_\C$ of \autoref{fig:demo_A}.

\begin{figure}
  \centering
  \begin{subfigure}[b]{\columnwidth}
    \centering
    \includegraphics[width=\linewidth]{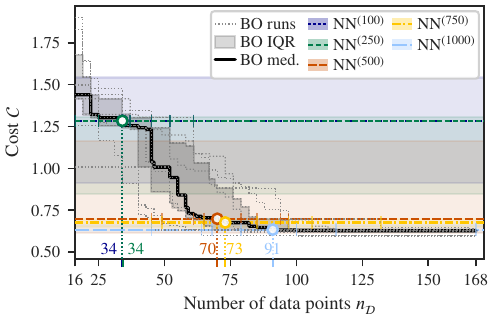}
    \caption{cost over budget with the reference levels}\label{fig:BE_example:traj}
  \end{subfigure}
  \\[4pt]
  \begin{subfigure}[b]{\columnwidth}
    \centering
    \includegraphics[width=\linewidth]{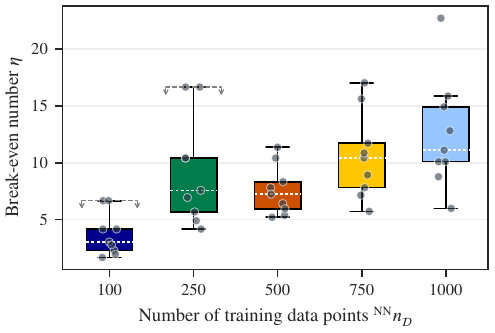}
    \caption{break-even numbers of the individual runs}\label{fig:BE_example:nBE}
  \end{subfigure}
  \caption{Break-even analysis for $\ind{3}f_\C$ of \autoref{fig:demo_A}.
  (\subref{fig:BE_example:traj}) Best-so-far cost of the $\nruns$ BO runs (dotted), their median $\Cmed$ (solid) and IQR (gray band), and the reference levels $\CNNmed$ of the surrogate-based approach (dashed) with their IQR over the calibrations (colored bands).
  Circles and the numbers above the axis give the matching budget $\nmatch$, cf.\ \autoref{eq:nmatch}.
  (\subref{fig:BE_example:nBE}) Break-even numbers of the individual runs.
  Boxes span the IQR, whiskers the most extreme runs within $1.5$ times the IQR. Their median (dashed white line) coincides here with $\nBE$, cf.\ \autoref{eq:nBE}.
  Dashed rules with arrows mark the cap $\nDNN/(n_0-1)$ set by the initial data set.}
  \label{fig:BE_example}
\end{figure}

\paragraph{Reading a study}
For every design goal, the surrogate-based approach provides one design per training data set size $\nDNN \in \{ 100,\, 250,\, 500,\, 750,\, \num{1000} \}$.
Its cost is evaluated with the true forward map and enters as the median $\CNNmed$ over the $\nseeds$ calibrations, cf.\ \autoref{eq:C_NN}.
These five reference levels are drawn as horizontal lines in \autoref{fig:BE_example:traj}, their IQR across calibrations as a band.
The level at $\nDNN = \num{1000}$ serves as the reference $\C^\text{ref} = \CNNmed(\num{1000})$ that terminates the BO runs, cf.\ \autoref{eq:BOstop}.
Each of the $\nruns$ BO runs contributes one best-so-far trajectory $\C^\star(n_\D)$, cf.\ \autoref{eq:C_best}, which starts at the budget $n_0=16$ of its initial data set $\D_0$ and grows by $q=3$ data points\footnote{Fewer if simulations fail.} per iteration.
The median over the runs is the trajectory $\Cmed$, cf.\ \autoref{eq:C_quantile}.
The matching budget $\nmatch$, cf.\ \autoref{eq:nmatch}, is the budget at which $\Cmed$ first drops to a reference level, marked at the axis of \autoref{fig:BE_example:traj}.
The crossings of the individual runs are added as ticks on the levels to show their scatter.
The break-even number $\nBE$ follows from it by \autoref{eq:nBE} and is shown in \autoref{fig:BE_example:nBE}.
Both metrics are read from the medians of the two approaches, so that each design goal contributes one value per reference level.

\paragraph{Evaluation of $\ind{3}f_\C$}
For $\ind{3}f_\C$, the median BO trajectory reaches the five reference levels after $\nmatch = \num{34}$, \num{34}, \num{70}, \num{73}, and \num{91} data points, cf.\ \autoref{fig:BE_example:traj}.
The break-even number $\nBE$ translates these budgets into a data efficiency: as a single design goal costs the BO approach $\nmatch$ and the surrogate-based approach $\nDNN + 1$ data points, the BO approach is roughly $\nBE$ times more data-efficient for a single design goal and remains the cheaper choice for up to $\nBE$ design goals.
A break-even number above one thus means that the BO approach consumes fewer data.
For $\ind{3}f_\C$, it rises from $\nBE = \num{3.0}$ at $\nDNN = \num{100}$ to \num{11.1} at $\nDNN = \num{1000}$, cf.\ \autoref{fig:BE_example:nBE}.
The rise is not monotone: at $\nDNN = \num{250}$, $\nBE = \num{7.6}$ slightly exceeds the \num{7.2} at $\nDNN = \num{500}$, as the surrogates trained on \num{100} and \num{250} data points arrive at designs of the same median cost, which the BO matches after the same \num{34} data points.

The individual runs scatter considerably around the median: depending on its initial data set, a single run is \numrange{6.0}{22.7} times more data-efficient at $\nDNN = \num{1000}$, with an IQR of \numrange{10.1}{14.9}.
In the median, the surrogate-based approach with $\nDNN = \num{1000}$ thus becomes the cheaper choice only from about \num{11} similar design goals on.
Next, we examine over the whole ensemble whether this holds beyond a single design goal.

\subsubsection{Independent design goals}\label{sub:Result:Agg}

\begin{figure}
  \centering
  \includegraphics[width=\linewidth]{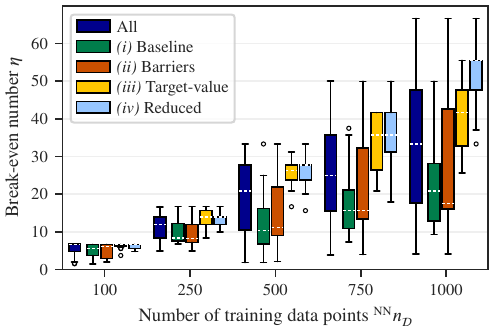}
  \caption{Break-even number across the design-goal ensemble.
  For each training data set size $\nDNN$, each design goal enters with its break-even number $\nBE$, cf.\ \autoref{eq:nBE}, obtained from the median trajectory $\Cmed$ over its $\nruns$ runs.
  The distributions are shown for the full ensemble (All) and resolved by the four design-goal categories of \autoref{sub:Result:CostFns}: \emph{(i)}~baseline mixed drivers, \emph{(ii)}~sharp-feasibility barriers, \emph{(iii)}~target-value matching, and \emph{(iv)}~reduced formulations.
  Each box spans the IQR with the median as a dashed white line.
  The whiskers reach to the most extreme design goal within $1.5$ times the IQR beyond the box, and design goals outside the whiskers are marked as open circles.}
  \label{fig:eta_all}
\end{figure}

Here, we analyze every design goal of the ensemble as $\ind{3}f_\C$ in \autoref{sub:Result:BE}, i.e., we solve it in $\nruns$ independent BO runs and evaluate it with the matching budget $\nmatch$ and break-even number $\nBE$ of its median trajectory $\Cmed$, cf.\ \autoref{eq:nmatch} and \autoref{eq:nBE}.
The resulting break-even numbers are shown in \autoref{fig:eta_all} over the training data set size, for the whole ensemble and resolved by the design-goal categories.

The break-even number grows with the training data set size, from a median of \num{6.7} at $\nDNN=100$ to \num{33} at $\nDNN=1000$, with a \qty{95}{\percent} confidence interval of \numrange{26}{42} for the latter.\footnote{Confidence intervals are obtained by bootstrapping, i.e., by resampling the design goals, or the chains in \autoref{sub:Result:Seq}, with replacement and taking the 2.5th and 97.5th percentiles of the median.}
Translated back by \autoref{eq:nBE}, these medians correspond to matching budgets of $\nmatch=16$ data points, the size $n_0$ of the initial data set and thus the lower bound, and of $\nmatch=31$.
To improve its design from the level of the smallest to that of the largest surrogate, the surrogate-based approach thus needs \num{900} additional training data points, the BO only \num{15} between its median matching budgets, or more, as the one at $\nDNN=100$ is capped by the initial data set.
This is a central observation of this work: the two approaches are separated by more than an order of magnitude in budget, but by only a few BO iterations in quality.

At $\nDNN=1000$, the median break-even number of \num{33} lies below the size $n_\C=53$ of the ensemble considered here.

\paragraph{Influence of the design-goal category}
Resolved by the four design-goal categories of \autoref{sub:Result:CostFns}, the ensemble splits into two groups, cf.\ \autoref{fig:eta_all}.
From $\nDNN=250$ on, the target-value matching goals \emph{(iii)} and the reduced formulations \emph{(iv)} attain clearly larger break-even numbers than the baseline mixed drivers \emph{(i)} and the sharp-feasibility barriers \emph{(ii)}, with medians of \num{42} and \num{56} against \num{21} and \num{18} at $\nDNN=1000$ and \qty{95}{\percent} confidence intervals of \numrange{32}{48}, \numrange{37}{67}, \numrange{12}{29}, and \numrange{16}{42}.
In terms of data points, the BO thus matches even the largest surrogate within \num{19} to \num{25} data points for categories \emph{(iii)} and \emph{(iv)}, i.e., only one to three iterations beyond its initial data set, whereas it needs \num{49} to \num{58} data points for categories \emph{(i)} and \emph{(ii)}.
The latter combine competing drivers or narrow the admissible region by one-sided penalties.
Such cost landscapes require the BO to explore, as anticipated in \autoref{sub:Result:CostFns}, while the surrogate is optimized over the whole design space without any further evaluation of $\pi$.
A prescribed target value or a reduced objective, on the other hand, apparently yields cost landscapes that the BO resolves within a few iterations.

\paragraph{Run-to-run and seed variance}
As both metrics rest on medians, cf.\ \autoref{eq:nmatch}, it remains to assess how far a single BO run or a single surrogate calibration may deviate from them, and whether the differences found above exceed this scatter.
For a single design goal, the scatter of the BO runs is given by the box of the break-even numbers of the individual runs, as shown for $\ind{3}f_\C$ in \autoref{fig:BE_example:nBE}.
Evaluated for every design goal, the IQR of this box amounts to about \qty{40}{\percent} of its median at $\nDNN = \num{1000}$, in the median over all design goals.
This scatter originates mainly from the different initial data sets $\D_0$ of the runs, which determine not only the starting point of a run but, through the Gaussian process, also its entire subsequent search.
It is considerable, but still well below the spread between the design goals in \autoref{fig:eta_all}, from \numrange{17.5}{47.6} around a median of \num{33}, i.e., about \qty{90}{\percent}.
The calibrations of the surrogate scatter much less: at $\nDNN = \num{1000}$, the IQR of their costs amounts to about \qty{8}{\percent} of $|\CNNmed|$, compared to about \qty{30}{\percent} of $|\Cmed|$ for the BO runs at the matching budget.

\paragraph{Limitations}
The limitations of the comparison stated in \autoref{sub:Methods:comparison} take the following extent here.
The cap imposed by the initial data set is attained at $\nDNN=100$ by \num{31} of the \num{53} design goals, which reach the quality of the smallest surrogate already within their initial Latin hypercube design.
This level therefore measures the cap rather than the BO.
For these design goals, \num{16} structures sampled without any knowledge of the design goal already perform as well as a surrogate trained on \num{100} data points, and the BO might have matched it with even fewer data points, had it been allowed to stop within its initial data set.
Their break-even number of \num{6.7} is thus only a lower bound of what the BO could attain.

Beyond the tolerance $\epsilon$ of \autoref{eq:nmatch}, the cost $\CNNmed$ of the surrogate-based designs is not monotone in $\nDNN$ for \num{36} of the \num{53} design goals, so that it lies below $\C^\text{ref}$ for \num{32} of the \num{212} combinations of design goal and $\nDNN < \num{1000}$.
As the BO runs terminate at $\C^\text{ref}$, their median trajectory does not reach this cost for \num{9} of these combinations, for which $\nmatch$ is known only as a lower bound.
Above all, however, every number reported so far rests on independent studies, in which the data of each BO run are discarded once its design goal is met, although they remain valid for every other design goal.

Several conclusions can be drawn from the independent studies:
\begin{enumerate}[\textit{(\roman*)}]
  \item Even with every design goal solved on its own, the target-specific BO approach is far more data-efficient for a single design goal than the global surrogate-based approach.
  \item The BO approach is the cheaper choice for up to roughly \num{33} typical design goals, whereas a global surrogate pays off only if a larger number of design goals is to be solved in the same design space.
  \item The break-even number is not a property of either approach alone but measures how demanding a design goal is for the BO relative to the surrogate, so that the character of a design goal can indicate in advance which approach is to be preferred.
  \item The differences between the design goals are not an artifact of the run-to-run scatter, which stems almost entirely from the BO runs rather than from the surrogate calibrations.
  \item More informative initial data promise a lower and more reliable budget of the BO.
\end{enumerate}

\subsubsection{Design goals in sequence}\label{sub:Result:Seq}
The independent studies of \autoref{sub:Result:Agg} are extensive, with $\nruns$ runs for every design goal, but conservative toward the BO approach.
Next, we consider a more realistic scenario in a smaller number of studies, in which the design goals are solved in sequence and the data acquired for the previous ones are reused, cf.\ \autoref{eq:nmatch_seq}.

\paragraph{Study design}
We draw the design goals of the ensemble, $n_\C=\num{53}$ in total, in random order and solve them one after another.
Each BO run starts from the data set that its predecessors have accumulated rather than from a fresh initial data set $\D_0$.
Each run is terminated on the same reference level as before.
All data are kept until the end of the sequence.
The random order matters, as an early design goal contributes data that a later one may exploit, wherefore we run $\nperm=\num{9}$ independent permutations of the ensemble, in the following called chains.
The sequential study is carried out for the surrogate reference $\CNNmed$ of the models trained on $\nDNN=\num{1000}$ only.

\begin{figure}
  \centering
  \includegraphics[width=\columnwidth]{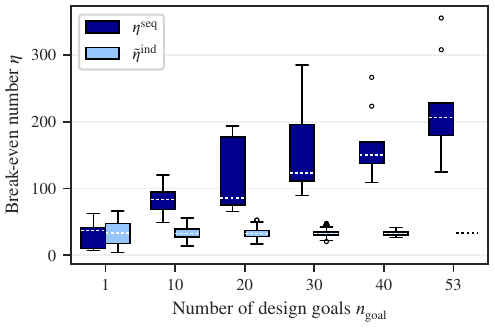}
  \caption{Break-even number $\nBEseq$ of the design goals solved in sequence (dark blue) and median break-even number $\nBEsingle$ of the independent studies (light blue) over the number of design goals to be solved $\ngoal$, cf.\ \autoref{eq:nBEsingle}.
  The boxes summarize the $\nperm=\num{9}$ chains for $\nBEseq$ and the random sets $\mathcal{G}$ for $\nBEsingle$, of which only one exists for $\ngoal = n_\C$.
  The box shows the IQR, the line in the box the median, and the whiskers the most extreme values within 1.5 times the IQR.
  Values outside the whiskers are marked as open circles.}
  \label{fig:BE_seq}
\end{figure}

For every chain, $\nBEseq(\ngoal)$ of \autoref{eq:nBEseq} is read off after its first $\ngoal \leq n_\C$ design goals, with $n_\D^\text{seq}(\ngoal)$ comprising the initial data set and all evaluated candidates up to the last iteration of the $\ngoal$\nobreakdash-th design goal.
For the independent studies, we evaluate $\nBEsingle(\ngoal)$ of \autoref{eq:nBEsingle} for up to \num{10000} random sets $\mathcal{G}$ per $\ngoal$, or all of them if there are fewer, which is the case for $\ngoal=1$ and $\ngoal=n_\C$ among the values shown in \autoref{fig:BE_seq}.

\paragraph{Result}
\Autoref{fig:BE_seq} shows both break-even numbers over the number of design goals $\ngoal$ to be solved.
For a single design goal, both rest on BO runs that start from their own initial data set.
They differ, however, in that $\nBEseq(1)$ stems from a single run per chain, whereas $\nBEsingle(1)$ stems from the median trajectory over $\nruns$ runs, and in their sample sizes, with only $\nperm=\num{9}$ chains against all $n_\C=\num{53}$ design goals.
With every further design goal, however, the break-even number of the chains grows.
Each new design goal draws on the data accumulated for all previous ones and thus on a growing knowledge of the design space.
The median of the independent studies, in contrast, stays roughly constant at $\nBEsingle \approx \num{33}$, as it estimates the same quantity for every $\ngoal$, and only its spread decreases, as the median over more design goals fluctuates less between the random sets.

For $\ngoal = \num{30}$ design goals, the chains reach a break-even number of $\nBEseq \approx \num{123}$ in the median, almost four times that of the independent studies.
For all \num{53} design goals, it amounts to about \num{206}, with a \qty{95}{\percent} confidence interval of \numrange{148}{308}.
The individual chains range from \num{125} to \num{356}, depending on the order of the design goals.
As $\nBEseq(53)$ carries the average cost per design goal beyond the ensemble, it presumes further design goals of a similar kind.
Over the last \num{13} design goals, a chain needs only \num{0.7} data points per design goal in the median, well below its average of about six, so that this extrapolation is rather conservative.
Even for the least favorable order, the break-even number of \num{125} means that the BO approach would remain the less data-intensive choice for up to about \num{125} design goals.

Every chain thus solves the whole ensemble with fewer data points than the training data set of the surrogate, \num{310} in the median and at most \num{477}, whereas the independent studies fall short of that, as their matching budgets add up to \num{2306} data points.
In the median, a chain needs fewer than six data points per design goal, i.e., about two iterations, compared to a median matching budget of \num{31} in the independent studies.
Where every evaluation of the forward map requires costly simulations, as in the present use case, this makes the BO approach an economical means of inverse design for whole sets of design goals, as discussed in \autoref{sec:Discussion}.

Several conclusions can be drawn from the sequential study:
\begin{enumerate}[\textit{(\roman*)}]
  \item With the data reused across design goals, the target-specific BO remains the less data-intensive choice for up to about \num{200} design goals in the median and solves the whole ensemble with fewer data points than the training data set of the surrogate.
  \item The target-specific BO thus remains the more economical choice even for large sets of design goals.
  \item The accumulated data act as an adaptive alternative to a global training data set, which covers the design space only where the design goals require it.
  \item The BO approach scales favorably with an expanding set of design goals, which need not be known in advance.
  \item The benefit of reuse is robust with respect to the order of the design goals, although the order affects the required budget.
\end{enumerate}

\section{Discussion}\label{sec:Discussion}
In this work, we set out to inversely design spinodoid metamaterials for fatigue resistance with an improved Bayesian optimization (BO) framework and to quantify its data efficiency against a global, surrogate-based approach.
Both aims are achieved, and the following conclusions can be drawn from the results:
\begin{enumerate}[\textit{(\roman*)}]
  \item \emph{Fatigue-resistant spinodoids can be designed inversely from few data.}
  Although every data point typically requires \num{19} cyclic full-field simulations, the BO finds a spinodoid that is fatigue-resistant, light, stiff, and strong for the representative design goal.
  It reaches the quality of the largest surrogate after \num{91} data points in the median for this design goal and after only \num{31} in the median over all \num{53} design goals.
  \item \emph{The BO is far more data-efficient than a global surrogate.}
  The \num{31} data points that the BO needs in the median are about \num{30} times fewer than the \num{1000} training data points of the surrogate whose quality they match.
  Solved independently, the design goals thus have a median break-even number of \num{33}, i.e., the BO remains the cheaper choice for up to about \num{33} of them.
  \item \emph{The designed structure is robust with respect to the initial data, whereas the required budget is not.}
  All BO runs for the representative design goal arrive at nearly the same columnar structure, which the surrogate-based approach confirms.
  Their budgets, however, range from \num{45} to \num{168} data points, depending on the initial data set $\D_0$.
  \item \emph{Solid that is continuous along the load renders spinodoids fatigue-resistant at high stiffness.}
  The fatigue ranking parameter follows the peak strain in the solid, i.e., the share of the prescribed strain that the solid carries times the localization of the strain within it.
  At higher volume fractions, columns and, to a lesser extent, lamellae aligned with the load are therefore preferable, as their solid is continuous in the loading direction and spreads the plastic strain evenly.
  \item \emph{Fatigue resistance cannot be designed in isolation.}
  Which morphology attains the lowest fatigue ranking parameter depends on the volume fraction: below about $\vf \approx \num{0.6}$ it is lamellae normal to the load, above it structures aligned with the load.
  Morphology and volume fraction therefore have to be designed jointly, and further requirements such as stiffness have to enter the cost function.
  \item \emph{The character of a design goal indicates which approach to prefer.}
  For prescribed target values or reduced objectives, the BO reaches the quality of the largest surrogate within one to three iterations beyond its initial data set.
  Competing drivers and narrow admissible regions require it to explore and thus two to three times as many data points.
  As these differences exceed the run-to-run scatter of the BO, the character of a design goal indicates in advance where the BO is most advantageous.
  \item \emph{With the data reused, the BO remains the cheaper choice even for large sets of design goals.}
  Solved in sequence, the whole ensemble requires only \num{310} data points in the median, fewer than the training data set of the surrogate.
  The BO thus remains the cheaper choice for up to about \num{200} design goals of this kind in the median.
  As later design goals require hardly any new data, the accumulated data cover the design space only where the design goals lead and thus act as an adaptive alternative to a global training data set.
\end{enumerate}

Considering these conclusions, this work makes fatigue resistance accessible to the inverse design of spinodoids, which has so far addressed predominantly elastic and static properties \citep{Kumar2020,Thakolkaran2025,Kansara2026}.
It is the data efficiency of the target-specific BO that renders this practicable.
This efficiency follows from how both approaches spend their data.
A global surrogate has to resolve the whole design space before yielding a first design, whereas the BO places its data where the design goal requires them.
As both approaches are compared at equal quality, measured with the true forward map, it comes without a loss in accuracy.
Most assumptions of the comparison are even conservative toward the BO, cf.\ \autoref{sub:Methods:comparison}.

These numbers also put the data demand of inverse design into perspective.
Global approaches typically require thousands to millions of structure--property pairs \citep{Kumar2020,Bastek2022,VantSant2023,Liu2024}, which is out of reach for fatigue and other inelastic properties from full-field simulations or experiments.
Embedding prior knowledge can lower this demand considerably, e.g., to \num{75} data points for the elastic properties of spinodoids when the surrogate exactly fulfills their physical constraints and symmetries \citep{Rosenkranz2025}.
Both approaches compared here, in contrast, are implemented without such prior knowledge and thus apply to any inverse design task.
The BO might profit similarly from prior knowledge, e.g., through adapted kernels.
Previous benchmarks have quantified the acceleration of BO and related sequential-learning schemes over random sampling \citep{Rohr2020,Liang2021}, and the present break-even analysis complements them by a comparison with the global alternative.
As it requires only the costs of designs evaluated with the true forward map, it transfers to other inverse design approaches and use cases.
A global surrogate remains preferable when a very large number of design goals is to be solved in the same design space, when designs are needed instantly, or when a suitable data set exists already.

While these findings underline the potential of target-specific BO for expensive inverse design, they are subject to the following limitations:
\begin{enumerate}[\textit{(\roman*)}]
  \item We compare one surrogate and one BO implementation, both without prior knowledge of the properties, at the quality that the surrogate reaches.
  The break-even numbers are not a property of either approach alone, as they depend on the design goal, the surrogate, and the settings of the BO.
  Two properties of the comparison favor the BO, the selection of its best design among noisy evaluations and the termination of its runs at the reference cost, cf.\ \autoref{sub:Methods:comparison}.
  The numbers thus indicate orders of magnitude for the present use case rather than universal ratios.
  \item The study is purely numerical and covers one class of metamaterials in a 4D design space, a single strain-controlled cyclic load case, and a generic elasto-plastic material.
  The fatigue ranking parameter ranks the fatigue susceptibility of structures relative to each other rather than predicting their fatigue life, cf.\ \autoref{app:Simu:Rank}.
  Other fatigue measures can be employed in the same way, as both approaches treat the forward map as a black box.
  \item We price both approaches at the same cost per data point and do not consider wall-clock time, in which the surrogate benefits from simulating its training data all at once.
\end{enumerate}

Future research might investigate how the break-even number develops in higher-dimensional design spaces, extend the inverse design to other architected materials and loading conditions, and validate the designs experimentally.
More informative initial data and a stopping criterion within the initial data set might lower the budget of the BO further.
A cheaper proxy of the fatigue property, e.g., from fewer load cycles, would lower the cost per data point of both approaches alike and leave their break-even number unchanged.
Combined with the full simulation in a multi-fidelity BO, however, it might lower the budget of the BO as well.
Combining both approaches, e.g., by training a global surrogate on the data of sequential BO runs, appears promising when design goals emerge over time.

In conclusion, target-specific BO renders the inverse design of spinodoids for an expensive, fatigue-related property feasible and requires far fewer data than a global surrogate, for a single design goal and, with its data reused, for up to about \num{200} design goals.
Whenever data are this expensive, target-specific BO is the method of choice for inverse design.

\section*{Author contribution statement}
\textbf{Alexander Ra{\ss}loff}: Conceptualization, Formal analysis, Investigation, Methodology, Software, Validation, Visualization, Writing -- original draft.\par
\textbf{Max Rosenkranz}: Conceptualization, Investigation, Methodology, Software, Writing -- original draft.\par
\textbf{Tom Schneider}: Methodology, Software, Writing -- original draft.\par
\textbf{Alexandra Otto}: Methodology, Software, Writing -- original draft.\par
\textbf{Markus K\"astner}: Funding acquisition, Resources, Supervision, Writing -- review and editing.\par

\section*{Declaration of competing interest}
The authors declare that they have no known competing financial interests or personal relationships that could have appeared to influence the work reported in this paper.

\section*{Declaration of generative AI and AI-assisted technologies in the manuscript preparation process}
During the preparation of this work, the authors used Claude Opus~5.5 (Anthropic) to draft and revise passages of text, improve language and readability, and assist with the implementation and documentation of the source code.
It further assisted in checking the references.
All generated text was reviewed and edited by the authors.
The authors tested the source code and validated its outputs to ensure the correctness of the reported results.
All statements, numerical values, and references were verified to ensure that the manuscript reflects the authors' own analysis and conclusions.
The authors take full responsibility for the content of the published article.

\section*{Acknowledgments}
This work is funded by the Deutsche Forschungsgemeinschaft (DFG, German Research Foundation) within the Research Training Group GRK~2868 D${}^3$ -- project number 493401063.
It is further supported by the DFG under project number 562094916 within the Priority Program \emph{DaMic -- Data-driven alloy and microstructure design of sustainable structural metals} (SPP~2489).

The authors gratefully acknowledge the computing time made available to them on the high-performance computers \emph{barnard}, \emph{romeo}, and \emph{capella} at the NHR Center of TU Dresden.
This center is jointly supported by the Federal Ministry of Research, Technology and Space of Germany and the state governments participating in the NHR (\url{www.nhr-verein.de/unsere-partner}).

\section*{Data availability}
The data that support the findings of this study are available from the corresponding author upon reasonable request.

\bibliographystyle{unsrtnat}

\urlstyle{same}
\bibliography{Rassloff2026_literature}

\appendix
\counterwithin{equation}{section}
\counterwithin{figure}{section}
\counterwithin{table}{section}

\section{Efficiency improvement in Bayesian optimization framework}\label{app:efficiency}
As stated in \autoref{sub:Methods:BO}, two changes notably improved the efficiency of our Bayesian optimization (BO) framework compared to our previous work \citep{Rassloff2025}.
In the first change \emph{(i)}, instead of roughly approximating the covariance matrix of the cost function, we estimate its distribution by Monte Carlo (MC) sampling.
The second change \emph{(ii)}, specific to the spinodoid use case, is the use of periodic volume elements.
Both are described in the following, before their combined effect is illustrated on a representative example.

\paragraph{(i) Covariance matrix approximation}
In our previous work \citep{Rassloff2025}, we modeled the objective by a single Gaussian process (GP) whose mean followed from the properties \p{} predicted by the property GPs, and whose covariance matrix was assembled from the covariance matrices $\ve{K}_{\text{P}_i}$ of these property GPs as
\begin{equation*}
  \ve{K}_{\C} \coloneqq \sum_{i=1}^{n_\p} w_i^2\, \ve{K}_{\text{P}_i} \,,
\end{equation*}
with the weights $w_i$ of the composite cost function, cf.\ \autoref{eq:composite}.
This is exact for a linear composition of mutually uncorrelated properties, and it is cheap to evaluate, as the covariance matrix is assembled once per acquisition step.
For a nonlinear composition, as introduced by the base objectives of \autoref{sub:Methods:use_case}, it is a rather rough approximation, though.

We therefore now approximate the objective's distribution $\pc$ by MC sampling, as described in \autoref{sub:Methods:BO}: samples are drawn jointly from the $n_\p$ property GPs and each of them is pushed forward through the known cost function $f_\C$.
Thereby, both the nonlinearity of $f_\C$ and the correlations between the candidates of a batch are accounted for.
This is implemented through a custom \texttt{MCAcquisitionObjective} in BoTorch \citep{Balandat2020}.
The gain in accuracy comes at the price of a considerably higher computational effort: instead of drawing from a single GP with a precomputed covariance matrix, all $n_\p$ property GPs have to be sampled, which increases the run time of an acquisition step by roughly a factor of $n_\p$ to typically \qtyrange{1}{5}{\minute} on a single NVIDIA H100 GPU.
Compared to the median of \qty{11}{\minute} on 128 CPUs that the simulation of a single statistical volume element (SVE) requires, cf.\ \autoref{app:Cost}, this is still negligible.

\paragraph{(ii) Periodic volume elements}\label{par:app:Efficiency:PerSVE}
Spinodoids are generated from a Gaussian random field (GRF) $\varphi$ on the cubic domain $\Upomega \coloneqq [0,\,\lDom]^3 \subset \R^3$ of the volume element with edge length $\lDom$, here $\lDom = 2$, cf.\ \autoref{sub:Result:Impl}.
The structure then follows from a level set of $\varphi$ at the threshold corresponding to the prescribed volume fraction $\vf$.
Following \citet{Kumar2020}, we previously computed the GRF in physical space as
\begin{equation}\label{eq:GRF_real}
  \varphi(\ve{x}) \approx \sqrt{\dfrac{2}{n_\text{wave}}} \sum_{i=1}^{n_\text{wave}} \cos{\left( \beta \ve{n}_i \cdot \ve{x} + \gamma_i \right)} \,,
\end{equation}
that is, as a superposition of $n_\text{wave}$ standing waves of the same wavenumber $\beta>0$ with directions $\ve{n}_i$ and phase angles ${\gamma_i\sim\mathcal{U}_{[0,\, 2\pi)}}$, which approaches a GRF if $n_\text{wave}$ is sufficiently large.
Here, $\mathcal{U}$ indicates a uniform distribution.
The anisotropy is introduced by restricting the wave directions
\begin{equation}\label{eq:GRF_cones}
  \begin{aligned}
  &\ve{n}_i \sim \mathcal{U}_{\mathcal{\tilde{S}}^2} \quad \text{with} \\
  &\mathcal{\tilde{S}}^2 \coloneqq \Bigl\{ \ve{k}\in\mathcal{S}^2 \Bigm| \bigvee_{j=1}^{3} \left|\ve{k}\cdot \hat{\ve{e}}_j \right| > \cos{\ut_j} \Bigr\}
  \end{aligned}
\end{equation}
to cones of the angles $\ut_j$ around the respective Cartesian basis vectors $\hat{\ve{e}}_j$, where ${\mathcal{S}^2\coloneqq\left\{ \ve{k} \in \R^3 \mid \left| \ve{k} \right|=1 \right\}}$ denotes the surface of the 3D unit sphere.

As \autoref{eq:GRF_real} defines $\varphi$ on all of $\R^3$, it has to be cut to $\Upomega$.
The wave directions being drawn from a continuous distribution, they are generally incommensurate with $\Upomega$, so the cut renders the volume element non-periodic.
Periodic ones are, however, favorable here: the properties are computed with a fast Fourier transform (FFT)-based solver of DAMASK, which inherently imposes periodic boundary conditions, cf.\ \autoref{app:Simu:DAMASK}, and applying these to periodic volume elements converges faster to the structure's inherent representative property than applying them to non-periodic domains~\cite{Schneider2022}.
We therefore compute the GRF in Fourier space instead, which restricts the wave vectors to the reciprocal grid of $\Upomega$, so that the volume element is periodic by construction and no cut is required, cf.\ \autoref{app:Spino}.

\paragraph{Illustrative example}
We demonstrate the combined effect of both changes on one of the design goals of our previous work \citep{Rassloff2025}: designing a spinodoid whose three directional Young's moduli match those of a bone sample,
\begin{equation}\label{eq:E_ref}
  \bar E_x^\text{ref} = \qty{0.47}{\giga\pascal}, \:
  \bar E_y^\text{ref} = \qty{0.52}{\giga\pascal}, \:
  \bar E_z^\text{ref} = \qty{1.12}{\giga\pascal} \,,
\end{equation}
please refer to \citep{Rassloff2025} for their derivation.
The single stiff direction suggests a columnar spinodoid, wherefore we reduce the design space to the two cone angles $\ut_1$ and $\ut_2$ and the volume fraction $\vf$, with $\ut_3=0$ fixed.
Rather than the composite formulation of \autoref{eq:composite}, the cost function of our previous work \citep{Rassloff2025}
\begin{equation}\label{eq:cost_bone}
  \C \coloneqq \sum_{i \in \{x,\,y,\,z\}} \qty{1}{\per\giga\pascal\squared} \left( \bar E_i - \bar E_i^\text{ref} \right)^2
\end{equation}
is employed here, so that both frameworks are compared on the same cost function.
It is rendered dimensionless by the factor $\qty{1}{\per\giga\pascal\squared}$ and is stated in percent below.
Both optimizations start from the same initial data set of $n_0=3$ data points, deliberately placed in one corner of the design space to challenge the exploration capabilities, and acquire $q=3$ data points per iteration.

\begin{figure}
  \centering
  \begin{tikzpicture}
    \node[anchor=south west,inner sep=0pt] (img) at (0,0) {\includegraphics[width=\columnwidth]{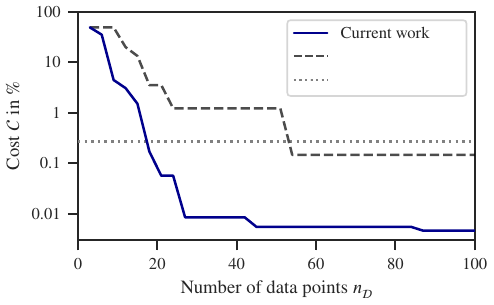}};
    \begin{scope}[x={(img.south east)},y={(img.north west)},font=\rmfamily\fontsize{8}{9.6}\selectfont,text={black!85}]
      \input{figures/comparison_BO_old_new_cite.tex}
    \end{scope}
  \end{tikzpicture}
  \caption{Efficiency improvement of the BO framework, demonstrated on the design of a columnar spinodoid matching the directional Young's moduli of a bone sample, cf.\ \autoref{eq:E_ref}.
  Shown is the best cost $\C$, cf.\ \autoref{eq:cost_bone}, found up to a given number of data points $n_\D$ for the present framework and for our previous one \citep{Rassloff2025}.
  The dotted line marks, as a rough reference only, the cost of the design reported by \citet{Kumar2020} for the same target.}\label{fig:comp_BO_old_new}
\end{figure}

\Autoref{fig:comp_BO_old_new} compares the best cost found so far over the number of data points $n_\D$ for both frameworks.
As a rough reference, the cost of the design reported by \citet{Kumar2020} for the same target is indicated as well.
As \citet{Kumar2020} employed a global model fitted to the entire stiffness tensor, this value is only indicative.
Starting from \nobr{\C\approx\qty{49}{\percent}}, the present framework reaches this reference of \qty{0.27}{\percent} after $n_\D=18$ data points, whereas the previous one requires $n_\D=54$ -- a threefold reduction of the number of expensive property evaluations.
As it rests on a single run per framework, this factor is indicative only.
The improvement persists beyond the reference: within a budget of about \num{100} data points, the present framework attains a final cost of \qty{0.005}{\percent}, roughly \num{30} times lower than the \qty{0.15}{\percent} at which the previous framework stagnates.

\section{Spinodoid metamaterials}\label{app:Spino}
Spinodoid metamaterials are inspired by the complex bicontinuous morphologies generated during spinodal decomposition, whereby an initially homogeneous mixture separates into two phases through a diffusion-driven process \citep{Cahn1961}.
In the early, linear stage of this process, the phase field can be approximated by a Gaussian random field, i.e., a superposition of standing waves whose wave vectors are drawn uniformly from the unit sphere $\mathcal{S}^2$ with random phase offsets $\gamma_i$, cf.\ \autoref{eq:GRF_real}.

\begin{figure*}
  \centering
  \begin{subfigure}[b]{0.25\textwidth}
    \centering
    \includegraphics[width=0.75\linewidth]{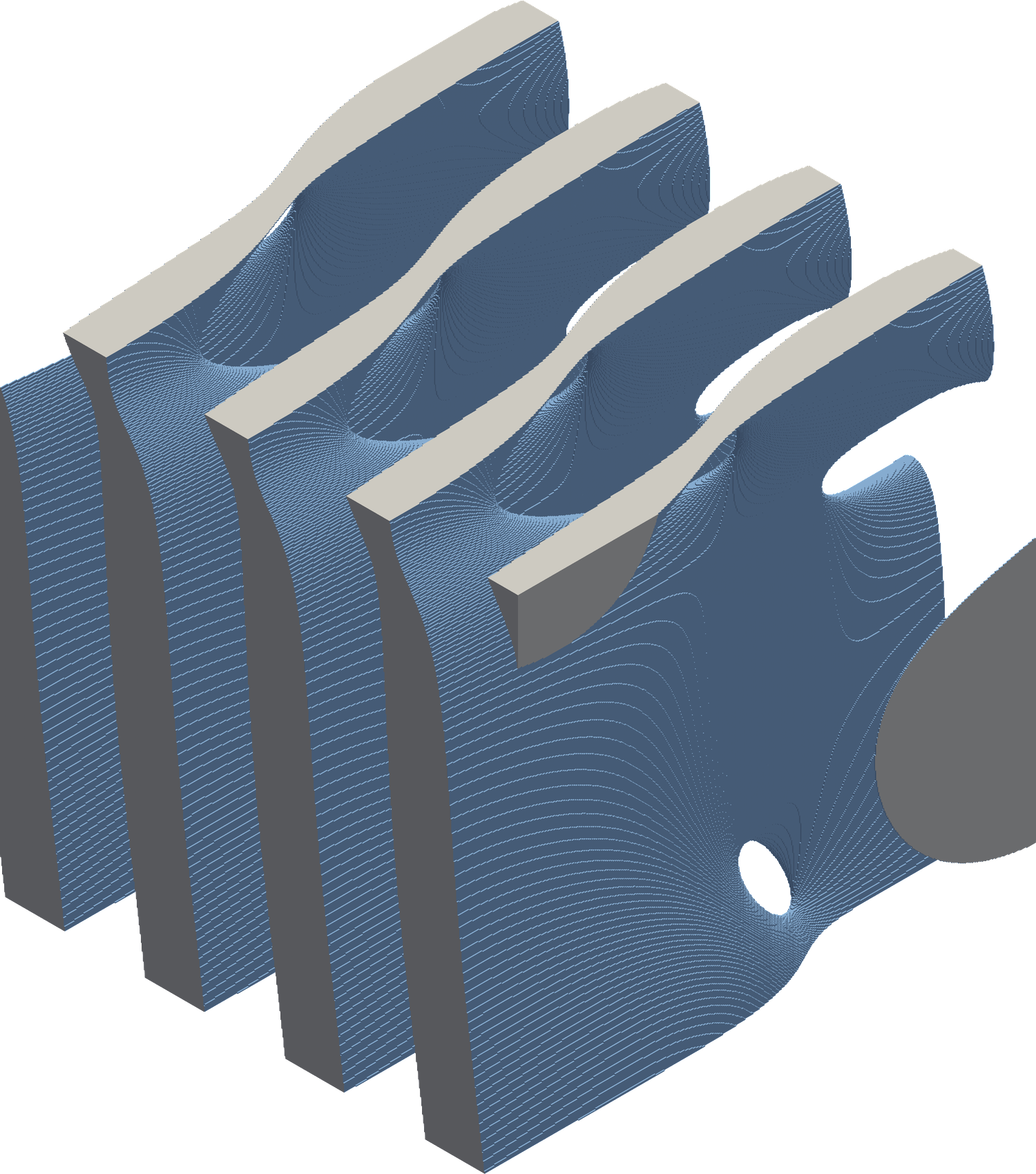}
    \caption{lamellar}\label{fig:spino:lam}
  \end{subfigure}%
  \begin{subfigure}[b]{0.25\textwidth}
    \centering
    \includegraphics[width=0.75\linewidth]{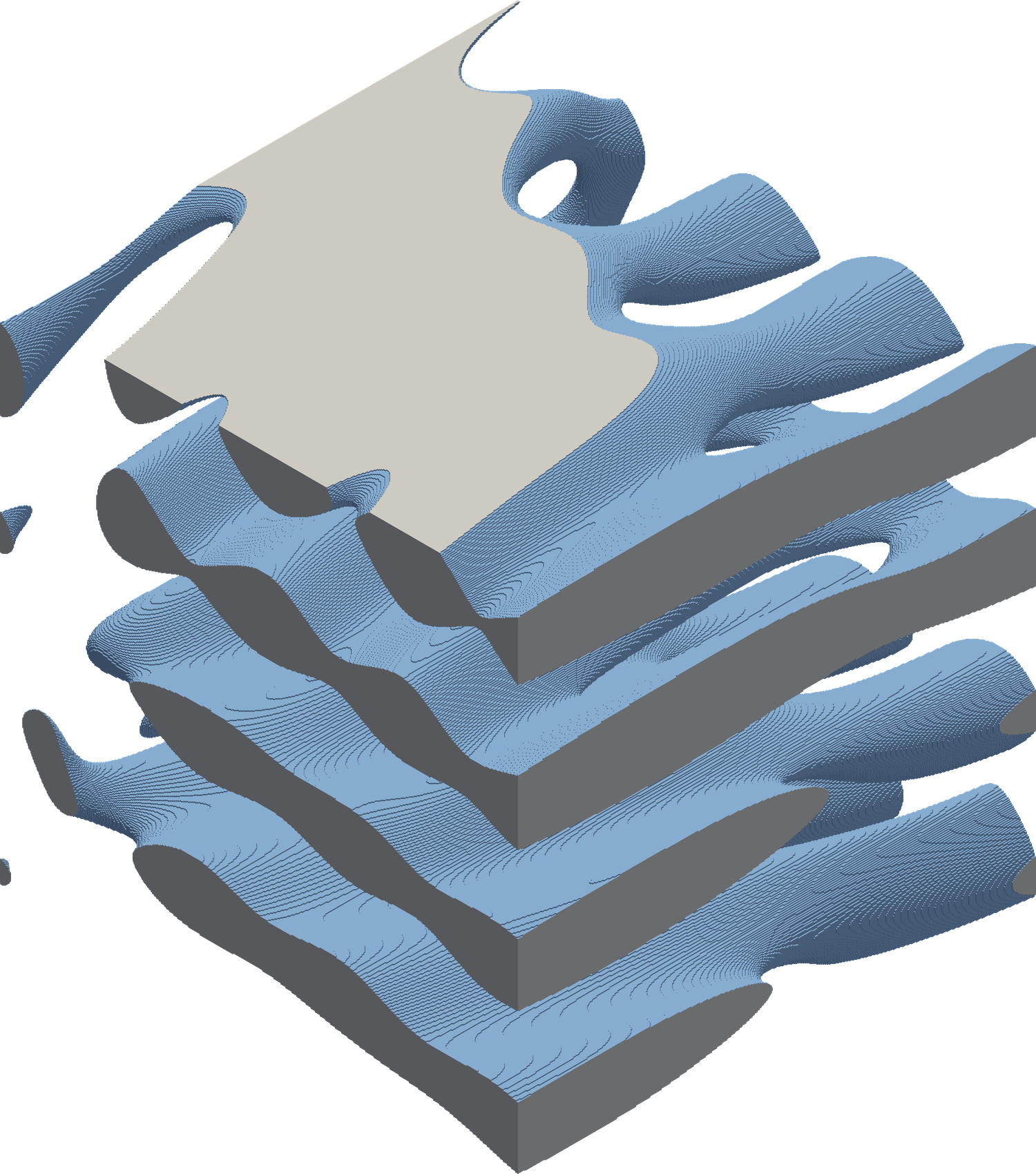}
    \caption{columnar}\label{fig:spino:col}
  \end{subfigure}%
  \begin{subfigure}[b]{0.25\textwidth}
    \centering
    \includegraphics[width=0.75\linewidth]{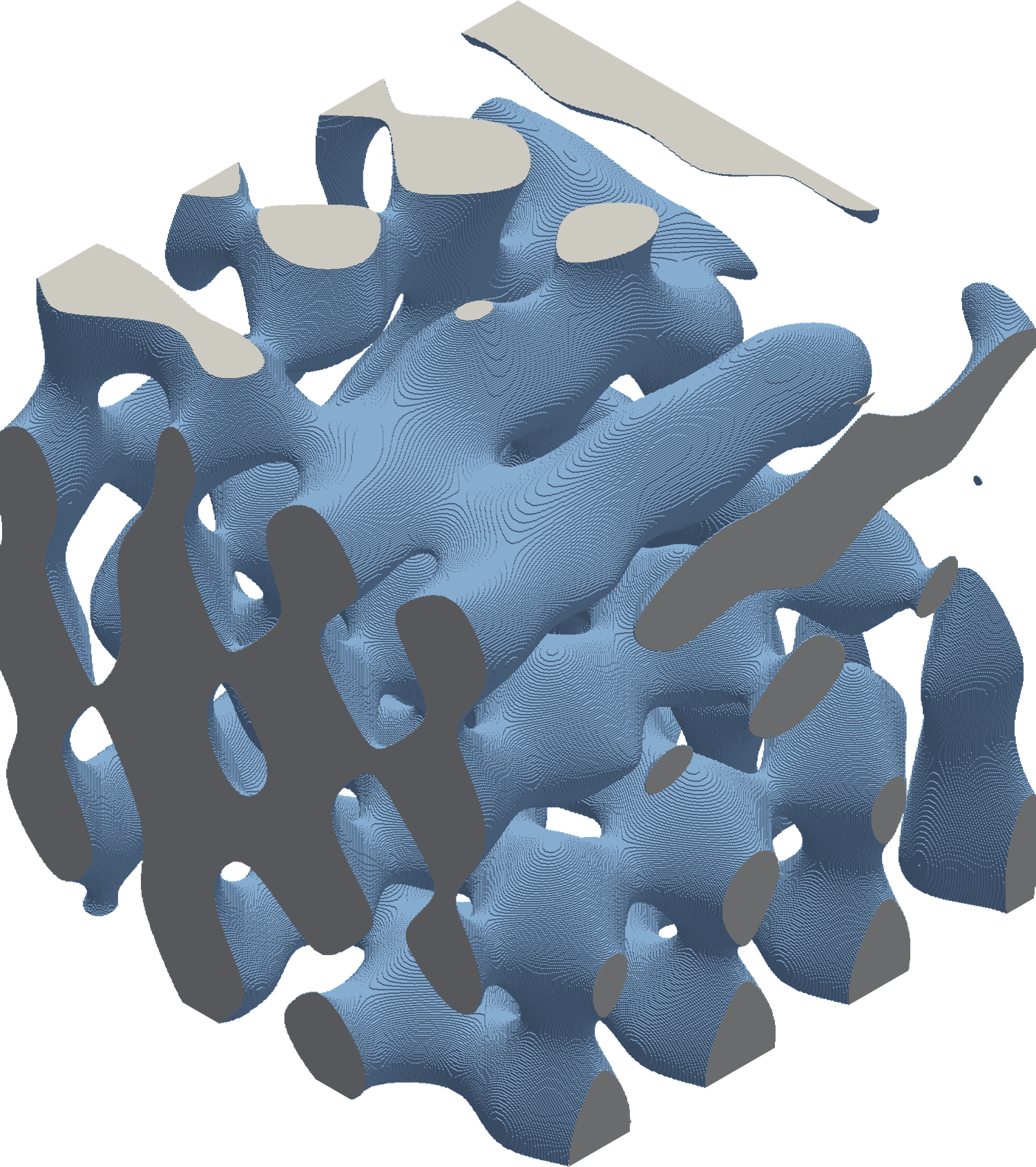}
    \caption{cubic}\label{fig:spino:cub}
  \end{subfigure}%
  \begin{subfigure}[b]{0.25\textwidth}
    \centering
    \includegraphics[width=0.75\linewidth]{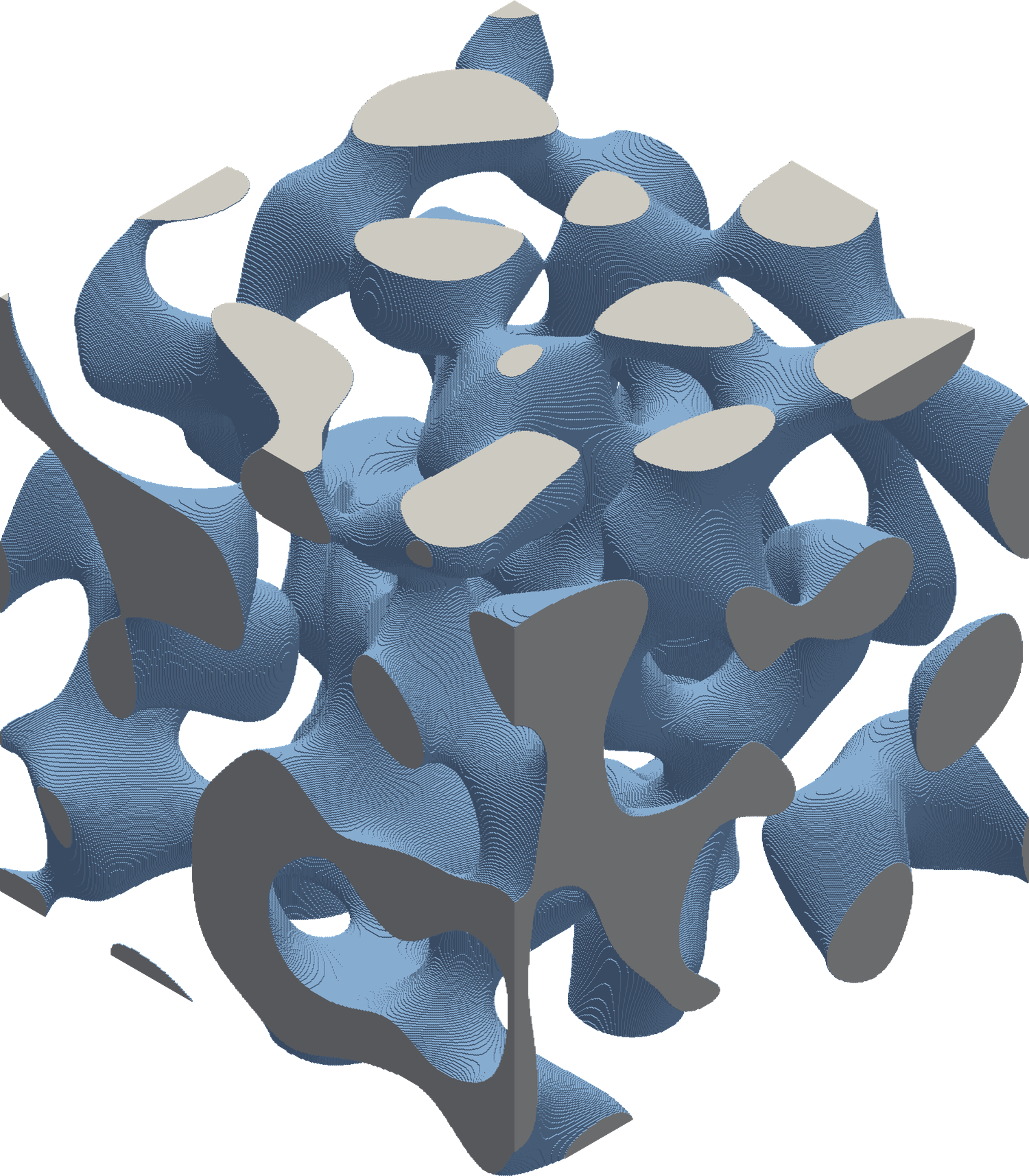}
    \caption{isotropic}\label{fig:spino:iso}
  \end{subfigure}
  \\[2pt]
  \begin{subfigure}[b]{0.25\textwidth}
    \centering
    \includegraphics[trim=0 24bp 0 0,clip,width=\linewidth]{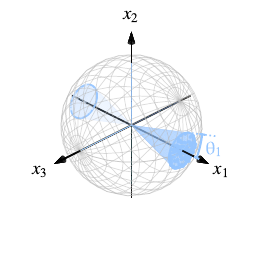}
    \caption{$\thet =(\qty{15}{\degree},\,0,\,0)$}\label{fig:spino:sphere_lam}
  \end{subfigure}%
  \begin{subfigure}[b]{0.25\textwidth}
    \centering
    \includegraphics[trim=0 24bp 0 0,clip,width=\linewidth]{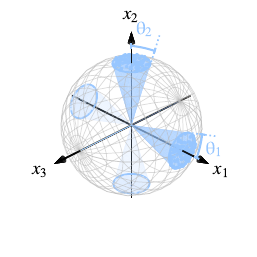}
    \caption{$\thet =(\qty{15}{\degree},\,\qty{15}{\degree},\,0)$}\label{fig:spino:sphere_col}
  \end{subfigure}%
  \begin{subfigure}[b]{0.25\textwidth}
    \centering
    \includegraphics[trim=0 24bp 0 0,clip,width=\linewidth]{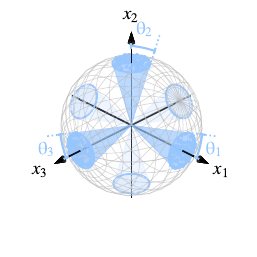}
    \caption{$\thet =(\qty{15}{\degree},\,\qty{15}{\degree},\,\qty{15}{\degree})$}\label{fig:spino:sphere_cub}
  \end{subfigure}%
  \begin{subfigure}[b]{0.25\textwidth}
    \centering
    \includegraphics[trim=0 24bp 0 0,clip,width=\linewidth]{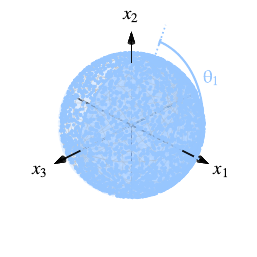}
    \caption{$\thet = (\qty{90}{\degree},\,0,\,0)$}\label{fig:spino:sphere_iso}
  \end{subfigure}
  \caption{The four spinodoid classes.
  Top row (\subref{fig:spino:lam}--\subref{fig:spino:iso}): realizations at a volume fraction $\vf=0.3$.
  Bottom row (\subref{fig:spino:sphere_lam}--\subref{fig:spino:sphere_iso}): corresponding admissible wave-vector directions on the unit sphere, restricted to cones of half-angle $\ut_i$ about the Cartesian axes $\mathrm{x}_i$.
  }\label{fig:spino_classes}
\end{figure*}

\citet{Kumar2020} introduced tunable anisotropy into this construction by requiring each wave-vector direction $\ve{n}_i$ to fall within a cone-shaped angular range around at least one of the Cartesian axes $\hat{\ve{e}}_1,\hat{\ve{e}}_2,\hat{\ve{e}}_3$, with cone half-angles $\ut_j \in \TSpace^{(\ut)}$, cf.\ \autoref{eq:GRF_cones}.
The number of non-zero angles, together with their values, determines the resulting morphology.
A single non-zero angle produces a lamellar structure, two non-zero angles a columnar structure, and three non-zero angles a cubic structure.
Setting a single angle to $\qty{90}{\degree}$ admits all wave directions and produces the isotropic case.
Representative examples of all four classes are shown in \autoref{fig:spino_classes}.

Since the fast Fourier transform (FFT)-based homogenization scheme used in this work, cf.\ \autoref{app:Simu:DAMASK}, uses periodic boundary conditions, we generate spinodoid structures using the periodic reformulation of \citet{Thakolkaran2025}, which is periodic by construction and thus avoids the boundary mismatch a non-periodic structure would otherwise cause.

The construction starts from a Gaussian white-noise field $\varphi_{\mathrm{noise}}$, with independent standard-normal values on the computational grid.
A spatially correlated phase field is then generated by filtering this field in Fourier space,
\begin{equation*}
  \varphi \coloneqq
  \mathcal{F}^{-1}\Big[
  \mathcal{F}[\varphi_{\mathrm{noise}}]
  \odot
  \sqrt{\rho[\varphi_{\mathrm{filter}}]}
  \Big]\,,
\end{equation*}
where the spectral density function
\begin{equation*}
  \rho[\varphi_{\mathrm{filter}}](\ve{k}) \coloneqq
  \exp\!\left(
  -\frac{(r-\nu)^2}{2\lambda_r^2}
  \right) \odot
  \sum_{j=1}^{3}
  s\!\left[
  -\lambda_\varphi(\upphi_j-\ut_j)
  \right]
\end{equation*}
prescribes the radial wavenumber distribution and directional anisotropy, with the sigmoid function $s[x] \coloneqq \tfrac{1}{2}\left(1+\tanh x\right)$.
Here, $r \coloneqq \|\ve{k}\|$ is the wavenumber magnitude and
\begin{equation*}
  \upphi_j \coloneqq
  \arccos\left(
  \frac{|\vc{k}_j|}{r}
  \right)
\end{equation*}
denotes the angle between $\ve{k}$ and the $j$\nobreakdash-th principal axis.
The parameters $\nu$ and $\lambda_r$ control the center and bandwidth of the radial spectral band, respectively, while $\lambda_\varphi$ determines the sharpness of the directional constraint.
In the limit $\lambda_\varphi\rightarrow\infty$, the smooth angular constraint approaches a hard cone constraint.

The sum runs over all three axes, including those with a vanishing angle.\footnote{Such a term does not vanish but admits a narrow band of directions within about \qty{9}{\degree} of its axis, weighted by at most one half.
For $\thet = (\qty{15}{\degree},\,0,\,0)$, these bands carry about \qty{10}{\percent} of the spectral power, and for $\thet = (\qty{15}{\degree},\,\qty{15}{\degree},\,0)$ about \qty{3}{\percent}.}
As the cone terms are summed rather than joined as in \autoref{eq:GRF_cones}, however, directions within several cones are weighted more strongly, and a cone of $\qty{90}{\degree}$ weights the directions normal to its axis only by one half.
Unlike in the non-periodic construction, cf.\ \autoref{app:efficiency}, a structure with one angle of $\qty{90}{\degree}$ is therefore isotropic only approximately, as its remaining angles leave a weak anisotropy.
The parameter $\nu$ is related to the angular wavenumber $\beta$ in the non-periodic spinodoid formulation given in \autoref{eq:GRF_real} through
\begin{equation*}
  \beta = 2\pi\nu\,.
\end{equation*}

The resulting continuous field is converted into a binary solid/void representation by thresholding at $\varphi_0$,
\begin{equation*}
  \chi(\ve{x}) \coloneqq
  \begin{cases}
  1, & \varphi(\ve{x})\leq\varphi_0\,,\\
  0, & \varphi(\ve{x})>\varphi_0,
  \end{cases}
  \qquad
  \varphi_0 \coloneqq \Qp{\vf}(\varphi)\,,
\end{equation*}
where $\Qp{\vf}(\varphi)$ denotes the empirical $\vf$-quantile of the values of $\varphi$ on the grid, so that the solid occupies the target volume fraction $\vf$ of the voxels.

The design vector $\T$ of \autoref{eq:DesignVector} collects the design parameters introduced by \citet{Kumar2020}, whose cone-angle parametrization the periodic reformulation of \citet{Thakolkaran2025} adopted here retains.
It therefore changes how a structure is constructed from a given $\T$, but not the parametrization itself.

The gap in $\TSpace^{(\ut)}$, cf.\ \autoref{eq:DesignSpaceSets:ut}, excludes angles between zero and $\qty{15}{\degree}$, as such narrow cones admit too few wave directions to generate a well-defined topology.
Each angle is therefore either zero or active, and the design space decomposes into seven disjoint subspaces $\TSpaceA$, one for each set $\mathcal{A}$ of active angles,
\begin{equation}
  \begin{split}
    \TSpaceA \coloneqq \big\{ & (\ut_1,\, \ut_2,\, \ut_3,\, \vf) \in \TSpace \;\big|\; \forall j \in \{1,\,2,\,3\} \\
    & \left( \ut_j \neq 0 \iff j \in \mathcal{A} \right) \big\} , \quad \emptyset \neq \mathcal{A} \subseteq \{1,\,2,\,3\}\,.
  \end{split}
  \label{eq:subspaces}
\end{equation}
The cardinality $|\mathcal{A}|$ recovers the morphological classes introduced above: the three lamellar subspaces $\TSpace_{\{1\}}$, $\TSpace_{\{2\}}$, $\TSpace_{\{3\}}$; the three columnar subspaces $\TSpace_{\{1,\,2\}}$, $\TSpace_{\{1,\,3\}}$, $\TSpace_{\{2,\,3\}}$; and the single cubic subspace $\TSpace_{\{1,\,2,\,3\}}$.
The (approximately) isotropic case is not a subspace of its own, but is contained in each of them where at least one active angle attains its upper bound of $\qty{90}{\degree}$.

\section{Sampling of design parameters}\label{app:Sampling}
Both approaches draw their data from the same pool of sampled design vectors: the training and test data sets of the surrogate model, \autoref{app:Sampling:NN}, and the initial data sets of the Bayesian optimization (BO) runs, \autoref{app:Sampling:BOinit}, which are selected from the former.

\subsection{Training and test data sets for the surrogate model}\label{app:Sampling:NN}
The goal of the sampling procedure is to create sets $\{\ind{i}\T\}_{i=1}^{n_{\D}}$ of design vectors $\T \in \TSpace$ of different sizes $n_{\D}$.
These are the basis for the training data sets for the calibration of the surrogate model as described in \autoref{sub:Methods:NN}.
For the sampling, two aspects have to be considered: \emph{(i)} the sampled points should provide good coverage of the design space $\TSpace$, and \emph{(ii)}, to reduce the computational cost, the data sets have to be nested, that is,
\begin{equation}\label{eq:nested_datasets}
  \D_2 \subseteq \D_1 \quad \text{for} \quad n_{\D_2} \leq n_{\D_1}\,,
\end{equation}
so that a larger data set $\D_1$ contains all points of any smaller data set $\D_2$ and the already evaluated data points can be reused.
Therefore, we employ the following sampling strategy.

The $n_{\D}$ data points are distributed fairly across the seven subspaces $\TSpaceA$ of the design space $\TSpace$ introduced in \autoref{eq:subspaces}.
Fairness is defined here in terms of a common resolution $x$ per design parameter, such that the sample density is comparable in all subspaces irrespective of their dimension.
Each of the three 2D subspaces $\TSpace_{\{1\}}$, $\TSpace_{\{2\}}$, and $\TSpace_{\{3\}}$, each spanned by its single active angle $\ut_j$ and the volume fraction $\vf$, thus receives $n_{2\text{D}}=x^2$ points, each of the three 3D subspaces $\TSpace_{\{1,\,2\}}$, $\TSpace_{\{1,\,3\}}$, and $\TSpace_{\{2,\,3\}}$ receives $n_{3\text{D}}=x^3$ points, and the single 4D subspace $\TSpace_{\{1,\,2,\,3\}}$ receives $n_{4\text{D}}=x^4$ points.
The resolution $x$ follows from
\begin{equation*}
  n_{\D} = 3n_{2\text{D}} + 3n_{3\text{D}} + n_{4\text{D}} = 3x^2 + 3x^3 + x^4
\end{equation*}
and is, together with $x^2$, $x^3$, and $x^4$, generally non-integer, so these values are rounded down to the next smaller integer.

Rounding results in a number
\begin{equation}\label{eq:sampling_deficit}
  \Delta_{n_{\D}} \coloneqq n_{\D} - 3\lfloor x^2\rfloor - 3\lfloor x^3\rfloor - \lfloor x^4\rfloor
\end{equation}
of missing points.
This number $\Delta_{n_{\D}}\in\{0,\,1,\,\ldots,\,6\}$ of missing points is compensated by adding $\Delta_{i\text{D}}$ points to the respective subspaces, so that the numbers of points actually sampled read
\begin{equation*}
  n_{i\text{D}} \coloneqq \lfloor x^i \rfloor + \Delta_{i\text{D}} \quad \text{for} \quad i=2,3,4\,,
\end{equation*}
where the $\Delta_{i\text{D}}$ are chosen according to \autoref{tab:data_compensation}.
These rules cover all attainable values of $\Delta_{n_{\D}}$ and exactly recover \nobr{3n_{2\text{D}} + 3n_{3\text{D}} + n_{4\text{D}} = n_{\D}}.
Since the compensation redistributes points between the subspaces, the nesting requirement \autoref{eq:nested_datasets} is met only if none of the numbers $n_{i\text{D}}$ decreases when $n_{\D}$ is increased, which we verified for the data set sizes employed here.

\begin{table}
  \caption{Compensation rules for the data points missing due to rounding, i.e., for $\Delta_{n_{\D}}>0$ in \autoref{eq:sampling_deficit}.
  The quantities $\Delta_{2\text{D}}$, $\Delta_{3\text{D}}$, and $\Delta_{4\text{D}}$ are the numbers of data points added per respective subspace, i.e., if $\Delta_{2\text{D}}=1$, one point is added in each of the three 2D subspaces, amounting to three additional data points.}\label{tab:data_compensation}
  \centering
  \begin{tabular}{l@{\qquad}ccc}
    \toprule
    $\Delta_{n_{\D}}$ & $\Delta_{2\text{D}}$ & $\Delta_{3\text{D}}$ & $\Delta_{4\text{D}}$ \\
    \midrule
    1 & 0 & 0 & 1\\
    2 & 0 & 0 & 2\\
    3 & 1 & 0 & 0\\
    4 & 1 & 0 & 1\\
    5 & 1 & 0 & 2\\
    6 & 1 & 1 & 0\\
    \bottomrule
  \end{tabular}
\end{table}

To allow the data points of a smaller data set to be reused within larger data sets while still ensuring good coverage across all data set sizes, we employ Halton sequences for the sampling.
Halton sequences are deterministic and are constructed such that, for every $k$, their first $k$ terms are well distributed, that is, they are of low discrepancy.
A Halton sequence
\begin{equation*}
  \mathcal{H}_b:\N_{>0} \to(0,\,1)\cap\mathbb{Q}, \,\,\, k \mapsto \mathcal{H}_b(k)
\end{equation*}
with an integer base $b \geq 2$ is a sequence of rational numbers between $0$ and $1$.
The $k$\nobreakdash-th number of this sequence is obtained by writing the number $k$ in base $b$, reversing the order of its digits, and placing the reversed digits after the radix point (the decimal point in base 10).
For example, for determining the fourth term of the sequence with base $b=2$, the number $k=4$ is written in base $b=2$ as $k=(4)_{10}=(100)_{2}$, and reversing the digits and placing them after the radix point gives $(0.001)_{2} = (0.125)_{10}=\frac{1}{8}$.
That is, $\mathcal{H}_2(4) = \frac{1}{8}$.

For generating points in arbitrary dimensions $d$, the sequence
\begin{equation*}
  \begin{aligned}
    \mathcal{H}_{(b_1,\,b_2,\,\ldots,\,b_d)}: \quad &\N_{>0} \to \left( (0,\,1)\cap\mathbb{Q} \right)^d\,, \\
    &k \mapsto \left( \mathcal{H}_{b_1}(k),\, \mathcal{H}_{b_2}(k),\, \ldots,\, \mathcal{H}_{b_d}(k) \right)
  \end{aligned}
\end{equation*}
requires a scalar Halton sequence $\mathcal{H}_{b_i}$ for every dimension $i$, with bases $b_i$ that are pairwise co-prime, that is, no two bases $b_m$ and $b_n$ with $m \neq n$ share a common divisor other than 1.
Choosing pairwise distinct prime numbers ensures this.

For spinodoids, a unique multi-dimensional Halton sequence is used in each of the seven subspaces $\TSpaceA$, with the dimension of the sequence corresponding to the dimension of the subspace.
Accordingly, the number of pairwise co-prime bases used for sampling within a given subspace corresponds to the dimensionality of that subspace: 2-tuples of pairwise co-prime numbers are used for the 2D subspaces $\TSpace_{\{1\}}$, $\TSpace_{\{2\}}$, and $\TSpace_{\{3\}}$, 3-tuples for the 3D subspaces $\TSpace_{\{1,\,2\}}$, $\TSpace_{\{1,\,3\}}$, and $\TSpace_{\{2,\,3\}}$, and a 4-tuple for the 4D subspace $\TSpace_{\{1,\,2,\,3\}}$.
To minimize correlations between the different subspaces, we use each individual base (i.e., each element of a pairwise co-prime tuple) only once per design parameter, that is, only once per column of \autoref{tab:sampling_coprimes}, in which the specific base values used for sampling are listed.
Finally, the points of each Halton sequence, which lie in the unit hypercube, are mapped affinely onto the bounds of the respective subspace, that is, onto those of $\TSpace^{(\ut)}$ for the active angles and of $\TSpace^{(\vf)}$ for the volume fraction, cf.\ \autoref{eq:DesignSpaceSets}.
\begin{table}[h]
  \caption{Bases of the Halton sequences used to generate structure parameters for the training data set.
  Each subspace has a unique tuple of pairwise co-prime bases, such that each base is used only once per design parameter, minimizing the correlation between the design parameters of the sampled points across the subspaces.}
  \label{tab:sampling_coprimes}
  \centering
  \begin{tabular}{l@{\qquad}cccc}
    \toprule
    Subspace & $\ut_1$ & $\ut_2$ & $\ut_3$ & $\vf$ \\
    \midrule
    $(\ut_1,\,0,\,0,\,\vf)$ & 3 & -- & -- & 2 \\
    $(0,\,\ut_2,\,0,\,\vf)$ & -- & 2 & -- & 3 \\
    $(0,\,0,\,\ut_3,\,\vf)$ & -- & -- & 2 & 5 \\
    $(\ut_1,\,\ut_2,\,0,\,\vf)$ & 2 & 3 & -- & 7 \\
    $(\ut_1,\,0,\,\ut_3,\,\vf)$ & 5 & -- & 3 & 11 \\
    $(0,\,\ut_2,\,\ut_3,\,\vf)$ & -- & 5 & 7 & 13 \\
    $(\ut_1,\,\ut_2,\,\ut_3,\,\vf)$ & 7 & 11 & 5 & 17 \\
    \bottomrule
  \end{tabular}
\end{table}

\begin{figure}
  \centering
  \includegraphics{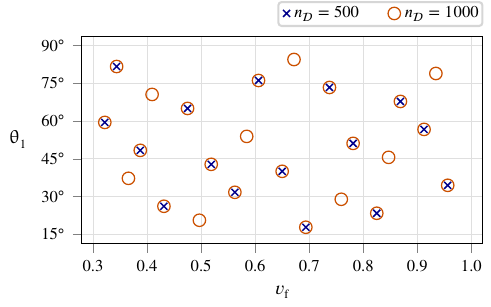}
  \caption{Sampled design parameters for the example of the lamellar subspace $\TSpace_{\{1\}}$ with $\ut_1\neq0$ for the data sets with $n_{\D}=500$ and $n_{\D}=\num{1000}$.
  Sampling with Halton sequences allows generating data sets of varying size, where a larger data set contains all data points of any smaller data set while both exhibit good coverage of the design space.}\label{fig:halton_2d}
\end{figure}

As an example, \autoref{fig:halton_2d} shows the sampled data points in one of the 2D subspaces, $\TSpace_{\{1\}}$, for the data set sizes $n_{\D}=500$ and $n_{\D}=\num{1000}$.
The data set with $n_{\D}=\num{1000}$ contains all points of the smaller data set, while at the same time both data sets exhibit good coverage of the design space.
We generate a separate test data set of \num{150} data points by the same procedure but with a different set of bases for the Halton sequences.

\subsection{Initial data set for the Bayesian optimization}\label{app:Sampling:BOinit}
We take the initial data sets $\D_0$ of the BO runs from the same data set of $n_\D=1000$ data points that is used to train the neural network (NN), so that both approaches start from the same pool of data and no additional simulations are required.
As the design space $\TSpace$, cf.\ \autoref{eq:DesignSpaceFull}, is disconnected, it is first decomposed into its seven subspaces $\TSpaceA$, cf.\ \autoref{eq:subspaces}.
Within every subspace, we draw a Latin hypercube sample over $\vf$ and the active angles and scale it to their respective bounds: two samples in each of the six subspaces with one or two active angles and four in the single subspace with all three active, amounting to $n_0=16$ target points.
For each of them, the closest data point of the existing data set within the same subspace is selected, where the distance is measured in coordinates normalized by their respective ranges.
These $n_0=16$ data points form the initial data set $\D_0$.

\section{Property computation}\label{app:Simu}

\subsection{DAMASK}\label{app:Simu:DAMASK}
We use the open-source software DAMASK~\citep{Roters2019} v3.0.2 to compute the effective properties of the spinodoid metamaterials.
While originally developed to solve crystal-plasticity problems, it has become a versatile tool for multiphysics simulations and mechanical homogenization tasks.
For the present manuscript, we employ the fast Fourier transform (FFT)-based grid solver of DAMASK.
The balance of linear momentum is reformulated as the Lippmann--Schwinger equation~\cite{kabel_efficient_2014,eisenlohr_spectral_2013}
\begin{equation}\label{eq:lippmann_schwinger}
  \ve{F} = \bar{\ve{F}} - \mathcal{F}^{-1} \left( \bm{\Upgamma} : \left( \ve{P}^{(\text{PK})} - \mathbb{C}_0 : \ve{F} \right) (\ve{q}) \right)\,.
\end{equation}
Therein, $\ve{F}$ is the deformation gradient, $\ve{P}^{(\text{PK})}$ is the first Piola--Kirchhoff stress, $\mathcal{F}$ is the Fourier transform, $\bar{(\bullet)}$ denotes the volume average over the volume element and $\bm{\Upgamma}$ is the Gamma operator for a homogeneous reference problem with stiffness tensor $\mathbb{C}_0$.
The Lippmann--Schwinger equation is spatially discretized with regular voxels using the rotated finite-difference scheme of \citet{willot_fourier-based_2015}.
This results in a modified frequency vector in Fourier space $\ve{q}$.
The numerical solution of the system of nonlinear equations with respect to $\ve{F}$ is carried out with PETSc's~\cite{balay_petsc_2024} nonlinear generalized minimum residual method (NGMRES).

As the material model for the spinodoid, we use the isotropic elasto-plasticity model preexisting in DAMASK~\cite{Roters2019}.
The material parameters are loosely motivated by the response of AlSi10Mg, a material commonly used for additive manufacturing \citep{Grimm2025,Gebhardt2022a}.
As the grid solver requires a fully occupied volume element, the material outside the solid is modeled, for numerical reasons, as a soft phase: a linear elastic isotropic material with artificially low stiffness, labeled \texttt{Air}.\footnote{For structures with a very low $\E$, in particular for lamellae normal to the load, the \texttt{Air} phase contributes to the effective stiffness, so that in these cases it must be interpreted as a soft phase, as done in the interpretation of the results in \autoref{subsub:Result:Demo:Mech}.}
The material parameters are displayed in \autoref{tab:material_parameters_compact}.
\begin{table}[t]
  \centering
  \caption{Elastic and plastic material parameters used in the DAMASK simulations.
  The isotropic plasticity model follows the DAMASK formulation based on the internal deformation resistance $\xi$ and a power-law relation between driving stress and deformation rate.}
  \label{tab:material_parameters_compact}
  \small
  \setlength{\tabcolsep}{3pt}
  \renewcommand{\arraystretch}{1.12}
  \begin{tabularx}{\columnwidth}{@{}llll@{}}
    \toprule
    \textbf{Phase} & \textbf{Model} & \textbf{Parameters} & \textbf{Values} \\
    \midrule
    \texttt{Air} & Hooke & $(C_{11},\,C_{12},\,C_{44})$ & $(\num{0.942},\,\num{0.404},\,\num{0.269})$\,\unit{\giga\pascal} \\
    \texttt{AlSi10Mg} & Hooke & $(C_{11},\,C_{12},\,C_{44})$ & $(\num{94.23},\,\num{40.38},\,\num{26.92})$\,\unit{\giga\pascal} \\
    \addlinespace[2pt]
    \texttt{AlSi10Mg} & Isotropic & $(M,\,\dot{\gamma}_{0},\,n)$ & $(\num{1.0},\,\qty{7.5e-5}{\per\second},\,\num{20})$ \\
    \texttt{AlSi10Mg} & Isotropic & $(\xi_{0},\,\xi_{\infty},\,h_{0})$ & $(\num{0.32},\,\num{30.0},\,\num{0.50})$\,\unit{\giga\pascal} \\
    \texttt{AlSi10Mg} & Isotropic & $(a,\,h)$ & $(\num{5.4},\,\num{1.0})$ \\
    \bottomrule
  \end{tabularx}

  \vspace{2pt}
  \footnotesize{
  The elastic response was specified in DAMASK using the cubic stiffness constants
  $(C_{11},\,C_{12},\,C_{44})$.
  These constants satisfy the isotropic relation
  $C_{44}=(C_{11}-C_{12})/2$ within rounding and are therefore equivalent to an isotropic elastic material with a Young's modulus of \qty{70.0}{\giga\pascal} and a Poisson's ratio of \num{0.30} for AlSi10Mg.
  }
\end{table}

The loading of the periodic volume element is fundamentally subject to periodic boundary conditions, which allows the use of the FFT.
The loading is prescribed via mixed boundary conditions for $\bar{\ve{F}}$ and $\bar{\ve{P}}^{(\text{PK})}$, reading here
\begin{align}\label{eq:bcs}
  \left[ \bar{\vc{F}} \right] = \begin{bmatrix}
  \text{--} & 0 & 0 \\
  0 & \text{--} & 0 \\
  0 & 0 & \bar{\vc{F}}_{33}
  \end{bmatrix}\,\, ,
  \left[ \bar{\vc{P}}^{(\text{PK})} \right] = \begin{bmatrix}
  0 & \text{--} & \text{--} \\
  \text{--} & 0 & \text{--} \\
  \text{--} & \text{--} & \text{--}
  \end{bmatrix}\,,
\end{align}
effectively mimicking a uniaxial tensile loading in the $z$-direction.
A ``--'' in \autoref{eq:bcs} means that this component is not subjected to any boundary condition.

\begin{figure}
  \centering
  \includegraphics[width=\columnwidth]{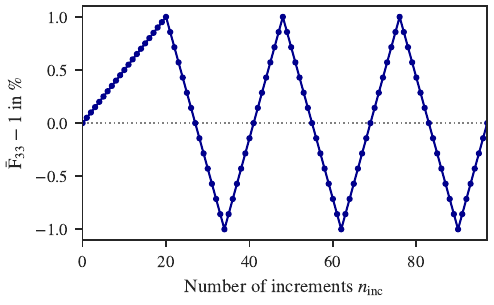}
  \caption{Load case for the numerical simulations: prescribed mean axial strain $\epsbar = \bar{\vc F}_{33} - 1$ over the load increment $n_\text{inc}$.}\label{fig:DAMASK_LC}
\end{figure}

\begin{figure}
  \centering
  \includegraphics[width=\columnwidth]{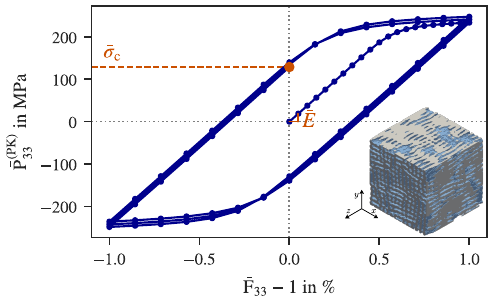}
  \caption{Exemplary stress--strain curve for a columnar spinodoid of $\T=\left(\qty{15}{\degree},\, \qty{15}{\degree},\, \qty{0}{\degree},\, 0.63 \right)$ as depicted in the bottom right part of the figure.
  The slope of the initial loading, which determines $\E$, and the cyclic stress $\sy$ at the end of the last load cycle are marked.}\label{fig:DAMASK_PF}
\end{figure}

The determination of fatigue properties requires the volume element to be loaded cyclically.
This is realized by prescribing a cyclic loading path for $\bar{\vc{F}}_{33}$ with $\dot{\bar{\vc{F}}}_{33}=\qty{1e-2}{\per \second}$, see \autoref{fig:DAMASK_LC}.
We simulate three cycles so that the fatigue indicator parameter (FIP) of the last cycle accounts for the transient cyclic behavior of the material, here cyclic hardening, rather than for the first loading alone.
An illustrative response of a spinodoid to cyclic loading is shown in \autoref{fig:DAMASK_PF}.

\begin{figure}
  \centering
  \includegraphics[width=\columnwidth]{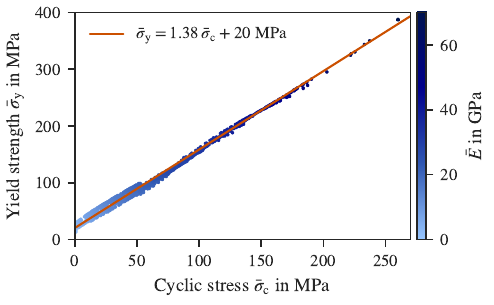}
  \caption{Yield strength $\sigy$ (\qty{0.02}{\percent} offset) over the cyclic stress $\sy$ of the \num{1688} structures of the surrogate verification that yield, colored by the effective Young's modulus $\E$, with the linear relation $\sigy \approx 1.38\,\sy + \qty{20}{\mega\pascal}$.}\label{fig:sigc_sigy}
\end{figure}

From the initial monotonic loading response, we evaluate the effective Young's modulus $\E$, which is comparatively cheap to determine.
We define
\begin{equation*}
  \E \coloneqq \frac{\Delta \bar{\vc S}^{(\text{PK2})}_{33}}{\Delta \bar{\vc E}^{(\text{GL})}_{33}} \Bigl|_{n_\text{inc}=1}
\end{equation*}
as the stiffness in the $z$-direction after the very first loading increment, with the second Piola--Kirchhoff stress and the Green--Lagrange strain
\begin{equation*}
  \bar{\ve S}^{(\text{PK2})} \coloneqq \bar{\ve F}^{-1} \bar{\ve P}^{(\text{PK})} \,, \qquad \bar{\ve E}^{(\text{GL})} \coloneqq \tfrac{1}{2} \bigl( \bar{\ve F}^{\top} \bar{\ve F} - \ve I \bigr)
\end{equation*}
of the volume averages.
The temporal discretization is chosen fine enough to ensure no plasticity during the first increment.
As a second property, we evaluate the cyclic stress
\begin{equation*}
  \sy \coloneqq \bar{\vc P}^{(\text{PK})}_{33} \Bigl|_{n_\text{inc}=97}\,,
\end{equation*}
i.e., the effective stress in the $z$-direction that remains at vanishing macroscopic strain at the end of the last load cycle, cf.\ \autoref{fig:DAMASK_PF}.
It vanishes for structures that remain elastic and increases with their plastic deformation under the prescribed strain amplitude, and thus measures the global hysteresis, or plastification, of a structure.
As it is read directly from the last load increment, it is defined for every structure and requires neither an offset nor a fit of the elastic slope.
For the material model and load case considered here, the cyclic stress also serves as a proxy for the strength of a structure.
To show this, we determine the yield strength $\sigy$ as the stress at a plastic strain of \qty{0.02}{\percent} in the initial loading, averaged over the SVEs, for the \num{1688} structures of the surrogate verification that yield.
Both $\sy$ and $\sigy$ increase linearly with the effective Young's modulus $\E$, with Pearson correlation coefficients of \num{0.998} and \num{0.996}.
With a single solid phase, linear elasticity, and an isotropic $J_2$ plasticity with weak hardening and without kinematic hardening, all structures plastify at similar macroscopic strains, so that both stresses essentially scale with $\E$.
Consequently, $\sigy \approx 1.38\,\sy + \qty{20}{\mega\pascal}$, with a Pearson correlation coefficient of \num{0.998}, cf.\ \autoref{fig:sigc_sigy}.
The relation does not extend to compliant structures that barely plastify under the prescribed strain amplitude, as their cyclic stress tends to zero while their yield strength does not.

\subsection{Fatigue ranking parameter}\label{app:Simu:Rank}
Designing resilient metamaterials requires quantifying how prone a structure is to fatigue.
A measure is needed that accounts for major driving forces of fatigue crack nucleation and propagation and takes the interaction of loading and microstructural geometry into account.
For this purpose, we describe the susceptibility to fatigue of a given structure with a FIP.

FIPs were originally developed within the multiaxial and microstructure-sensitive fatigue communities to translate local, cycle-resolved stress and plastic strain fields into scalar measures of fatigue damage potential.
Early critical-plane formulations, most notably the Fatemi--Socie parameter combining shear strain amplitude with normal stress on the plane of maximum shear~\cite{fatemi_critical_1988}, provided a phenomenological basis for correlating multiaxial loading states with crack initiation in continuum-scale fatigue analysis~\cite{socie_multiaxial_2000}.
This concept was subsequently adapted to the grain scale by McDowell and coworkers~\cite{mcdowell_microstructure-sensitive_2010,przybyla_microstructure-sensitive_2010,castelluccio_microstructure_2015}, who defined FIPs directly from crystal plasticity fields, resolved shear stress, plastic slip, and their interaction with grain boundaries and free surfaces, to capture the influence of microstructural heterogeneity on fatigue crack initiation in polycrystals.
Building on this, subsequent work extended FIPs to additively manufactured and defect-containing materials (e.g., IN718~\cite{prithivirajan_examining_2020}, Ti-6Al-4V~\cite{muth_analysis_2021, rasloff_accessing_2021}), used extreme-value statistics to link mesoscale FIP distributions to component-level fatigue life, and packaged these workflows into open frameworks such as PRISMS-Fatigue~\cite{yaghoobi_prisms-fatigue_2021}.

In the present work, we adopt a voxel-resolved FIP concept, directly operating on the voxels of the DAMASK simulations.
While FIPs were originally devised for polycrystalline microstructures, we repurpose them as a spatially resolved comparison metric within DAMASK simulations of metamaterials, where they serve not to predict absolute fatigue life but to provide a consistent, physically grounded basis for ranking fatigue susceptibility across different microstructures.

Specifically, we use a FIP based on the accumulated plastic strain~\cite{Manonukul2004}, formulated as
\begin{equation*}
  \FIP \coloneqq \int_\text{cyc} \sqrt{\frac{2}{3} \ve{D}^\text{p}:\ve{D}^\text{p}}\:\mathrm{d}t\,.
\end{equation*}
The integrand is the equivalent plastic strain rate, which follows from the plastic rate of deformation\footnote{The plastic deformation tensor $\ve{D}^\text{p}$ is defined as the symmetric part of the plastic velocity gradient $\ve{L}^\text{p}$, i.e., $\ve{D}^\text{p} \coloneqq \frac{1}{2}\left( \ve{L}^\text{p} + {\ve{L}^\text{p}}^\top \right)$, with $\ve{L}^\text{p} \coloneqq \dot{\ve{F}}^\text{p} \cdot {\ve{F}^\text{p}}^{-1}$.
The multiplicative decomposition of the deformation gradient $\ve{F}=\ve{F}^\text{e} \cdot \ve{F}^\text{p}$ into elastic and plastic parts holds.} $\ve{D}^\text{p}$, and the integral extends over the last load cycle.
It is only computed for the solid phase of the spinodoid, as the soft phase merely fills the space outside the solid and does not contribute to fatigue crack nucleation.

Rather than the full voxel-wise field $\FIPfield$, inverse design requires a single scalar measure of the fatigue susceptibility of a given design $\T$.
The maximum of $\FIPfield$ within one statistical volume element (SVE) would be a natural choice, but it is highly sensitive to the particular microstructural realization and the spatial resolution.
A representative volume element large enough to average this out is computationally prohibitive for this property.
Each SVE already spans \num{15} wavelengths of the spinodoid per edge, so that its effective stiffness varies by less than \qty{1}{\percent} between realizations for about three quarters of the designs.
Its extreme FIP values, in contrast, still vary considerably, and we cover this statistical variability of realizations of $\T$ through an ensemble of $\nSVE$ SVEs, from which $\Rf$ is derived using extreme-value statistics.

Before entering this ensemble, $\FIPfield$ is mildly smoothed by a Gaussian kernel restricted to the solid phase, which evens out abrupt jumps between neighboring voxels caused by the voxel discretization, while multi-cell peaks, which drive fatigue crack nucleation, are preserved:
\begin{equation*}
  \Breve{\FIPfield}(\ve{x}) \coloneqq \frac{\bigl(G_{\sigma} * \FIPfield\bigr)(\ve{x})}{\bigl(G_{\sigma} * \mathbb{1}_{\mathrm{solid}}\bigr)(\ve{x})}\,,
\end{equation*}
where $G_{\sigma}$ is a Gaussian kernel of standard deviation $\sigma$ and $\mathbb{1}_{\mathrm{solid}}$ the solid-phase indicator.
Dividing by the convolved indicator renormalizes the kernel weights so that they sum to unity over the contributing solid cells only, excluding the soft phase from the weighted average.
Periodic boundary conditions are applied, consistent with the periodicity of the SVE, and we set the kernel width to $\sigma = 0.25$~voxel.

\begin{figure}
  \centering
  \includegraphics[width=\columnwidth]{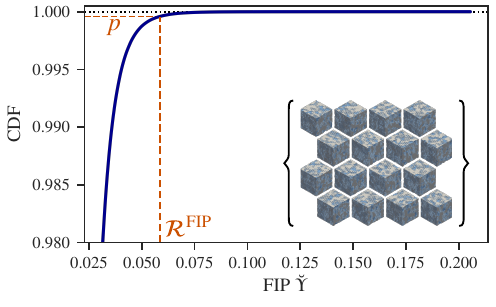}
  \caption{Upper tail (CDF~$\geq 0.98$) of the empirical cumulative distribution function of the smoothed, voxel-wise FIP values $\Breve{\FIP}$ across an exemplary ensemble of $\nSVE=16$ SVEs (inset) of $\T=\left(\qty{15}{\degree},\, \qty{15}{\degree},\, \qty{0}{\degree},\, 0.63 \right)$.
  The horizontal dashed line marks the chosen quantile level $p=\num{0.9996}$, and the FIP value at which it intersects the CDF is, by definition, the fatigue ranking parameter $\Rf$, cf.\  \autoref{eq:rankingparameter}.}\label{fig:fip_cdf}
\end{figure}

Let $\Breve{\FIPfield}^{(k)} \in \mathbb{R}^{\nVox}$ denote this smoothed field for the $k$\nobreakdash-th of $\nSVE$ SVEs, $k \in \{1,\,\ldots,\,\nSVE\}$, each an independent realization of the same design $\T$, which renders the forward map $\pi$ of \autoref{eq:forward} stochastic.
Concatenating their voxel-wise values
\begin{equation*}
  \ensembleFIP \coloneqq
  \bigcup_{k=1}^{\nSVE}
  \bigl\{\, \Breve{\FIP}^{(k)}_{i} \;\big|\; i \in \mathcal{V}^{(k)} \,\bigr\}\,,
\end{equation*}
where $\mathcal{V}^{(k)}$ denotes the set of solid voxels of the $k$\nobreakdash-th SVE, gives every solid voxel equal weight irrespective of the SVE it belongs to.
The fatigue ranking parameter $\Rf$ is then defined as the $p$-quantile of this ensemble,
\begin{equation}
  \Rf \coloneqq \Qp{p}\!\left(\ensembleFIP\right),
  \qquad p \in (0,\,1)\,,
  \label{eq:rankingparameter}
\end{equation}
with $\Qp{p}(\cdot)$ the linearly interpolated empirical quantile operator.
A high quantile level targets the upper tail of the FIP distribution, i.e., the most damage-prone voxels, without the instability of the strict maximum ($p\to1$).
\Autoref{fig:fip_cdf} illustrates this for one exemplary ensemble.

\begin{figure}
  \centering
  \includegraphics[width=\columnwidth]{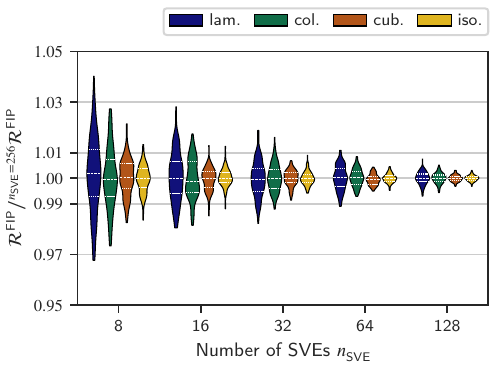}
  \caption{Convergence of the fatigue ranking parameter $\Rf$ with the ensemble size $\nSVE$, relative to the reference value $\ind{\nSVE=256}\Rf$ obtained from a set of $\nSVE=256$ SVEs, shown for the four morphology borderline cases of spinodoids, cf.\ \autoref{fig:spino_classes}, $\thet = (\qty{15}{\degree},\, 0,\, 0)$, $(\qty{15}{\degree},\, \qty{15}{\degree},\, 0)$, $(\qty{15}{\degree},\, \qty{15}{\degree},\, \qty{15}{\degree})$, and $(\qty{90}{\degree},\, 0,\, 0)$, at $\vf = \num{0.5}$.
  For each $\nSVE$, the violin shows the distribution of $\Rf/\ind{\nSVE=256}\Rf$ over \num{128} random subsets of size $\nSVE$, drawn without replacement from the \num{256} SVEs.
  Dotted lines mark the 25th, 50th, and 75th percentiles.}\label{fig:BO_bootstrapping}
\end{figure}

In the present work, we choose $\nVox = 128^3$ voxels and $p = \num{0.9996}$.
The minimum ensemble size of $\nSVE = 16$ follows from the subsampling study in \autoref{fig:BO_bootstrapping} as a trade-off between computational cost and convergence of $\Rf$, and the data points comprise at least \num{16}, typically \num{19} SVEs, cf.\ \autoref{sub:Result:Impl}.

\begin{table*}[t]
\renewcommand{\thetable}{G.1}
  \centering
  \scriptsize
  \caption{Catalog of the $n_{\C} = 53$ cost functions, grouped by design-goal category as introduced in \autoref{sub:Result:CostFns}.
  The index $m$ denotes the consecutive numbering used throughout this work.
  Each entry states one summand $w_i \, f_i$ of \autoref{eq:composite}, with the weight $w_i$ as a prefactor and the reference value $\vc Y_i^\text{ref}$ as a subscript.
  Identity objectives carry no subscript, as their reference value is fixed across the ensemble to \nobr{{\Rf}^\text{ref} = 0.06}, \nobr{\E^\text{ref} = \qty{20}{\giga\pascal}}, \nobr{\sy^\text{ref} = \qty{100}{\mega\pascal}}, and \nobr{\vf^\text{ref} = 1}.
  A negative weight maximizes the respective quantity.
  A dash marks a quantity that does not enter the cost function, which is equivalent to a vanishing weight.
  Reference values are given in \unit{\giga\pascal} for $\E$ and in \unit{\mega\pascal} for $\sy$, whereas those for $\Rf$ and $\vf$ are dimensionless.}
  \label{tab:cost_catalogue}
  \setlength{\tabcolsep}{4pt}
  \renewcommand{\arraystretch}{1.05}
  \begin{tabular}[t]{@{}rcccc@{}}
    \toprule
    $m$ & $\Rf$ term & $\E$ term & $\sy$ term & $\vf$ term \\
    \midrule
    \multicolumn{5}{@{}l@{}}{\textit{(i) Baseline mixed drivers}} \\[1pt]
    1 & $4\,f^{\mathrm{Id}}$ & $2\,f^{\mathrm{ME}^{-}}_{15}$ & $-1\,f^{\mathrm{Id}}$ & $10\,f^{\mathrm{M}^{+}}_{0.60}$ \\
    2 & $2\,f^{\mathrm{Id}}$ & $1\,f^{\mathrm{ME}^{-}}_{15}$ & $-0.5\,f^{\mathrm{Id}}$ & $10\,f^{\mathrm{M}^{+}}_{0.60}$ \\
    3 & $1\,f^{\mathrm{Id}}$ & $1\,f^{\mathrm{ME}^{-}}_{15}$ & $-1\,f^{\mathrm{Id}}$ & $10\,f^{\mathrm{M}^{+}}_{0.50}$ \\
    4 & $4\,f^{\mathrm{Id}}$ & $2\,f^{\mathrm{ME}^{-}}_{20}$ & $-1\,f^{\mathrm{Id}}$ & $10\,f^{\mathrm{M}^{+}}_{0.50}$ \\
    5 & $2\,f^{\mathrm{Id}}$ & $4\,f^{\mathrm{ME}^{-}}_{15}$ & $-1\,f^{\mathrm{Id}}$ & $10\,f^{\mathrm{M}^{+}}_{0.60}$ \\
    6 & $4\,f^{\mathrm{Id}}$ & $2\,f^{\mathrm{ME}^{-}}_{15}$ & $-2\,f^{\mathrm{Id}}$ & $10\,f^{\mathrm{M}^{+}}_{0.50}$ \\
    7 & $4\,f^{\mathrm{Id}}$ & $2\,f^{\mathrm{ME}^{-}}_{10}$ & $-1\,f^{\mathrm{Id}}$ & $10\,f^{\mathrm{M}^{-}}_{0.40}$ \\
    8 & $4\,f^{\mathrm{Id}}$ & $2\,f^{\mathrm{ME}^{-}}_{10}$ & $-1\,f^{\mathrm{Id}}$ & $20\,f^{\mathrm{Sq}}_{0.50}$ \\
    9 & $4\,f^{\mathrm{Id}}$ & $2\,f^{\mathrm{ME}^{-}}_{15}$ & $-1\,f^{\mathrm{Id}}$ & $10\,f^{\mathrm{ME}^{+}}_{0.65}$ \\
    10 & $4\,f^{\mathrm{Id}}$ & $2\,f^{\mathrm{ME}^{-}}_{12}$ & $-1\,f^{\mathrm{Id}}$ & $50\,f^{\mathrm{Sq}}_{0.45}$ \\
    11 & $8\,f^{\mathrm{Id}}$ & $1\,f^{\mathrm{ME}^{-}}_{10}$ & $-0.5\,f^{\mathrm{Id}}$ & $10\,f^{\mathrm{M}^{+}}_{0.60}$ \\
    12 & $1\,f^{\mathrm{Id}}$ & $4\,f^{\mathrm{ME}^{-}}_{20}$ & $-2\,f^{\mathrm{Id}}$ & $10\,f^{\mathrm{M}^{+}}_{0.55}$ \\
    13 & $2\,f^{\mathrm{Id}}$ & $2\,f^{\mathrm{ME}^{-}}_{15}$ & $-1\,f^{\mathrm{Id}}$ & $10\,f^{\mathrm{M}^{+}}_{0.40}$ \\
    14 & $1\,f^{\mathrm{Id}}$ & $-0.5\,f^{\mathrm{Id}}$ & $1\,f^{\mathrm{ME}^{-}}_{60}$ & $10\,f^{\mathrm{Id}}$ \\
    15 & $1\,f^{\mathrm{Id}}$ & $1\,f^{\mathrm{ME}^{-}}_{15}$ & $-0.5\,f^{\mathrm{Id}}$ & $10\,f^{\mathrm{ME}^{+}}_{0.50}$ \\
    \addlinespace[3pt]
    \multicolumn{5}{@{}l@{}}{\textit{(ii) Sharp-feasibility barriers}} \\[1pt]
    16 & $2\,f^{\mathrm{ME}^{+}}_{0.06}$ & $-1\,f^{\mathrm{Id}}$ & $-0.5\,f^{\mathrm{Id}}$ & $10\,f^{\mathrm{M}^{+}}_{0.60}$ \\
    17 & $1\,f^{\mathrm{ME}^{+}}_{0.06}$ & $1\,f^{\mathrm{ME}^{-}}_{10}$ & $-1\,f^{\mathrm{Id}}$ & $10\,f^{\mathrm{M}^{+}}_{0.60}$ \\
    18 & $1\,f^{\mathrm{ME}^{+}}_{0.06}$ & $-1\,f^{\mathrm{Id}}$ & $-1\,f^{\mathrm{Id}}$ & $10\,f^{\mathrm{M}^{+}}_{0.70}$ \\
    \bottomrule
  \end{tabular}
  \hfill
  \begin{tabular}[t]{@{}rcccc@{}}
    \toprule
    $m$ & $\Rf$ term & $\E$ term & $\sy$ term & $\vf$ term \\
    \midrule
    19 & $1\,f^{\mathrm{ME}^{+}}_{0.05}$ & $1\,f^{\mathrm{ME}^{-}}_{15}$ & $-1\,f^{\mathrm{Id}}$ & $10\,f^{\mathrm{ME}^{+}}_{0.60}$ \\
    20 & $1\,f^{\mathrm{ME}^{+}}_{0.07}$ & $-0.5\,f^{\mathrm{Id}}$ & $1\,f^{\mathrm{ME}^{-}}_{60}$ & $10\,f^{\mathrm{ME}^{+}}_{0.55}$ \\
    21 & $1\,f^{\mathrm{ME}^{+}}_{0.07}$ & $1\,f^{\mathrm{ME}^{+}}_{40}$ & $-1\,f^{\mathrm{Id}}$ & $10\,f^{\mathrm{ME}^{-}}_{0.40}$ \\
    22 & $1\,f^{\mathrm{ME}^{+}}_{0.05}$ & $1\,f^{\mathrm{ME}^{-}}_{18}$ & $-0.5\,f^{\mathrm{Id}}$ & $10\,f^{\mathrm{ME}^{+}}_{0.55}$ \\
    23 & $1\,f^{\mathrm{ME}^{+}}_{0.05}$ & $-0.5\,f^{\mathrm{Id}}$ & $1\,f^{\mathrm{ME}^{-}}_{80}$ & $10\,f^{\mathrm{ME}^{+}}_{0.65}$ \\
    24 & $1\,f^{\mathrm{ME}^{+}}_{0.09}$ & $1\,f^{\mathrm{ME}^{+}}_{15}$ & $-1\,f^{\mathrm{Id}}$ & $10\,f^{\mathrm{ME}^{-}}_{0.35}$ \\
    25 & $1\,f^{\mathrm{ME}^{+}}_{0.09}$ & $1\,f^{\mathrm{ME}^{-}}_{20}$ & $-2\,f^{\mathrm{Id}}$ & $10\,f^{\mathrm{ME}^{+}}_{0.50}$ \\
    26 & $1\,f^{\mathrm{ME}^{+}}_{0.05}$ & $-0.5\,f^{\mathrm{Id}}$ & $1\,f^{\mathrm{ME}^{+}}_{100}$ & $10\,f^{\mathrm{ME}^{-}}_{0.45}$ \\
    27 & $2\,f^{\mathrm{ME}^{+}}_{0.06}$ & $-1\,f^{\mathrm{Id}}$ & $-1\,f^{\mathrm{Id}}$ & $10\,f^{\mathrm{M}^{+}}_{0.40}$ \\
    28 & $1\,f^{\mathrm{ME}^{+}}_{0.04}$ & $-1\,f^{\mathrm{Id}}$ & $1\,f^{\mathrm{ME}^{-}}_{30}$ & $10\,f^{\mathrm{M}^{-}}_{0.40}$ \\
    29 & $1\,f^{\mathrm{M}^{+}}_{0.05}$ & $-1\,f^{\mathrm{Id}}$ & $1\,f^{\mathrm{ME}^{-}}_{30}$ & $10\,f^{\mathrm{Sq}}_{0.50}$ \\
    \addlinespace[3pt]
    \multicolumn{5}{@{}l@{}}{\textit{(iii) Target-value matching}} \\[1pt]
    30 & $1\,f^{\mathrm{Id}}$ & $1\,f^{\mathrm{Sq}}_{20}$ & $-0.5\,f^{\mathrm{Id}}$ & $10\,f^{\mathrm{M}^{+}}_{0.55}$ \\
    31 & $1\,f^{\mathrm{Id}}$ & $1\,f^{\mathrm{ME}^{-}}_{15}$ & $1\,f^{\mathrm{Sq}}_{100}$ & $10\,f^{\mathrm{M}^{+}}_{0.65}$ \\
    32 & $1\,f^{\mathrm{Id}}$ & $1\,f^{\mathrm{Sq}}_{12}$ & $-1\,f^{\mathrm{Id}}$ & $10\,f^{\mathrm{Sq}}_{0.50}$ \\
    33 & $1\,f^{\mathrm{Id}}$ & $1\,f^{\mathrm{Sq}}_{18}$ & $-1\,f^{\mathrm{Id}}$ & $10\,f^{\mathrm{Sq}}_{0.60}$ \\
    34 & $1\,f^{\mathrm{Id}}$ & $1\,f^{\mathrm{Sq}}_{15}$ & $-0.5\,f^{\mathrm{Id}}$ & $10\,f^{\mathrm{M}^{+}}_{0.60}$ \\
    35 & $1\,f^{\mathrm{Id}}$ & $1\,f^{\mathrm{Sq}}_{25}$ & $-1\,f^{\mathrm{Id}}$ & $10\,f^{\mathrm{M}^{+}}_{0.55}$ \\
    36 & $1\,f^{\mathrm{Id}}$ & $1\,f^{\mathrm{Sq}}_{30}$ & $-1\,f^{\mathrm{Id}}$ & $10\,f^{\mathrm{M}^{+}}_{0.65}$ \\
    \bottomrule
  \end{tabular}
  \hfill
  \begin{tabular}[t]{@{}rcccc@{}}
    \toprule
    $m$ & $\Rf$ term & $\E$ term & $\sy$ term & $\vf$ term \\
    \midrule
    37 & $1\,f^{\mathrm{Id}}$ & $1\,f^{\mathrm{ME}^{-}}_{10}$ & $1\,f^{\mathrm{Sq}}_{75}$ & $10\,f^{\mathrm{M}^{+}}_{0.60}$ \\
    38 & $1\,f^{\mathrm{Id}}$ & $1\,f^{\mathrm{ME}^{-}}_{20}$ & $1\,f^{\mathrm{Sq}}_{120}$ & $10\,f^{\mathrm{M}^{+}}_{0.70}$ \\
    39 & $1\,f^{\mathrm{Id}}$ & $1\,f^{\mathrm{Sq}}_{8}$ & $-0.5\,f^{\mathrm{Id}}$ & $10\,f^{\mathrm{Sq}}_{0.40}$ \\
    40 & $1\,f^{\mathrm{Id}}$ & $1\,f^{\mathrm{Sq}}_{10}$ & $-1\,f^{\mathrm{Id}}$ & $10\,f^{\mathrm{Sq}}_{0.45}$ \\
    41 & $1\,f^{\mathrm{Id}}$ & $1\,f^{\mathrm{Sq}}_{15}$ & $-1\,f^{\mathrm{Id}}$ & $10\,f^{\mathrm{Sq}}_{0.55}$ \\
    42 & $1\,f^{\mathrm{Id}}$ & $-0.5\,f^{\mathrm{Id}}$ & $1\,f^{\mathrm{Sq}}_{60}$ & $10\,f^{\mathrm{M}^{+}}_{0.55}$ \\
    43 & $1\,f^{\mathrm{Id}}$ & $1\,f^{\mathrm{Sq}}_{12}$ & $-1\,f^{\mathrm{Id}}$ & $10\,f^{\mathrm{Sq}}_{0.45}$ \\
    44 & $2\,f^{\mathrm{Id}}$ & $1\,f^{\mathrm{ME}^{-}}_{10}$ & $1\,f^{\mathrm{Sq}}_{50}$ & $10\,f^{\mathrm{Sq}}_{0.45}$ \\
    \addlinespace[3pt]
    \multicolumn{5}{@{}l@{}}{\textit{(iv) Reduced formulations}} \\[1pt]
    45 & $1\,f^{\mathrm{Id}}$ & $1\,f^{\mathrm{ME}^{+}}_{40}$ & -- & -- \\
    46 & $1\,f^{\mathrm{Id}}$ & $1\,f^{\mathrm{Sq}}_{10}$ & -- & $10\,f^{\mathrm{M}^{+}}_{0.40}$ \\
    47 & $1\,f^{\mathrm{ME}^{+}}_{0.09}$ & $1\,f^{\mathrm{Sq}}_{15}$ & -- & $-8\,f^{\mathrm{Id}}$ \\
    48 & $1\,f^{\mathrm{ME}^{+}}_{0.09}$ & -- & $1\,f^{\mathrm{Sq}}_{70}$ & $-8\,f^{\mathrm{Id}}$ \\
    49 & $1\,f^{\mathrm{Id}}$ & $1\,f^{\mathrm{Sq}}_{5}$ & -- & $10\,f^{\mathrm{M}^{+}}_{0.60}$ \\
    50 & $1\,f^{\mathrm{Id}}$ & -- & $1\,f^{\mathrm{Sq}}_{30}$ & $10\,f^{\mathrm{M}^{+}}_{0.60}$ \\
    51 & $1\,f^{\mathrm{Id}}$ & $1\,f^{\mathrm{ME}^{-}}_{15}$ & -- & -- \\
    52 & $1\,f^{\mathrm{Id}}$ & $1\,f^{\mathrm{ME}^{-}}_{10}$ & $1\,f^{\mathrm{Sq}}_{50}$ & -- \\
    53 & $1\,f^{\mathrm{Id}}$ & -- & $1\,f^{\mathrm{ME}^{-}}_{50}$ & $10\,f^{\mathrm{Id}}$ \\
    \bottomrule
  \end{tabular}
\end{table*}

\section{Computational cost}\label{app:Cost}
The computational cost of this study is entirely dominated by the property evaluations, that is, by the numerical simulations described in \autoref{app:Simu}.
Both the generation of the spinodoid structures and the optimization steps of either inverse design approach are negligible in comparison, as quantified below.

\paragraph{Single data point}
Simulating one statistical volume element (SVE) takes a median of \qty{11}{\minute} on 128 cores of Intel Xeon Platinum 8470 CPUs (\qty{2.0}{\giga\hertz}), and the subsequent post-processing of the fatigue indicator parameter (FIP) fields a median of \qty{5}{\minute} on a single core.
Evaluating the ranking parameter $\Rf$ over the ensemble, cf.\ \autoref{eq:rankingparameter}, takes less than a minute and is neglected.
Taking the median values, one SVE amounts to
\begin{equation*}
  \qty{11}{\minute} \cdot 128 + \qty{5}{\minute} \cdot 1 \approx \qty{24}{\CPUh}
\end{equation*}
and, hence, one data point $\left( \T,\, \p \right)$, which typically comprises an ensemble of $\nSVE=19$ SVEs, cf.\ \autoref{sub:Result:Impl}, to
\begin{equation*}
  \nSVE \cdot \qty{24}{\CPUh} \approx \qty{0.46}{\kilo\CPUh}\,.
\end{equation*}

\paragraph{Overhead of the inverse design}
Generating a single spinodoid structure takes a negligible amount of time compared to its property evaluation.
For the Bayesian optimization (BO) approach, one optimization step, that is, fitting the hyperparameters of the Gaussian process (GP) and maximizing the acquisition function, takes a median of \qty{2}{\minute} on a single NVIDIA H100 GPU, depending on the number of data points in $\D$.
For the surrogate-based approach, both the training of the neural network (NN) and the subsequent basin-hopping optimization are likewise negligible.
Relative to the $\approx\qty{0.46}{\kilo\CPUh}$ of a single data point, the overhead of either approach is thus irrelevant for the comparison, which is why we measure the cost in the number of required data points throughout this work.

\paragraph{Total cost of the study}
The data set generated for the surrogate model comprises \num{1000} training and \num{150} test data points.
Verifying the designs of the surrogate-based approach with the true forward map required another \num{1725} data points, as the \num{2650} designs of all design goals, training data set sizes, and initializations comprise \num{1777} distinct designs, \num{52} of which are fully dense and were not simulated.
The \num{477} independent BO runs required another \num{16455} data points.
On average, a single run required \nobr{\num{34}} data points beyond its initial data set, or \nobr{\approx\qty{16}{\kilo\CPUh}}.
The sequential study of \autoref{sub:Result:Seq} added \num{2746} data points.
Summing up, the study amounts to
\begin{equation*}
  n_\D^\text{tot} = \underbrace{\num{1000} + \num{150} + \num{1725}}_{\text{surrogate-based approach}} + \underbrace{\num{16455}}_{\text{BO runs}} + \underbrace{\num{2746}}_{\substack{\text{sequential}\\\text{study}}} \approx \num{22000}
\end{equation*}
data points and a total CPU time of
\begin{equation*}
  t_\text{CPU}^\text{tot} \approx n_\D^\text{tot} \cdot \qty{0.46}{\kilo\CPUh} \approx \qty{10.1}{\mega\CPUh}\,.
\end{equation*}

\section{Influence of regularization on the quality of the surrogate model}\label{app:reg}
When training neural networks, it can be advantageous to penalize large weight values to prevent overfitting.
Here, we investigate whether such a regularization is useful for the present application.
To this end, the loss function in \autoref{eq:loss_general}, referred to as the data loss term $\Ldata$ in the following, is extended by a weighted regularization loss term $\Lreg(\NNpar)$ such that
\begin{gather*}
  \mathcal{L}(\NNpar; \D) \coloneqq \Ldata(\NNpar; \D) + \lreg\Lreg(\NNpar) \quad \text{with} \\
  \Lreg(\NNpar) \coloneqq \frac{1}{\sum_{l=1}^{n_\text{layer}}|\ve{w}_l|}\sum_{l=1}^{n_\text{layer}}\|\ve{w}_l\|^2\,,
\end{gather*}
where $\|\circ\|$ denotes the Frobenius norm and $|\ve{w}_l|$ the number of entries of the weight matrix $\ve{w}_l$.
Thus, $\Lreg$ is the mean squared weight, so that the regularization weight $\lreg$ remains comparable across network sizes.
The biases $\ve{b}_l$ are not penalized.

\begin{figure}
  \centering
  \includegraphics{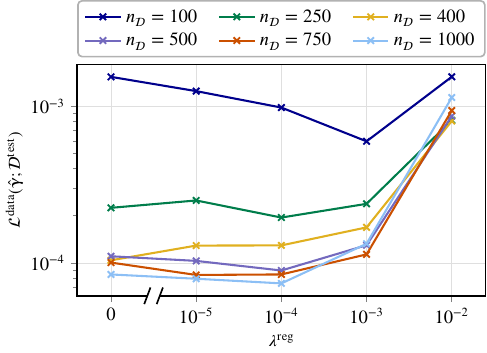}
  \caption{Prediction quality on the test data set of the surrogate model for different values of the regularization weight $\lreg$ and training data set sizes $n_{\D}$, averaged over 10 training runs with different initializations.}
  \label{fig:study_w_reg}
\end{figure}

For different values of $\lreg$ and different sizes $n_{\D}$ of the training data set, we train \num{10} networks with different random initializations of the weights and biases.
For each of these networks, the error $\Ldata(\hat{\NNpar}; \D^{\text{test}})$ on the unseen test data set $\D^{\text{test}}$, cf.\ \autoref{app:Sampling:NN}, is evaluated, that is, only the data loss term is used as the error measure, which makes the results comparable across $\lreg$.
This error is averaged over the \num{10} networks for each combination of $\lreg$ and $n_\D$ and is plotted in \autoref{fig:study_w_reg} against the regularization weight $\lreg$ for training data set sizes $n_\D$ that span the range of \autoref{sub:Result:BE}.
For $\lreg=0$, the test RMS error relative to the maximum of each property amounts to \qty{5.8}{\percent} ($\Rf$), \qty{2.1}{\percent} ($\E$), and \qty{2.3}{\percent} ($\sy$) for $n_\D = 100$, and decreases to \qty{1.3}{\percent}, \qty{0.6}{\percent}, and \qty{0.6}{\percent} for $n_\D = 1000$, with the FIP being the most difficult property to learn.
Only for the smallest data set, $n_\D = 100$, does $\lreg = 10^{-3}$ lower the test error notably, whereas no single value of $\lreg$ provides a notable advantage across all data set sizes.
For this reason, we omit the regularization term in the studies of \autoref{sec:Result}, that is, $\lreg=0$, and train solely on the data loss term $\Ldata$ of the training data.

\section{Cost functions}\label{app:CostFnCat}
The ensemble of cost functions on which the inverse design studies of \autoref{sec:Result} are based is listed in full in \autoref{tab:cost_catalogue}.
Every cost function is one instance of the composite formulation of \autoref{eq:composite} and is thus fully specified by the base objective type, the weight, and the reference value chosen for each of the four quantities $\Rf$, $\E$, $\sy$, and $\vf$.
The identity objectives are the only exception, as their reference values merely normalize the respective quantity and are therefore fixed across the ensemble to \nobr{{\Rf}^\text{ref} = 0.06}, \nobr{\E^\text{ref} = \qty{20}{\giga\pascal}}, \nobr{\sy^\text{ref} = \qty{100}{\mega\pascal}}, and \nobr{\vf^\text{ref} = 1}.
The rows are grouped by the four design-goal categories introduced in \autoref{sub:Result:CostFns} and ordered by the consecutive index $m$ within each group.
Throughout the ensemble, we choose the weight acting on $\vf$ larger than the remaining ones, since $\vf$ serves as a constraint rather than as a driver of the design.

\end{document}